\pdfoutput=1
 \documentclass[11pt,english]{article}
\usepackage{amsmath,amssymb,amsthm}
\usepackage{multicol}
\usepackage[margin=1in]{geometry}
\usepackage{graphicx,color}
\usepackage{enumitem}
\usepackage{fullpage}
\usepackage{tcolorbox}
\usepackage{babel}
\usepackage{wrapfig}
\usepackage{MnSymbol}
\usepackage{mdframed}
\usepackage{mathtools}
\usepackage{floatrow}
\usepackage{multirow}
\usepackage{booktabs,array}
\usepackage[table]{xcolor}
\usepackage{lineno}

\usepackage[ruled,linesnumbered,vlined]{algorithm2e}
\usepackage{tablefootnote}
\usepackage{thm-restate}
\usepackage{bbding}
\usepackage{pifont}
\usepackage{nicefrac}

\renewcommand{\arraystretch}{1.2}

\definecolor{Darkblue}{rgb}{0,0,0.4}
\definecolor{Brown}{cmyk}{0,0.61,1.,0.60}
\definecolor{Purple}{cmyk}{0.45,0.86,0,0}
\definecolor{Darkgreen}{rgb}{0.133,0.543,0.133}

\usepackage[colorlinks,linkcolor=Darkblue,filecolor=blue,citecolor=blue,urlcolor=Darkblue,pagebackref]{hyperref}
\usepackage[nameinlink]{cleveref}

\providecommand{\SubmitCopy}{0}
\ifnum\SubmitCopy=1 \PassOptionsToPackage{disable}{todonotes}\fi
\usepackage[colorinlistoftodos,prependcaption,textsize=tiny]{todonotes}

\newcommand{\red}[1]{{\color{red}#1}}

\newif\ifdraft
\draftfalse

\newcommand{\namedref}[2]{\hyperref[#2]{#1~\ref*{#2}}}
\newcommand{\propref}[1]{\hyperref[#1]{property~(\ref*{#1})}}

\newtheorem{theorem}{Theorem}
\newtheorem{lemma}{Lemma}
\newtheorem{definition}{Definition}
\newtheorem{claim}{Claim}
\newtheorem{observation}{Observation}
\newtheorem{corollary}{Corollary}

\newtheorem{remark}{Remark}
\crefname{claim}{Claim}{Claims}
\crefname{observation}{Observation}{Observations}

\newcommand{\poly}{\mathrm{poly}}
\newcommand{\polylog}{\mathrm{polylog}}

\newcommand{\R}{\mathbb{R}}
\newcommand{\N}{\mathbb{N}}
\newcommand{\E}{\mathbb{E}}

\newcommand{\opt}{\mathrm{OPT}}

\newcommand{\supp}{\mathrm{supp}}

\newcommand{\diam}{\mathrm{diam}}

\newcommand{\hop}{\mathrm{hop}}
\newcommand{\rhop}[1]{^{{\color{red}(#1)}}}

\newcommand{\rt}{\mathrm{rt}}

\newcommand{\cC}{\mathcal{C}}
\newcommand{\cD}{\mathcal{D}}

\newcommand{\cF}{\mathcal{F}}

\newcommand{\cH}{\mathcal{H}}

\newcommand{\cT}{\mathcal{T}}

\newcommand{\cFt}{\tilde{\mathcal{F}}}
\newcommand{\cCt}{\tilde{\mathcal{C}}}

\definecolor{forestgreen}{rgb}{0.13, 0.55, 0.13}

\SetCommentSty{mycommfont}

\definecolor{BrickRed}{rgb}{.72,0,0}
\definecolor{DefinitionViolet}{HTML}{8000C8}

\def\EMPH#1{\emph{\textcolor{DefinitionViolet}{#1}}}
\newcommand{\brick}[1]{{\color{DefinitionViolet}#1}}

\def\eps{\varepsilon}

\DeclareMathAlphabet{\mathpzc}{OT1}{pzc}{m}{it}

\newlength{\dhatheight}

\newcommand {\ignore} [1] {}

\newcommand{\initOneLiners}{%
  \setlength{\itemsep}{0pt}
  \setlength{\parsep }{0pt}
  \setlength{\topsep }{0pt}
}

\DeclareRobustCommand{\arnoldFundingNote}{%
  \begin{minipage}[t]{\dimexpr\linewidth-3.4cm-1.8em\relax}
  \footnotesize
  Email: \texttt{arnold.filtser@biu.ac.il}.
  Arnold Filtser was supported by the ISRAEL SCIENCE FOUNDATION (grant Nos.~1042/22 and~2021/26).
  Funded by the European Union (ERC, NonMetEmbed, 101301875).
  Views and opinions expressed are however those of the author(s) only and do not necessarily reflect those of the European Union or the European Research Council.
  Neither the European Union nor the granting authority can be held responsible for them.
  \end{minipage}\hspace{0.4cm}%
  \begin{minipage}[t]{3cm}
  \vspace{0pt}
  \includegraphics[width=\linewidth]{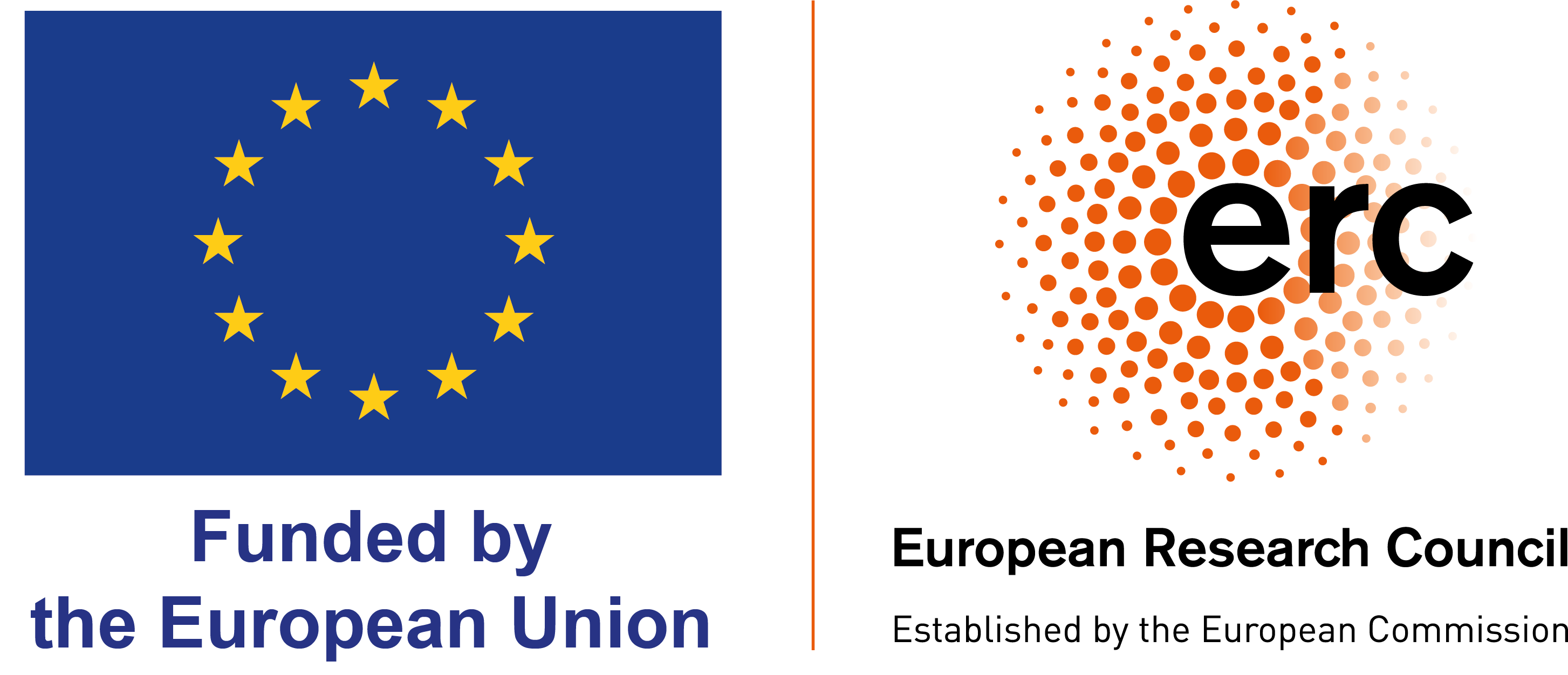}%
  \end{minipage}%
}
\ifnum\SubmitCopy=1
  \DeclareRobustCommand{\arnoldFundingNote}{Email: \texttt{arnold.filtser@biu.ac.il}}
\fi
\title{
  Trees with Benefits: Stochastic Hop-Constrained Ramsey-Type Embeddings with Logarithmic Expected Distortion
}
\author{
  Arnold Filtser\thanks{\arnoldFundingNote}\\
  Bar-Ilan University
  \and
  Goran Zuzic\thanks{Email: \texttt{goranzuzic@google.com}}\\
  Google
}
\date{}
\begin{document}
\maketitle
\begin{abstract}
  We study graph embeddings into trees that aim to preserve hop-constrained (h.c.) distances, i.e.,
shortest distances restricted to paths with at most $h$ edges. Such constraints arise naturally in
network design and distributed computing. However, the resulting h.c. distances are non-metric,
making classical embeddings inapplicable. Recent breakthroughs show that this barrier can be
overcome by so-called Ramsey trees, i.e., by excluding a small $\varepsilon$ fraction of outlier
vertices and embedding the remainder. There, all $h$-hop distances are approximated with a
polylogarithmic bicriteria loss in distance and hop-stretch.

  \medskip

  We present a stochastic hop-constrained Ramsey-type embedding into a distribution of
hierarchically separated trees (HSTs) that simultaneously achieves (1) worst-case distortion
$\tilde{O}(\log n)/\varepsilon$, (2) worst-case hop-stretch $\tilde{O}(\log n)/\varepsilon$, and (3)
expected distortion $\tilde{O}(\log n)$, while each vertex is excluded with probability at most
$\varepsilon$. This improves several logarithmic factors over known results.
In particular, in the $\varepsilon=n^{-\Theta(1)}$ regime (used in several of the applications) our expected distortion constitutes a quadratic improvement over previously known bounds.
We show that our bounds are tight (up to second-order terms) for each of the three parameters independently, even when the other two parameters are unrestricted and the target is allowed to be an arbitrary tree rather than being restricted to an HST.

  \medskip

Our results directly improve h.c.\ oblivious routing and its many seemingly unrelated
downstream applications, including universally-optimal distributed algorithms,
completion-time competitive routing, buy-at-bulk set connectivity, 
and fault-tolerant network design.
\end{abstract}

\newpage

\tableofcontents
\pagenumbering{gobble}

\newpage
\pagenumbering{arabic}
\section{Introduction}

A \EMPH{metric embedding} is a mapping $f:X\rightarrow Y$ between the point sets of two metric
spaces that approximately preserves pairwise distances.
$f$ is \EMPH{dominating} if $\forall x,y\in X$, $d_X(x,y)\le d_Y(f(x),f(y))$, and has \EMPH{distortion} $t$ if $\forall x,y\in X$, $d_Y(f(x),f(y))\le t\cdot d_X(x,y)$.
A typical application of metric embeddings has the following structure: take some instance of a
problem in a “hard” metric space $X$; embed $X$ into a “simple” metric space $Y$ via a
low-distortion metric embedding; utilize the structure of $Y$ to solve the problem; and finally
“pull back” the solution to $X$. Thus, the objectives are low distortion and a simple target space.
Low-distortion metric embeddings provide a powerful algorithmic toolkit, with applications ranging
from approximation/sublinear/online/distributed algorithms \cite{LLR95,AMS99Sketch,BCLLM18,KKMPT12}
to machine learning \cite{GKK17}, biology \cite{HBKKW03}, and vision \cite{AS03}.

A highly desirable target space is trees, as many hard problems become easy once the host space is a
tree metric.
Unfortunately, tree metrics are not expressive enough, as even the simple cycle graph $C_n$ requires
distortion $\Omega(n)$ in order to be embedded into a tree \cite{RR98,Gupta01}.
Several workarounds were suggested:
Fakcharoenphol, Rao, and Talwar \cite{FRT04} (improving over \cite{AKPW95,Bar96,Bartal98}) showed
that every $n$-point metric space could be \EMPH{stochastically embedded} into a distribution
$\mathcal{D}$ over dominating trees with expected distortion $O(\log n)$. Formally, $\forall x,y\in
X$, $T\in\supp(\cD)$,  $d_X(x,y)\le d_T(x,y)$, and $\mathbb{E}_{T\sim\cD}[d_T(x,y)]\le O(\log
n)\cdot d_X(x,y)$.
A different solution is a \EMPH{Ramsey-type} embedding, which has a worst-case guarantee, but only
w.r.t. a subset of the points. Specifically, Mendel and Naor \cite{MN07} (see also
\cite{BFM86,BBM06,BLMN05b,NT12,BGS16,ACEFN20,Bar21}) showed that for every parameter $k$, every
$n$-point metric space contains a \EMPH{saved set} $M\subseteq X$ of at least $n^{1-\frac1k}$
points, where $X$ can be embedded into a tree such that all the distances in $M\times X$ are
preserved up to an $O(k)$ multiplicative factor. Formally, $\forall x,y\in X$,  $d_X(x,y)\le
d_T(x,y)$, and $\forall x\in M,y\in X$,  $d_T(x,y)\le O(k)\cdot d_X(x,y)$.
Finally, there is a third type of guarantee, called clan embedding (or multi-embedding), where the
distortion guarantee is worst-case, but points are allowed to have multiple copies (see
\cite{BM04,FL21,Fil21} for additional details).

\begin{wrapfigure}{r}{0.35\textwidth}
  \begin{center}
    \vspace{-20pt}
    \includegraphics[width=0.95\textwidth]{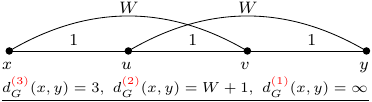}
    \vspace{-10pt}
  \end{center}
  \vspace{-10pt}
\end{wrapfigure}
Given an (undirected) weighted graph $G=(V,E,w)$, the \EMPH{hop-constrained} (\EMPH{h.c.}) distance, denoted by $d\rhop{h}_G(u,v)$,%
\footnote{To facilitate the reading of the paper, all numbers referring to hops are colored in red.}
is the minimum weight of a $u$--$v$ path in $G$ that uses at most $\red{h}$ hops.
Note that h.c. distances do not constitute a metric space.
Indeed, while the distance measure $d_G\rhop{h}$ is symmetric, it does not satisfy the triangle
inequality
(e.g., on the right we have $d_G\rhop{1}(x,v)=W\gg1+1=d_G\rhop{1}(x,u)+d_G\rhop{1}(u,v)$).
Many applications impose hop limits. Such constraints reduce delay and compound failure probability
\cite{AT11,BF18,WA88,RAJ12}, arise in power/telecom network design
\cite{BF18,BCM99,BA92,GPSV03,GM03,PS03}, and govern parallel round complexity (e.g., Dijkstra)
\cite{Cohen00,ASZ20}.
Many network design problems have hop constraints and have been studied on an ad hoc basis for many
years
\cite{MRSRRH98,AFHKRS05,KLS05,KP09,HKS09,KS16}.

Haeupler, Hershkowitz, and Zuzic \cite{HHZ21} initiated the study of hop-constrained tree
embeddings. That is, embedding the vertex set $V$ into a tree $T$, such that $d_T(u,v)$ approximates
the $\red{h}$-h.c. distance $d_G\rhop{h}(u,v)$.
As it turns out, it is impossible to embed h.c. distances into any metric with finite distortion.
To overcome this issue, \cite{HHZ21} introduced the notion of \EMPH{hop-stretch}. We say that an
embedding $f$ from a weighted graph $G=(V,E,w)$ to a metric $(X,d_X)$ has distortion $t$ and
hop-stretch $\beta$ if for every $u,v\in V$, $d_G\rhop{\beta\cdot h}(u,v)\le d_X(f(u),f(v))\le t\cdot
d\rhop{h}_G(u,v)$.
Unfortunately, this is still not enough. Indeed, consider an embedding $f$ of the unweighted
$n$-path $P_n=\{v_0,\dots,v_{n-1}\}$ into an arbitrary metric space $(X,d_X)$ with distortion $t$
and hop-stretch $\beta$ (w.r.t. $\red{h}=1$). Then
\begin{align}
d_{P_n}\rhop{\beta\cdot 1}(v_{0},v_{n-1})\le d_{X}(f(v_{0}),f(v_{n-1}))\overset{(*)}{\le}\sum_{i}d_{X}(f(v_{i}),f(v_{i+1}))\le\sum_{i}t\cdot d_{P_{n}}\rhop{1}(v_{i},v_{i+1})=t\cdot(n-1)~,\label{eq:hopStretchLBintro}
\end{align}
where inequality $^{(*)}$ follows from the triangle inequality.
As $d_{P_n}^{\red{(n-2)}}(v_0,v_{n-1})=\infty$, it follows that either $t=\infty$, or $\beta\ge n-1$.
Thus, it is impossible to obtain any meaningful result without disregarding hop-constraints.
Note that this argument holds even if, instead of considering a single embedding $f$, we consider
expected distances when sampling from a distribution.

To overcome this barrier, \cite{HHZ21} provided a Ramsey-type guarantee.
Specifically, in addition to the embedding $f$, one provides a \EMPH{saved set} $M\subseteq V$ of
vertices such that the distortion guarantee is only w.r.t. pairs containing a vertex from $M$ (see
\Cref{def:Stochastic}).
Specifically, we say that an embedding $f$ has distortion $t$ and hop-stretch $\beta$ w.r.t. $M$
if:
\[\forall u,v\in V~~~ d_G^{\red{(\beta\cdot h)}}(u,v)\le d_X(f(v),f(u)) \qquad\&\qquad \forall u\in M, v\in V~~~d_X(f(v),f(u))\le t\cdot d_G\rhop{h}(u,v)~.\]

For every $\eps\in(0,1)$, Haeupler, Hershkowitz, and Zuzic~\cite{HHZ21} constructed a distribution over h.c.
embeddings into HSTs
\footnote{HST (hierarchically separated tree) is a tree metric with additional useful
structure. See \Cref{def:ultra}. All the embeddings constructed in this paper (as well
as in previous constructions \cite{HHZ21,Fil21}) are into HSTs.}
with both distortion and hop-stretch equal to $\eps^{-1}\cdot O(\log^2n)$, and the \EMPH{exclusion
probability} is $\le\eps$. That is, every vertex $v\in V$ is excluded from the saved set with
probability $\Pr[v\notin M]\le\eps$.
Filtser \cite{Fil21} later improved both the distortion and hop-stretch parameters to $\eps^{-1}\cdot \tilde{O}(\log n)$, with the same exclusion probability.%
\footnote{Filtser \cite{Fil21} showed some additional trade-offs. Specifically, for the same
exclusion probability $\eps$, Filtser obtained distortion $\eps^{-1}\cdot O(\log n)$ and hop-stretch
$\eps^{-1}\cdot O(\log^2n)$. In addition, for every $k\ge1$, where each vertex $v$ is included with
probability $\Pr[v\in M]\ge \Omega(n^{-\frac1k})$, Filtser obtained either distortion $O(k)$ and
hop-stretch $O(k\cdot\log n)$, or both distortion and hop-stretch $O(k\cdot\log\log n)$.}
These h.c.\ Ramsey-type embeddings (and also a ``dual'' version called clan embedding \cite{FL21,Fil21})
turned out to be extremely powerful, as they enable using classic (non-h.c.) trees instead of the
notoriously non-metric hop distances.
Accordingly, this embedding framework has been used to obtain state-of-the-art
bicriteria approximation algorithms for a plethora of hop-constrained network design problems 
(e.g. h.c.\ group Steiner tree).

For Ramsey-type embeddings, given exclusion probability $\eps$, distortion
$\Omega(\eps^{-1}\cdot\log n)$ is necessary (i.e., linear dependence in $1/\eps$), even
 if one
disregards hop constraints (i.e., for $\beta=n-1$), see \Cref{thm:distortionLB}.
The work of \cite{HHZ21} showed that it is possible to improve the dependence on $\eps$ to
logarithmic, by settling for an expected distortion guarantee.
Formally, given a tree $T$ and saved set $M\subseteq V$, denote by
$\brick{d_{T,M}(u,v)}=d_T(u,v)\cdot\mathbf{1}_{u,v\in M}$, the tree distance where we nullify
distances to excluded vertices.
In addition to exclusion probability $\eps$, and distortion and hop-stretch $\eps^{-1}\cdot O(\log^2
n)$,
\cite{HHZ21} also provided an expected distortion guarantee:
\[\forall u,v\in V,\qquad \E_{(T,M)}\left[d_{T,M}(u,v)\right]\le O(\log n\cdot\log \frac{\log n}{\eps})\cdot d_G\rhop{h}(u,v)~.\]
That is, the expected distortion, when we disregard all the trees where either $u$ or $v$ are not
included, is only $O(\log n\cdot\log \frac{\log n}{\eps})$.
Filtser \cite{Fil21} did not claim any expected distortion guarantee.
Ghaffari, Haeupler, and Zuzic \cite{GHZ21} used the expected distortion guarantee of \cite{HHZ21} to
construct oblivious routing. For their application, they have to choose $\eps=n^{-\Theta(1)}$ to be
polynomially small; thus, the expected distortion guarantee becomes $O(\log^2n)$.
The main contribution of this paper is a construction of h.c.\ stochastic 
embeddings into HSTs that match the parameters of \cite{Fil21} but 
with improved $\tilde{O}(\log n)$ expected
distortion guarantee, independent of $\eps$.

\begin{restatable}[Main]{theorem}{mainThm}
    \label{thm:main_ultra}
    Consider an $n$-vertex graph $G=(V,E,w)$ with polynomial weights, and parameters $\red{h}\in
[n]$, $\eps\in (0,1)$.
    Then there is a
    stochastic hop-constrained Ramsey-type embedding into HSTs with hop parameter $\red{h}$, exclusion
probability $\eps$, distortion $\eps^{-1}\cdot\tilde{O}(\log n)$, hop-stretch
$\eps^{-1}\cdot\tilde{O}(\log n)$, and expected distortion $\tilde{O}(\log n)$.
\end{restatable}

\begin{table}[t]
	\renewcommand{\arraystretch}{1.2}
	\begin{tabular}{|c|c|c|l|}
		\hline
		\textbf{Distortion}              & \textbf{Hop-stretch}             & \textbf{Expected Distortion}            & \textbf{Ref} \\ \hline
		$\eps^{-1}\cdot O(\log^{2}n)$      & $\eps^{-1}\cdot O(\log^{2}n)$      & $O(\log n\cdot\log\frac{\log n}{\eps})$ & \cite{HHZ21}        \\ \hline
		$\eps^{-1}\cdot O(\log n)$         & $\eps^{-1}\cdot O(\log^{2}n)$      & -                                       & \cite{Fil21}        \\ \hline
		$\eps^{-1}\cdot \tilde{O}(\log n)$ & $\eps^{-1}\cdot \tilde{O}(\log n)$ & -                                       & \cite{Fil21}        \\ \hline
		
		\rowcolor[HTML]{EFEFEF}$\eps^{-1}\cdot \tilde{O}(\log n)$ & $\eps^{-1}\cdot \tilde{O}(\log n)$ & $\tilde{O}(\log n)$                     &  \Cref{thm:main_ultra}            \\ \hline\hline
		
		$\eps^{-1}\cdot \Omega(\log (\eps n))$&-&-&\Cref{thm:distortionLB}\\\hline
		
		-&$\eps^{-1}\cdot \Omega(\log (\eps n))$&-&\Cref{thm:hop-stretchLB}\\\hline
		
		-&-&$\Omega(\log n)$&\Cref{thm:ExpectedDIstortionLB}\\\hline
	\end{tabular}
	\caption{Summary of all known hop-constrained embeddings with arbitrary hop parameter $\red{h}$
		and exclusion probability $\eps\in(0,1)$.
		The upper bounds are for embeddings into HSTs, while the lower bounds hold even for embeddings into general trees.
		Our \Cref{thm:main_ultra} is optimal (up to second-order terms) in all three aspects, even when focusing on each aspect solely (and disregarding the others).
	}
	\label{tab:embeddingResults}
\end{table}

\Cref{thm:main_ultra} is tight (up to second-order terms) in all three aspects:
\begin{itemize}
    \item \textbf{Expected distortion:} it is well known that stochastic embeddings into trees
require distortion $\Omega(\log n)$ \cite{AKPW95,Bar96}.
    However, the previous lower bounds are for the case where we embed the entire point set.
    In \Cref{thm:ExpectedDIstortionLB} we strengthen this classic lower bound and prove that even if
we allow a distribution where each vertex is excluded with probability $\le\eps$, the expected
distortion is still $\Omega(\log n)$.

    \item \textbf{Hop-stretch:}
    in \Cref{thm:hop-stretchLB} we construct a graph for which any embedding with finite distortion,
and an excluded set of size $\le\eps\cdot n$, must have hop-stretch $\eps^{-1}\cdot\Omega(\log (\eps
n))$. This shows that the hop-stretch parameter in \Cref{thm:main_ultra} is tight (up to
second-order terms) even if we disregard all distortion requirements.

    \item \textbf{Distortion:} Mendel and Naor \cite{MN07} showed that every
$n$-point metric admits Ramsey-type embeddings into HSTs with distortion $O(k)$
and inclusion probability at least $n^{-1/k}$.
This trade-off was known to be asymptotically tight for distortion
$t=o(\log n)$ \cite{BLMN05Ramsey}.
For exclusion probability $\eps$, the corresponding distortion upper bound is
$\eps^{-1}\cdot O(\log n)$.
For HST targets, the argument of Bartal, Bollob\'{a}s, and Mendel \cite{BBM06}
yields a lower bound of $\eps^{-1}\cdot\Omega(\log(\eps n))$.
For arbitrary tree targets, the metric composition framework of
\cite{BLMN05Ramsey} yields the weaker
bound $\Omega\bigl(\frac{\log n}{\eps\cdot\log(\eps^{-1}\log n)}\bigr)$.
\Cref{subsec:distortionLB} begins with an extended introduction discussing
these previous bounds.
In \Cref{thm:distortionLB}, we establish distortion
$\eps^{-1}\cdot\Omega(\log(\eps n))$ for arbitrary tree targets.
It follows that the distortion parameter in \Cref{thm:main_ultra} is tight (up to second-order
terms) even if we disregard hop-constraints (and expected distortion).
\end{itemize}

Furthermore, while \Cref{thm:main_ultra} constructs embeddings into HSTs, a structured class of tree metrics, all three lower bounds hold even for embeddings into general trees.

\subsection{Applications}
\paragraph*{Oblivious Routing and Completion Time.}
Routing packets in computer networks is a fundamental and widely studied problem.
Given a collection of source--destination pairs $\{s_i,t_i\}_{i=1}^k$ in an undirected network, the
task is to route a packet between each pair $s_i$--$t_i$. The ultimate goal is to deliver all
packets as fast as possible, i.e., minimize the \EMPH{completion time}. Since each edge can forward
only one packet per time step, completion time is governed by two quantities: the \EMPH{congestion}
(maximum number of paths sharing a fixed edge) and the \EMPH{dilation} (maximum path length in
hops). It is known that completion time is characterized by
$\Theta(\emph{congestion}+\emph{dilation})$~\cite{LMR94}. This two-dimensional optimization is
precisely what hop-constrained methods address.

In the oblivious setting, we must choose a distribution over $s_i$--$t_i$ paths $P_i$ for each pair
independently, without knowledge of the rest of the demand. Famously, R\"{a}cke \cite{Racke08}
constructed an oblivious routing that is $O(\log n)$-competitive w.r.t.\ congestion, via a beautiful
reduction from stochastic tree embeddings.
However, being competitive in \emph{completion time} requires simultaneous control of both
congestion and dilation.
Ghaffari, Haeupler, and Zuzic \cite{GHZ21} achieved this by introducing \emph{hop-constrained
oblivious routing}: given a target dilation bound~$\red{h}$, they construct an oblivious routing
whose \emph{completion time is polylogarithmically competitive} with the best $\red{h}$-hop routing.
This h.c.\ oblivious routing has turned out to be a key ingredient in several important areas.

\medskip\noindent\textit{(1) Universally-optimal distributed algorithms.}
Haeupler, Wajc, and Zuzic \cite{HWZ21} resolved a long-standing open problem of Garay, Kutten, and
Peleg by constructing distributed algorithms that are \emph{universally optimal}: on \emph{every}
network topology, their running time is within polylogarithmic factors of the best possible.
The key step was to find a combinatorial barrier that lower bounds the completion time of
distributed algorithms and then to design algorithms that are competitive with this lower bound. The
existence of h.c.\ oblivious routing with polylogarithmic completion time proved that this is indeed
possible, yielding universally-optimal algorithms for MST, $(1{+}\eps)$-min-cut, approximate
shortest paths, and more.

\medskip\noindent\textit{(2) Sparse semi-oblivious routing.}
In semi-oblivious routing, each source--destination pair is assigned a small set of candidate paths
before the demand is revealed, and only the sending rates are optimized adaptively.
Zuzic, Haeupler, and R\"{o}ysk\"{o} \cite{ZHR23} showed how to construct $O(\log n)$-sparse
semi-oblivious routings that are $\poly(\log n)$-completion-time-competitive by sampling from a
h.c.\ oblivious routing.
Haeupler, Patel, R\"{o}ysk\"{o}, Stein, and Zuzic~\cite{HPR0Z24} showed that the global rate
optimization is not necessary: they constructed simple stateless deterministic forwarding rules that
maintain polylogarithmic completion-time competitiveness.

\medskip\noindent\textit{(3) Network design.}
Buy-at-bulk network design aims to route multicommodity traffic under subadditive edge costs,
modeling economies of scale where traffic aggregation reduces per-unit cost~\cite{AA97}.
Foundational approximation algorithms rely heavily on embedding graph metrics into dominating
trees~\cite{AA97,MMP00}, benefiting directly from low-distortion probabilistic tree
embeddings~\cite{FRT04}. Substantial research has generalized these frameworks to non-uniform cost
functions that vary across edges~\cite{CHKS10}, and shallow-light or hop-constrained routing models~\cite{HKS09,KS16}.
In fault-tolerant hop-constrained network design, the goal is to construct a minimum-cost
subnetwork such that every pair of terminals remains connected by a short-hop path even after
up to $k{-}1$ edge failures~\cite{CJ24}. Most recently, modern techniques have bridged these
network design problems with cut-tree decompositions~\cite{Racke08} and oblivious routing:
Chekuri and Jain~\cite{CJ24} demonstrated that $\cD^{(1)}$-routers---the hop-constrained
analogue of R\"{a}cke's cut trees~\cite{GHZ21}---serve as a powerful LP-rounding primitive,
reducing multicommodity buy-at-bulk set connectivity and fault-tolerant network design to
hop-constrained tree routing. We note that the framework of~\cite{CJ24} also gives LP-relative
guarantees, including integrality-gap bounds for buy-at-bulk problems and hop-constrained
Steiner forest; this feature is not known for other approaches to these problems.

\paragraph*{Our improvements.}
Our improved stochastic Ramsey tree embedding (\Cref{thm:main_ultra}) yields improvements for all of
the above.
Much like how classical improvements in stochastic tree embeddings translated into tighter bounds
for standard oblivious routing \cite{Racke08}, our new h.c.\ embeddings improve the h.c.\ oblivious
routing of \cite{GHZ21}.
Specifically, we improve the hop-stretch from $O(\log^7 n)$ to $\tilde{O}(\log^5 n)$, and we
remove the dependence on $\red{h}$ from the congestion approximation, improving it from
$O(\log^2 n\cdot\log^2(\red{h}\log n))$ to $\tilde{O}(\log^2 n)$; this is an
$\tilde{\Omega}(\log^2 n)$-factor gain in both parameters whenever $\red{h}\ge n^{\Omega(1)}$
(\Cref{cor:ImprovedRouting}).
These improvements propagate directly through the frameworks of \cite{HWZ21}, \cite{ZHR23}, and
\cite{CJ24}, yielding improved shortcut quality for universally-optimal distributed algorithms,
improved completion-time competitiveness for sparse semi-oblivious routings, and---by sharpening the
congestion and dilation of $\cD^{(1)}$-routers (\Cref{cor:ImprovedD1Router})---tighter approximation
guarantees for hop-constrained network design.

\Cref{tab:intro-applications} summarizes all of the above improvements.
Our improved oblivious routing also propagates to universally-optimal distributed
algorithms~\cite{HWZ21} and sparse semi-oblivious routings~\cite{ZHR23,HPR0Z24}; since those works
stated their bounds as unspecified polylogarithmic factors, we do not list explicit improved bounds
here.

\begin{table}[ht]
\centering
\renewcommand{\arraystretch}{1.2}
\begin{tabular}{|l|c|c|l|}
    \hline
    \textbf{Problem} & \textbf{Congestion / Cost Apx.} & \textbf{Hop Apx.} & \textbf{Ref} \\ \hline
    \multicolumn{4}{|c|}{\textbf{Hop-constrained oblivious routing}} \\ \hline
    H.C.\ Oblivious Routing
      & $O(\log^2 n\cdot\log^2(h\log n))$
      & $O(\log^7 n)$
      & \cite{GHZ21} \\ \hline
    \rowcolor[HTML]{EFEFEF} H.C.\ Oblivious Routing
      & $\tilde{O}(\log^2 n)$
      & $\tilde{O}(\log^5 n)$
      & \Cref{cor:ImprovedRouting} \\ \hline
    $\cD^{(1)}$-router
      & $O(\log n\cdot\log\frac{\log n}{\eps})$
      & $O(\frac{\log^3 n}{\eps})$
      & \cite[Lem.~3.7]{GHZ21} \\ \hline
    \rowcolor[HTML]{EFEFEF} $\cD^{(1)}$-router
      & $\tilde{O}(\log n)$
      & $\tilde{O}(\frac{\log^2 n}{\eps})$
      & \Cref{cor:ImprovedD1Router} \\ \hline\hline
    \multicolumn{4}{|c|}{\textbf{Buy-at-Bulk \& Fault-Tolerant Network Design}} \\ \hline
    BaB Set Connectivity
      & $O(\log D \cdot \log^7(nr))$
      & ---
      & \cite[Thm~1.1]{CJ24} \\ \hline
    \rowcolor[HTML]{EFEFEF} BaB Set Connectivity
      & $\tilde{O}(\log D \cdot \log^6(nr))$
      & ---
      & \Cref{cor:BaBSC} \\ \hline
    Fault-HCND, single-source
      & $O(k^3 \log^6 n)$
      & $O(k^k \log^3 n)$
      & \cite[Thm~1.3]{CJ24} \\ \hline
    \rowcolor[HTML]{EFEFEF} Fault-HCND, single-source
      & $\tilde{O}(k^3 \log^5 n)$
      & $\tilde{O}(k^k \log^2 n)$
      & \Cref{cor:FaultHCND} \\ \hline
    Fault-HCND, $k{=}2$
      & $O(\log^6 n \cdot \log^2 r)$
      & $O(\log^3 n \cdot \log r)$
      & \cite[Thm~1.4]{CJ24} \\ \hline
    \rowcolor[HTML]{EFEFEF} Fault-HCND, $k{=}2$
      & $\tilde{O}(\log^5 n \cdot \log^2 r)$
      & $\tilde{O}(\log^2 n \cdot \log r)$
      & \Cref{cor:FaultHCND} \\ \hline
\end{tabular}
\caption{Applications of \Cref{thm:main_ultra}: improved hop-constrained oblivious routing and
network design bounds. Here $D$ is the maximum demand, $r$ is the number of demand pairs, and $k$ is
the fault-tolerance (connectivity) parameter.}
\label{tab:intro-applications}
\end{table}

\subsection{Further related work}\label{subsec:related}
Approximation algorithms for network design problems with hop constraints (e.g.\ bounded depth
Steiner tree) were extensively studied \cite{Rav94,KP97,MRSRRH98,AFHKRS05,KLS05,KP09,HKS09,KS16}.
We refer to \cite{HHZ21,Fil21} for summary and the approximations using h.c.\ tree embeddings.
H.c.\ network design problems (in particular h.c.\ routing) received considerable attention from the
operations research community, see
\cite{WA88,Gou95,Gou96,Voss99,GR01,GM03,AT11,RAJ12,BFGP13,BHR13,BFG15,TCG15,DGMG16,Lei16,BF18,DMMY18} for a sample of papers.
See \cite{Fil21} for h.c.\ compact routing, and distance labeling/oracle.

\paragraph{Hop-constrained shortest paths and hopsets.}
Hop-constrained distances appear in many algorithmic contexts.
Hopsets---auxiliary edges that reduce the number of hops needed to approximate shortest paths---were
introduced by Cohen~\cite{Cohen00} for parallel SSSP (see also~\cite{EN19hop,ASZ20}).
For directed graphs, Kogan and Parter~\cite{KP22} broke the $\tilde{O}(\sqrt{n})$ barrier for
shortcut sets; Bernstein and Wein~\cite{BW23} closed the gap between directed hopsets and shortcut
sets.
Directed LDDs~\cite{BFHL25,LMR26}, on which our construction builds, are closely related.
Kociumaka and Polak~\cite{KP23} established fine-grained reductions for exact hop-bounded shortest paths.
Hop-bounded distances also serve as a key tool for negative-weight
SSSP~\cite{BNW22,Fineman24,HJQ25}.

\paragraph{General length constraints.}
There has been a large body of recent work on length-constrained graph problems.
Length-constrained expander decompositions, introduced by Ghaffari, Haeupler, and
Zuzic~\cite{GHZ21}, generalize the classical expander decomposition paradigm to handle edge
lengths, and have led to several breakthroughs in fast graph
algorithms~\cite{HHT24,BHHT26}.
Length-constrained flows and cuts have likewise attracted significant attention, with efficient
algorithms for maximum length-constrained flows and disjoint
paths~\cite{HHS23}, as well as extensions to directed graphs and vertex-capacitated
settings~\cite{HLSW25}.
These tools have found applications ranging from dynamic distance
oracles~\cite{HLS24dyn} to near-optimal parallel multi-commodity
flow~\cite{HJLSW25}.
Our results naturally extend to this length-constrained setting:
we present them in terms of hop constraints for concreteness and simplicity, but our constructions
never exploit the fact that hops are unit-weight. Replacing hops by arbitrary non-negative edge
lengths throughout yields the same guarantees with $h$ replaced by the length bound~$L$.
Constraint lengths may be exponentially large, as the analysis only uses their additivity; the
polynomial-boundedness assumption applies only to the edge weights $w$.

\section{Technical ideas}
\subsection{General framework and historical context}
An HST $H$ is a hierarchical partition of the vertex set
(see \Cref{def:ultra}).
Each internal node has some label, and is identified with the cluster containing all its descendant vertices. We will
usually abuse notation and regard clusters as internal nodes.
The distance between two vertices $u,v$ (leaves in $H$) is the label of their lowest common ancestor.
Furthermore, given a cluster $X$, we can assume that the label of the node it represents is
$\diam_G(X)$ (as the embedding has to be dominating, and there is no reason to pick any larger
label).
In other words, for two vertices $u,v$, let $X$ be the minimal cluster in $H$ containing them both (a.k.a.\
their LCA in $H$),
then $d_H(u,v)=\diam_G(X)$.
For the rest of this section, for simplicity,
we will assume that
there is an $\red{h}$-hop path between every pair of vertices (thus distances are finite).

\begin{wrapfigure}{r}{0.35\textwidth}
	\begin{center}
		\vspace{-30pt}
		\includegraphics[width=0.95\textwidth]{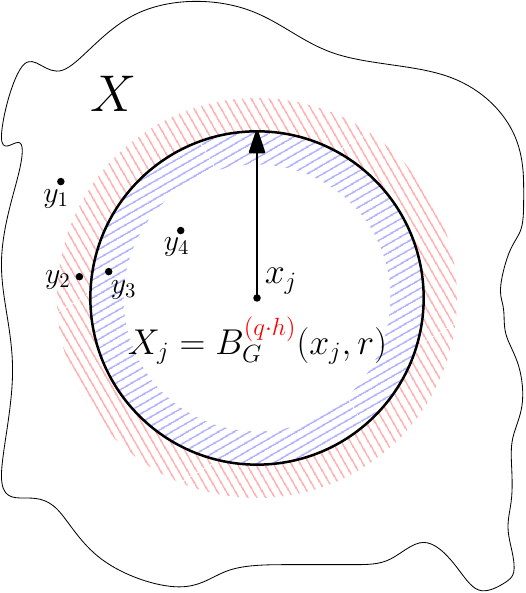}
		\vspace{-15pt}
	\end{center}
	\vspace{-10pt}
\end{wrapfigure}
The focus of the current work, as well as of all the previous papers, is recursive algorithms
creating this hierarchical partition.
To ensure low distortion, we need to ensure that nearby vertices are not separated. This is the
reason the saved set is introduced.
Consider, for example, the illustration on the right.
The algorithm is currently running on a cluster $X$, and it carves a new cluster
$X_j=B_G\rhop{q\cdot h}(x_j,r)$, the ball around $x_j$ with distance radius $r$ and hop-radius
$q\cdot h$; equivalently, $X_j=\{u\in X : d_G\rhop{q\cdot h}(x_j,u)\le r\}$.
Denote by $\Delta$ the diameter of $X$.
Suppose that our goal is to get (worst-case) distortion $t$.
All the vertices that are close to the boundary of the ball have to be discarded, as they might
suffer huge distortion.
Specifically, the blue area on the right is the annulus $X_j\setminus B_G\rhop{(q-1)\cdot
h}(x_j,r-\frac{\Delta}{t})$, while the red area is the annulus $B_G\rhop{(q+1)\cdot
h}(x_j,r+\frac{\Delta}{t})\setminus X_j$.
All the vertices in these annuli are excluded from the saved set $M$.
Indeed, it might be that $d_G\rhop{h}(y_2,y_3)=\delta$ (for arbitrarily small $\delta$), and thus their
distortion $d_H(y_2,y_3)=\Delta\gg d_G\rhop{h}(y_2,y_3)$ is unbounded.
On the other hand, as both $y_1,y_4$ are not in these annuli, we can conclude that
$d_G\rhop{h}(y_1,y_4)\ge\frac\Delta t$, and thus the distortion is at most $t$:
$d_H(y_1,y_4)=\Delta\le t\cdot d_G\rhop{h}(y_1,y_4)$.
Thus, to get a Ramsey-type embedding, the challenge is to carve balls with sparse boundaries.

The approach of \cite{HHZ21} followed the stochastic tree embedding of \cite{Bar96}.
Specifically, for every scale $\Delta$, \cite{HHZ21} constructed a mixture metric that well
approximates $\red{h}$-hop distances at the $\Delta$-scale.
On top of this mixture metric, \cite{HHZ21} used off-the-shelf LDD (low diameter decomposition) that
ensures a partition into clusters of diameter at most $\Delta/2$. For a target distortion $t$, the
probability that a vertex belongs to the discarded boundary above was $O(\frac{\log n}{t})$.
As there are $\log n$ scales overall, by a union bound, the probability that a vertex is discarded
is at most $O(\frac{\log^2 n}{t})$. By fixing the distortion guarantee $t=O(\frac{\log^2 n}{\eps})$,
\cite{HHZ21} obtain exclusion probability $\eps$.
The hop-stretch followed similar lines.

The analysis of the expected distortion also follows the lines of \cite{Bar96}.
Fix two vertices $u,v$, and scale $2^i$. By standard LDD properties, the probability that $u,v$ are
separated into different clusters is at most $O(\log n)\cdot\frac{d_G\rhop{h}(u,v)}{2^i}$. If they
are separated, the distance between them in the HST will be $2^i$, and by summing over all the
scales we get
\[
\E\left[d_{T,M}(u,v)\right]\le\sum_{i}\Pr\left[u,v\text{ separated at scale
}2^{i}\right]\cdot2^{i}\le\sum_{i}O(\log
n)\cdot\frac{d_{G}\rhop{h}(u,v)}{2^{i}}\cdot2^{i}=O(\log^{2}n)\cdot d_{G}\rhop{h}(u,v)~.
\]
On top of \cite{Bar96}, \cite{HHZ21} had an additional observation: for very large scales $\Delta$
where $\Delta>\eps^{-1}\cdot O(\log n)\cdot d_{G}\rhop{h}(u,v)$, if $u$ and $v$ are separated, then
necessarily they will be close to the boundary, and thus excluded from the saved set $M$.
Thus, there are only $\log \left(\frac{\log n}{\eps}\right)$ scales where $u,v$ can be separated
without being excluded.
Following the inequality above, the expected distortion is $O(\log n\cdot \log \left(\frac{\log
n}{\eps}\right))$.

The approach of Filtser \cite{Fil21} was more sophisticated.
\cite{Fil21} constructed two (different) deterministic algorithms, with some (implicit) potential
functions.
These algorithms were similar to previous deterministic constructions of Ramsey-type embeddings:
\cite{ACEFN20} and \cite{Bar21}.
\cite{Fil21} showed that given some weight function over the vertices, one can construct
(deterministically) an HST with distortion and hop-stretch $\eps^{-1}\cdot\tilde{O}(\log n)$, while
the excluded vertices constitute only an $\eps$ fraction of the total weight.
To get the main stochastic result (with exclusion probability $\eps$), \cite{Fil21} used the MWU
algorithm (multiplicative weights update, alternatively, minimax).
A similar approach should work also for expected distortion (see, e.g., \cite{Bartal98}).
That is, fix some weight function over all vertex pairs, and get $\tilde{O}(\log n)$ average
distortion w.r.t.\ the given weights. Then use MWU to obtain a distribution with expected distortion
$\tilde{O}(\log n)$.
However, our goal in this paper is to simultaneously get Ramsey-type guarantees and small expected
distortion.
Thus, following \cite{Fil21}'s approach, one would have to simultaneously optimize two different
(and seemingly unrelated) target functions: one w.r.t.\ vertex weights and size of the saved set,
and the other w.r.t.\ weights over vertex pairs and average distortion—a task that seems to be quite
difficult.

\paragraph*{Our approach.}
In this paper we take a different approach.
Our algorithm is purely random (like \cite{HHZ21}), and is based on the so-called Seymour trick
\cite{Seymour95}.
Our algorithm is inspired by the recent stochastic embedding of digraphs into DAGs of Filtser
\cite{Fil26} (and the directed LDD of Bringmann, Fischer, Haeupler, and Latypov \cite{BFHL25}, on
which \cite{Fil26} is based).
The main technical novelty of the current paper is as follows:
We show that the \EMPH{ball carving} approach can be used to simultaneously obtain expected
distortion and Ramsey-type guarantees. Moreover, it is possible to do so while respecting hop
constraints.
Best of all: we can do so while obtaining optimal (up to second-order terms) guarantees in all three
aspects.

Ball carving is the natural approach for tree embeddings: given a cluster $X$, sequentially carve
balls $X_1,\dots,X_q$. The balls are carved by sampling radii independently with an exponential
distribution.
This approach was successfully used for stochastic tree embeddings \cite{Bar96,Bartal98,Bartal04},
and separately for Ramsey-type embeddings \cite{BBM06,ACEFN20,Bar21}.
This is the first paper where expected distortion and Ramsey-type guarantees are obtained
simultaneously based on ball carving.
The main alternative is the FRT framework \cite{FRT04}, 
based on a single random permutation and shift. 
The FRT embedding has both (essentially optimal) expected distortion \cite{FRT04} and Ramsey-type guarantees \cite{MN07,BGS16}.
However, FRT-style embeddings are less adaptable: no analogue is known for hop constraints,
stochastic embedding into spanning trees \cite{EEST08,ABN08-focs,AN19}, 
or stochastic embedding of digraphs into DAGs
\cite{AHW25,Fil26}, all of which are handled by ball-carving methods.

Our main insight is that protecting individual vertices and controlling distances between surviving pairs can use the same measure of progress through the hierarchy.
We sample the radii using a distribution which depends on the size range of the balls being carved, and charge both vertex exclusion and the expected distortion to the shrinkage of recursive clusters.
This links two requirements that appear unrelated in the weighted formulation of \cite{Fil21}, while allowing the main accounting to follow cluster shrinkage rather than accumulate losses over distance scales as in \cite{HHZ21}.
The resulting hierarchy can be sampled directly, and stronger protection of vertices does not worsen its expected-distortion guarantee, even under hop constraints.

\subsection{Proof sketch under a simplifying assumption}
\begin{figure}[t]
	\centering
	\includegraphics[width=0.45\textwidth]{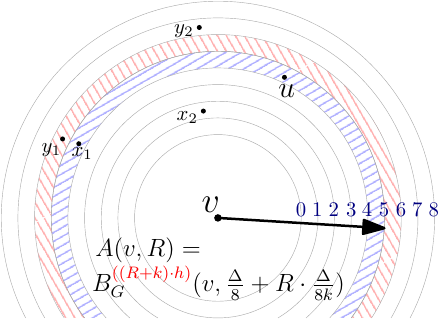}
	\caption{Illustration of the carving of balls from a cluster $X$ with scale parameter $\Delta$.
		The algorithm samples a radius parameter $R\in [0,k)$, and carves the ball $A(v,R)$. Here $u\in
A(v,5)\setminus A(v,4)$. If we sample $R\le 3$, $u$ is unaffected. For $R=4$, $u$ will remain
unclustered, but will be excluded from the saved set.
		For $R=5$, $u$ will join the cluster (and be excluded). For $R\ge 6$, $u$ will join the new
cluster and remain in the padded vertex set.
		$x_1,y_1$ belong to consecutive annuli, and thus in case they are separated, both of them will be excluded.
		$x_2,y_2$ are further apart; if we choose $R\in\{3,4,5\}$ then $x_2,y_2$ will be separated without being excluded (for now).
	}
	\label{fig:BallCarveTech}
\end{figure}

In the remainder of the section we will provide a proof of \Cref{thm:main_ultra}, while making some
simplifying assumptions.
Let $\EMPH{N}=|V|$ be the cardinality of the global vertex set. Fix
$\EMPH{k}=\frac{2c}{\eps}\cdot\ln N$ (for some large enough constant $c$).
The algorithm is recursive. Suppose that currently we are running
the algorithm on a cluster $\EMPH{X}\subseteq V$, of cardinality $\EMPH{n}=|X|$.
For integer $R$, and vertex $v\in X$, denote $\EMPH{A(v,R)}=B_{G}\rhop{(R+k)\cdot
h}\left(v,\frac{\Delta}{8}+R\cdot\frac{\Delta}{8k}\right)$.
In our ball-carving process we will pick some center $v\in X$ and
integer $R\in[0,k)$, and create the cluster $A(v,R)$. The vertices
in the annuli $A(v,R+1)\setminus A(v,R-1)$ will be excluded from the saved set.
See \Cref{fig:BallCarveTech} for illustration.
We will continue to carve balls over the remaining vertices (i.e. over $X\setminus A(v,R)$) until all the vertices are clustered. We
will then recurse on each created cluster.

In this technical ideas section we make the following simplifying assumption.
Fix a sufficiently large integer \EMPH{$\mu$}. Suppose that, miraculously, whenever the algorithm
chooses a center $v$ during the carving process (with respect to the current remaining vertex set),
the entire range of possible balls around $v$ has cardinality in a prescribed window:
$\frac{n}{\mu^{2}}\le |A(v,0)|\le |A(v,k)|\le \frac{n}{\mu}$.
Thus, after sampling any radius parameter $R\in[0,k)$, the actually created cluster $A(v,R)$ has
cardinality between $\frac{n}{\mu^{2}}$ and $\frac{n}{\mu}$.
In particular, the number of created clusters is at most $\mu^{2}$.

We will choose the radii $R$ using a geometric distribution with parameter
$\EMPH{p}=\frac{c}{k}\cdot\ln\mu$. In fact, to ensure that $R<k$ we
will have to use a truncated geometric distribution (formally, we analyze geometric radii
pre-sampled for all potential balls and condition on all of them being smaller than $k$; see
\Cref{subsec:analysis}). However, as we carve at most
$\mu^{2}$ balls, truncated and real geometric distributions are almost identical. Indeed, if we were to use non-truncated geometric distributions, the probability that we will sample $R\ge k$ in any of the carved balls is
bounded by $\mu^{2}\cdot(1-p)^{k}\le\mu^{2}\cdot e^{-p\cdot k}=\mu^{2}\cdot
e^{-c\cdot\ln\mu}=\mu^{2-c}$,
which is rather small (for a large enough constant $c$).
For the sake of simplicity, in what follows we will use a real geometric distribution
and rely on its memoryless property, namely that conditioning on $R\ge a$ leaves the
residual $R-a$ geometrically distributed, while still allowing ourselves to enjoy all
 the benefits of truncation 
 (that is, assuming $R<k$ for the size and diameter analysis).

\paragraph*{Hop-stretch.}
All created balls will have radius $\frac{\Delta}{8}+R\cdot\frac{\Delta}{8k}\le\frac{\Delta}{4}$,
and
hop-radius $(R+k)\cdot h\le2k\cdot h$. In particular, for every $x,y\in A(v,R)$
it holds that $d_{G}\rhop{4k\cdot h}\left(x,y\right)\le d_{G}\rhop{2k\cdot
h}\left(x,v\right)+d_{G}\rhop{2k\cdot h}\left(v,y\right)\le\frac{\Delta}{4}+\frac{\Delta}{4}=\frac{\Delta}{2}$.
The label created for each newly created cluster will be $\frac{\Delta}{2}$.
Thus, it will be enough to take hop-stretch $\beta=4k=\eps^{-1}\cdot O(\log n)$
to ensure that for every $x,y\in V$, $d_{G}\rhop{4k\cdot h}\left(x,y\right)\le d_{T}(x,y)$.

\paragraph*{Distortion.}
Consider a pair of vertices $x,y$, and suppose that they were separated in
the current iteration of the algorithm (otherwise the distortion bound
will follow inductively).
Then $d_{T}(x,y)=\Delta$. If $d_{G}\rhop{h}\left(x,y\right)\ge\frac{\Delta}{8k}$,
then the distortion is at most $\frac{d_{T}(x,y)}{d_{G}\rhop{h}\left(x,y\right)}\le\frac{\Delta}{\nicefrac{\Delta}{8k}}=8k=\eps^{-1}\cdot O(\log n)$.
Otherwise, $d_{G}\rhop{h}\left(x,y\right)<\frac{\Delta}{8k}$. Suppose
w.l.o.g.\ that $x\in A(v,R)$ and $y\notin A(v,R)$ (i.e., $A(v,R)$ is the cluster separating $x$ and $y$).
It holds that $d_{G}\rhop{(R+1+k)\cdot h}(v,y)\le d_{G}\rhop{(R+k)\cdot
h}(v,x)+d_{G}\rhop{h}(x,y)\le\frac{\Delta}{8}+R\cdot\frac{\Delta}{8k}+\frac{\Delta}{8k}=\frac{\Delta}{8}+(R+1)\cdot\frac{\Delta}{8k}$,
implying that $y\in A(v,R+1)$. It follows that $y\in A(v,R+1)\setminus A(v,R)$,
and thus $y$ is excluded. A similar argument shows $x\in A(v,R)\setminus A(v,R-1)$.
Thus, both $x,y$ are excluded, and we do not have to provide any distortion guarantee.

\paragraph*{Exclusion probability.}
Set $\brick{f(n)}=\frac{2c}{k}\cdot\ln n$. We argue by induction that
the exclusion probability is at most $f(n)$. Note that $f(N)=\frac{2c}{\frac{2c}{\eps}\cdot\ln
N}\cdot\ln N=\eps$,
thus once this is proven we are done. Fix a vertex $u$, and think of
the creation of a cluster $A(v,R)$ as a gradual process of coin flips.
Starting from $R=0$, each time we get a head (with probability $1-p$)
we increase $R$ by $1$. Once we get a tail, we stop. From the point
of view of $u$, we care about the first time when $u$ is affected (see \Cref{fig:BallCarveTech} for
illustration).
This will happen when for some center $v$, $u$ will be in the outer ring. Now, if $R$ will increase
at least
twice, $u$ will be padded in the current level. Otherwise it will
be excluded. So $u$ is excluded only if it either
falls in one of the two boundary annuli, or is excluded in future
steps.
By the memoryless property, the probability of falling in one of the two excluded annuli is at most
$p+(1-p)\cdot p\le2p$.
Otherwise, if $u$ is not excluded in the current level, then $u$ will belong to a cluster $X_j$ of
size at most $\frac n\mu$. Using the induction hypothesis, the probability that $u$ will be excluded
in future levels is bounded by $f(|X_j|)\le f(\frac n\mu)$.
We conclude:
\begin{align*}
	\Pr\left[u\text{ excluded}\right] & \le\Pr\left[u\text{ is in one of the bad annuli}\right]+\Pr\left[u\text{ excluded in future levels}\right]\\
	& \le2p+f(\frac{n}{\mu})=\frac{2c}{k}\cdot\ln\mu+\frac{2c}{k}\cdot\ln\frac{n}{\mu}=\frac{2c}{k}\cdot\ln n=f(n)~.
\end{align*}

\paragraph*{Expected distortion.}
Set $\EMPH{g(n)}=8c\cdot\ln n=O(\log n)$. We argue by induction that
the expected distortion is at most $g(n)$. That is, for every $x,y\in X$,
$\mathbb{E}\left[d_{T,M}(x,y)\right]\le g(n)\cdot d_{G}\rhop{h}(x,y)$.

Fix two vertices $x,y$, and let $\brick{\chi}=\frac{d_{G}\rhop{h}(x,y)}{\nicefrac{\Delta}{8k}}$.
Note that if $\chi\le1$, then if the algorithm separates $x$ and
$y$, then following the discussion in the distortion analysis, both of them will be excluded, and we are done.
If $x,y$ are not separated, the expected distortion follows by induction.
We will thus assume $\chi\ge1$.
Following the exclusion probability analysis, we gradually grow the radii, and can focus on the
first time where either $x$ or $y$ is affected.
Suppose that happens when we carve a ball around the center $v$.
Let \EMPH{$\rho_x$} and \EMPH{$\rho_y$} be the minimum indices such that $x\in A(v,\rho_x)$ and
$y\in A(v,\rho_y)$. Assume w.l.o.g.\ that $\rho_x\le\rho_y$.
Note that $\rho_y\le\rho_x+\chi$. Indeed,
\[
d_{G}\rhop{(\rho_{x}+\chi+k)\cdot h}(v,y)\le d_{G}\rhop{(\rho_{x}+k)\cdot h}(v,x)+d_{G}\rhop{\chi\cdot
h}(x,y)\le\frac{\Delta}{8}+\rho_{x}\cdot\frac{\Delta}{8k}+\chi\cdot\frac{\Delta}{8k}=\frac{\Delta}{8}+(\rho_{x}+\chi)\cdot\frac{\Delta}{8k}~.
\]
The vertices $x$ and $y$ will be separated only if we sample $R\in [\rho_x,\rho_y)$.
As we assume that either $x$ or $y$ is affected, it follows that $R\ge\rho_x-1$.
Note that if $R=\rho_x-1$, then $x$ will be excluded and $d_{T,M}(x,y)=0$. We thus can assume $R\ge
\rho_x$. It follows:
\[
\Pr\left[x,y\text{ are separated}\mid R\ge\rho_{x}\right]=\Pr\left[R<\rho_{y}\mid
R\ge\rho_{x}\right]\le (\rho_{y}-\rho_{x})\cdot p\le \chi\cdot p~.
\]
On the other hand, if $x,y$ are not separated, they will belong to the same cluster $X_j$ of size at
most $\frac n\mu$.
Using the induction hypothesis, the expected distortion in this case is bounded by $g(|X_j|)\le
g(\frac n\mu)$.
We conclude:
\begin{align*}
	\mathbb{E}\left[d_{T,M}(x,y)\right] & \le\Pr\left[x,y\text{ are separated}\right]\cdot\Delta+\mathbb{E}\left[d_{T,M}(x,y)\mid x,y\text{ are not separated}\right]\\
	& \le\chi\cdot p\cdot\Delta+g(\frac{n}{\mu})\cdot d_{G}\rhop{h}(x,y)\\
	& =\frac{d_{G}\rhop{h}(x,y)}{\nicefrac{\Delta}{8k}}\cdot\frac{c}{k}\cdot\ln\mu\cdot\Delta+8c\cdot\ln\frac{n}{\mu}\cdot d_{G}\rhop{h}(x,y)\\
	& =8c\cdot\ln\mu\cdot d_{G}\rhop{h}(x,y)+8c\cdot\ln\frac{n}{\mu}\cdot d_{G}\rhop{h}(x,y)\\
	& =8c\cdot\ln n\cdot d_{G}\rhop{h}(x,y)\quad=\quad g(n)\cdot d_{G}\rhop{h}(x,y)~.
\end{align*}

\paragraph*{Removing the simplifying assumption.}
To remove the assumption that the size of all the created clusters is between $\frac{n}{\mu^2}$ and
$\frac{n}{\mu}$, the algorithm is divided into $\log\log n$ phases, where in each phase we only
carve balls for which the size guarantee holds. This introduces additional $\log\log n$ factors to
our analysis.

\subsection{Lower Bounds}
\begin{itemize}
	\item \Cref{thm:hop-stretchLB}:  Exclusion probability $\eps$ implies $\eps^{-1}\cdot\Omega(\log(\eps n))$ hop-stretch.
	Fix $\red{h}=1$.
	We begin with a constant degree expander where every edge is replaced by a $\Theta(\eps^{-1})$ length path.
	After excluding an $\eps$ fraction of the vertices, a path between vertices at distance $\eps^{-1}\cdot\Omega(\log(\eps n))$ survives. 
	The triangle inequality implies that there is a pair of vertices at distance  $\eps^{-1}\cdot\Omega(\log(\eps n))$ at finite distance. $\eps^{-1}\cdot\Omega(\log(\eps n))$ hop-stretch follows.
	Note that this lower bound holds w.r.t. embeddings into an arbitrary metric space (and not only trees).
	
	\item \Cref{thm:ExpectedDIstortionLB}: Stochastic embedding into trees has expected distortion $\Omega(\log n)$, even if $\eps$ exclusion probability is allowed.
	Our proof follows the lines of Bartal's \cite{Bar96} $\Omega(\log n)$ lower bound on expected distortion. 
	Given a metric, stochastic decomposition is a distribution over partitions of the point set into clusters of small diameter, such that nearby vertices are likely to be clustered together. This probability is governed by the Lipschitz parameter.
	There is an $\Omega(\log n)$ gap between the Lipschitz parameters of trees and expanders.
	Bartal shows that if expanders embed into trees with expected distortion $o(\log n)$, one can construct stochastic decomposition for them with Lipschitz parameter $o(\log n)$, which is impossible.
	We show that even if one allows the stochastic decomposition to exclude $\eps$ fraction of the vertices, there is still an $\Omega(\log n)$ gap between the respective Lipschitz parameters of trees and expanders.
	This corresponds to stochastic embeddings with exclusion probability $\eps$, the lower bound follows.

	\item \Cref{thm:distortionLB}: Ramsey-type embedding into a tree that excludes $\eps n$ vertices has distortion $\eps^{-1}\cdot\Omega(\log(\eps n))$.
	The lower bound holds for classical Ramsey-type embeddings (regardless of h.c.).
	We begin with a graph $G'$ which is obtained by taking a constant degree expander with girth $\Omega(\log n)$, and replacing  every edge by a $\Theta(\eps^{-1})$ length path.
	$G'$ has $N=O(\eps^{-1}\cdot n)$ vertices and girth $g'=\eps^{-1}\cdot\Omega(\log n)=\eps^{-1}\cdot\Omega(\log (\eps N))$.
	The Euler characteristic of a connected graph $H$ is $\chi(H)=|E(H)|-|V(H)|+1$.
	That is, $\chi(G')=\Omega(n)$ (as subdivision does not change the Euler characteristic), while 
	for every tree $T$, $\chi(T)=0$.
	Consider a Ramsey-type embedding of $G'$ into a tree $T$ that excludes at most $O(\eps N)=O(n)$ vertices with distortion $t$.
	We transform $T$ into a graph $H$ by adding all the excluded vertices (together with edges to all their neighbors).
	As a result, the distortion of the embedding from $G'$ to $H$ is at most $t$, while the Euler characteristic of $H$ is $\chi(H)= O(\eps N)=O(n)<\chi(G')$, i.e., smaller than that of $G'$.
	A theorem of Rabinovich and Raz \cite{RR98} implies that the distortion in such a case is proportional to the girth $t=\Omega(g')=\eps^{-1}\cdot\Omega(\log (\eps n))$, giving the claimed bound.
	We also provide an additional elementary proof (not using the topological argument of \cite{RR98}).
\end{itemize}

\section{Preliminaries}\label{sec:prelim}

$\tilde{O}$ notation hides polylogarithmic factors, that is $\tilde{O}(g)=O(g)\cdot\polylog(g)$.
Consider an undirected weighted graph $G=(V,E,w)$, and hop parameter $\red{h}$.
A graph is called unweighted if all its edges have unit weight.
Sometimes we will abuse notation and write $G$ instead of $V$.
In general, in the input graphs we will assume that all weights are finite positive polynomial
numbers, while in our output graphs we will also use $\infty$ as a weight (this will represent that
either vertices are disconnected or every path between them has more than $\red{h}$ hops).
The minimum allowed weight is $1$ (this is w.l.o.g.\ due to scaling).
$d_{G}$ denotes the shortest-path metric in $G$, i.e., $d_G(u,v)$ equals the minimal weight of a path between $u$ and $v$.
$B_G(v,r)=\{u\mid d_G(u,v)\le r\}$ is the closed ball around $v$ of radius $r$.
The diameter of a subset $X$ is $\diam_G(X)=\max_{u,v\in X}d_G(u,v)$, the maximum pairwise distance.
For a subset $A\subseteq V$ of vertices, $G[A]=(A,E_A=E\cap\binom{A}{2},w_{\upharpoonright E_{A}})$ denotes the subgraph induced by $A$. We also write $\diam(A)$ for $\diam_G(A)$.%
\footnote{This is often called \emph{weak} diameter. A related notion is the \emph{strong} diameter
of a cluster $A$, defined as $\max_{u,v \in A}d_{G[A]}(u,v)$. Note that for a metric space, weak and
strong diameter are equivalent. See \cite{Fil19padded}.}

An ultrametric $\left(Z,d\right)$ is a metric space satisfying a
strong form of the triangle inequality, that is, for all $x,y,z\in Z$,
$d(x,z)\le\max\left\{ d(x,y),d(y,z)\right\} $. The following definition
is known to be an equivalent one (see \cite{BLMN05}).
\begin{definition}[HST]\label{def:ultra}
An \EMPH{HST} (hierarchically separated tree) is a metric space $\left(Z,d_U\right)$ whose elements
are the leaves of a rooted labeled tree $T$. Each $z\in T$ is associated
with a label $\ell\left(z\right)\in[0,\infty]$ such that if $q\in T$ is a
descendant of $z$ then $\ell\left(q\right)\le\ell\left(z\right)$
and $\ell\left(q\right)=0$ iff $q$ is a leaf. The distance between
leaves $z,q\in Z$ is defined as $d_{U}(z,q)=\ell\left(\mbox{lca}\left(z,q\right)\right)$
where $\mbox{lca}\left(z,q\right)$ is the least common ancestor of
$z$ and $q$ in $T$.
\end{definition}
We allow the label $\infty$; it is used in \Cref{subsec:inftyDistance} to separate vertices at
infinite h.c.\ distance (equivalently, the HST is a disjoint union of HSTs with finite labels).

\paragraph{Metric Embeddings}
Classically, a metric embedding is defined as a function $f:X\rightarrow Y$ between the points of
two metric spaces $(X,d_X)$ and $(Y,d_Y)$.
A metric embedding $f$ is said to be \EMPH{dominating} if for every pair of points $x,y\in X$, it
holds that $d_X(x,y)\le d_Y(f(x),f(y))$.
The \EMPH{distortion} of a dominating embedding $f$ is $\max_{x \not= y\in
X}\frac{d_Y(f(x),f(y))}{d_X(x,y)}$.
A \EMPH{stochastic embedding} from metric space $(X,d_X)$ into a metric family $\cF$ is a
distribution $\cD$ over dominating embeddings from $X$ to $Y\in\cF$. We say that the stochastic
embedding $\cD$ has expected distortion $t$ if for every $x,y\in X$, $\E_{(f:X\rightarrow
Y)\sim\cD}\left[d_Y(f(x),f(y))\right]\le t\cdot d_X(x,y)$.
It is well known that every $n$-point metric space stochastically embeds into HSTs with expected
distortion $O(\log n)$ \cite{FRT04,Bartal04}, which is also tight \cite{Bar96}.

A \EMPH{Ramsey-type} embedding from $(X,d_X)$ to $(Y,d_Y)$
is a pair $(f,M)$ where $f$ is a dominating embedding from $X$ to $Y$, and $M\subseteq X$ is a
subset of the vertex set, called the \EMPH{saved set}.
We say that a dominating Ramsey-type embedding has distortion $t$ if $\forall x\in M, y\in X$,
$d_Y(f(x),f(y))\le t\cdot d_X(x,y)$.
That is, $f$ has worst-case distortion at most $t$ w.r.t.\ the $M$ vertices.\footnote{Originally,
the distortion requirement was only w.r.t.\ vertex pairs in $M$. However, in the case of embedding
into HST, these two requirements are equivalent up to a constant. That is, if for a dominating HST
it holds that $\forall u,v\in M,~d_T(u,v)\le t\cdot d_X(u,v)$, then there is a dominating HST
$\tilde{T}$ such that $\forall u\in M,v\in X,~d_{\tilde{T}}(u,v)\le O(t)\cdot d_X(u,v)$.}
It is known that for every $n$-point metric space $(X,d_X)$ and integer $k\ge 1$, there is a
Ramsey-type embedding into an HST with distortion $O(k)$ and saved set of size $|M|\ge
\Omega(n^{1-\frac1k})$ \cite{MN07}.
Furthermore, it is known that for every $\eps\in(0,1)$, there is a distribution over Ramsey-type
embeddings into HSTs such that all the embeddings in the distribution have distortion $O(\frac{\log
n}{\eps})$, and every vertex $v$ belongs to the saved set with probability $\Pr[v\in M]\ge 1-\eps$
\cite{FL21}.

\sloppy \paragraph{Bounded hop distances}
Given a path $P=(v_0,v_1,\dots,v_q)$, $\hop(P)=q$ is the number of edges in $P$, also called
\brick{hops}. The $\red{h}$-hop distance between two vertices $u,v$ is
\[d_G\rhop{h}(u,v)=\min\{w(P)~\mid~P\mbox{ is a path between $u$ and $v$ with } \hop(P)\le \red{h}\}~.\]
If there is no path from $u$ to $v$ with at most $\red{h}$ hops, then $d_G\rhop{h}(u,v)=\infty$.
$\hop_G(u,v)=\min \left\{h \mid d_G\rhop{h}(u,v)<\infty\right\}$ is the minimal number of hops in a $u$-$v$ path.
The $\red{h}$-hop diameter of the graph is
$\diam\rhop{h}(G)=\max\{d_G\rhop{h}(u,v)\}$,
the maximum $\red{h}$-hop distance between a pair of vertices. Note that in many cases, it will be
$\infty$.
$B\rhop{h}_G(v,r)=\{u\mid d\rhop{h}_G(u,v)\le r\}$ is the $\red{h}$-hop-constrained ball around $v$ of radius $r$.
We also refer to $\red{h}$ in this context as \EMPH{hop-radius}.
The $\red{h}$-hop diameter of a subset $X$ is $\diam_G\rhop{h}(X)=\max_{u,v\in X}d_G\rhop{h}(u,v)$,
the maximum $\red{h}$-hop pairwise distance.
Following the discussion in the introduction, we study stochastic Ramsey-type embeddings, and also
allow hop-stretch.

\begin{definition}\label{def:Stochastic}A stochastic hop-constrained Ramsey-type embedding with hop
parameter $\red{h}$ from a weighted graph $G=(V,E,w)$ to a metric family $\cF$ is a distribution
$\cD$ over pairs $(f,M)$, where $f$ is a mapping from $G$ to a metric $(X,d_X)\in\cF$, and
$M\subseteq V$ is a \EMPH{saved set}.
\begin{itemize}
	\item $\cD$ has \EMPH{hop-stretch} $\red{\beta}$ if $\forall (f,M)\in\supp(\cD)$ and $u,v\in V$ it holds that \\\phantom{.}\hfill $d_G^{\red{(\beta\cdot h)}}(u,v)\le d_X(f(v),f(u))$.

	\item $\cD$ has \EMPH{distortion} $k$ if  $\forall (f,M)\in\supp(\cD)$,  $\forall u\in M$ and $\forall v\in V$ it holds that\\ $d_X(f(v),f(u))\le k\cdot d_G\rhop{h}(u,v)$. Sometimes for emphasis we call this worst-case distortion.

	\item $\cD$ has \EMPH{exclusion probability} $p$ if $\forall v\in V$,
$\Pr_{(f,M)\sim\cD}\left[v\notin M\right]\le p$. Accordingly, the \EMPH{inclusion probability} is
$1-p$.

	\item \sloppy $\cD$ has \EMPH{expected distortion} $t$ if $\forall u,v\in V$,
$\E[\brick{d_{X,M}(f(u),f(v))}]\le t\cdot d_G\rhop{h}(u,v)$. Here
$d_{X,M}(f(u),f(v))=d_{X}(f(u),f(v))$ if $u,v\in M$, and $d_{X,M}(f(u),f(v))=0$ otherwise (even if
$d_X(f(u),f(v))=\infty$).
\end{itemize}
\end{definition}

\section{Ramsey HC-embedding with small expected distortion}
In this section we prove our main \Cref{thm:main_ultra}, restated below for convenience.
\Cref{subsec:algorithm} is devoted to describing the algorithm for sampling HSTs from the distribution
described in \Cref{thm:main_ultra}. Then, \Cref{subsec:BasicProperties,subsec:analysis} are devoted
to the analysis.
\mainThm*

\subsection{Algorithm description}\label{subsec:algorithm}
The main algorithm, \texttt{Hop-Stochastic-Embedding}, is described in \Cref{alg:HCEmbeddingMain}.
\Cref{alg:HCEmbeddingMain} receives a weighted graph $G=(V,E,w)$, a set of active vertices
$X\subseteq V$, a set of \EMPH{padded vertices} $M\subseteq X$, and parameters $\red{h},\Delta$ for
hops and scale.
We assume that the minimum edge weight in $G$ is $2$. By scaling, this does not lose generality (the
constant $2$ is convenient in \Cref{lem:SaveProbability}).
In addition, we assume that (initially) all the edge weights are at most polynomial.
Denote $\Phi=\diam_G\rhop{h}(V)$. For now, we will assume that $\Phi$ is finite.
We may further assume that $\Phi$ is larger than some arbitrary constant, since otherwise the theorem is trivial.
This assumption is later removed in \Cref{subsec:inftyDistance}.
The algorithm is initiated with the call \texttt{Hop-Stochastic-Embedding}$(G,V,V,\red{h},\Phi)$.
The output of the algorithm will be an HST $U$ over $V$, and a subset $\hat{M}\subseteq V$ of
included vertices.

The algorithm is recursive: when the call $\texttt{Hop-Stochastic-Embedding}(G,X,M,\red{h},\Delta)$
is received, we treat $X$ as the current active set, and $M\subseteq X$ as the padded vertices. That
is, vertices that might still eventually be included. We call them padded, as until this point they
have been far from the boundary of all clusters containing them. We also recursively assume that
$\diam_G\rhop{2k\cdot(L+1)\cdot h}(X)\le\Delta$.
The algorithm partitions $X$ into clusters $\{X_i\}_{i=0}^s$ by calling the
\texttt{Single-Scale-Partition} procedure (\Cref{alg:SingleScalePartition}).
It is guaranteed that for each cluster $X_i$, $\diam_G\rhop{2k\cdot(L+1)\cdot
h}(X_i)\le\frac\Delta2$.
Each cluster $X_i$ also receives a subset $M_i\subseteq M\cap X_i$ of padded vertices. These are
vertices that were previously padded (i.e. belong to $M$), and are also far from the boundary of
$X_i$ (that is, $d\rhop{h}_G(M_i,X\setminus X_i)$ is large enough).
For every $i\in\{0,\dots,s\}$, the algorithm makes the recursive call
\texttt{Hop-Stochastic-Embedding}$(G,X_i,M_i,\red{h},\frac\Delta2)$ and obtains an HST $U_i$ over
$X_i$ with saved set $\hat{M}_i\subseteq M_i\subseteq X_i$. Let $r_{U_i}$ be the root of the HST
$U_i$.
Finally, the algorithm constructs an HST $U$ over $X$ by taking a root $r_U$ with label $\Delta$,
and connecting it to the HSTs $U_0,\dots,U_s$. That is, there is an edge from $r_U$ to
$r_{U_0},\dots,r_{U_s}$. The final saved set is $\hat{M}=\cup_{i=0}^s\hat{M}_i$.

\Cref{alg:SingleScalePartition}, \texttt{Single-Scale-Partition}, is the heart of our algorithm.
The algorithm uses many different parameters, set in \Cref{fig:parameters}.
Note that $\delta,L,k,\eps$ are global parameters, while all the others are functions of $n=|X|$ and
$\Delta$ (as well as of $|V|$ and $\Phi$).
The input set $X$ is also used as the active set of vertices, where during the algorithm vertices of
newly created clusters gradually cease to be active.
Similarly, the input set $M$ of padded vertices is updated during the algorithm, where each time we
create a new cluster the vertices of the new cluster $X_j$ are removed from $M$ (though they might
remain padded in $X_j$). Additionally, active vertices which are close to $X_j$ cease to be padded.

\texttt{Single-Scale-Partition} has $L$ phases, going down from phase $\ell=L$ to phase $1$. In the
$\ell$'th phase we iteratively carve balls. 
A center $x_j$ is chosen arbitrarily among all active vertices satisfying a certain density condition (see Line~\ref{line:WhileCurve}).
Then, an integer parameter $R\in[0,k)$ is sampled. 
The radius and hop-radius of the ball around
$x_j$ are linear functions of $R$: $A_\ell(x_j,R)$. For the minimum value $R=0$ we will get the ball
$A_\ell(x_j,0)=B_G\rhop{k\cdot\ell\cdot h}(x_j,r_{\ell-1})$, while for $R=k$ we get the ball
$A_\ell(x_j,k)=B_G\rhop{k\cdot(\ell+1)\cdot h}(x_j,r_{\ell})$.
The centers $x_j$ are chosen so that for every sampled value $R\in[0,k)$, the resulting ball
satisfies $\left|A_\ell(x_j,R)\right|\in\left[\frac{n}{\mu_{\ell-1}},\frac{n}{\mu_{\ell}}\right]$.
Here $\mu_\ell$ is a doubly exponentially decreasing function. Specifically, in the first executed
$L$-phase we are looking for balls with density $\Theta(n)$, while in the last executed $\ell=1$ phase
 we are looking for balls with density $O(1)$.
Once a parameter $R$ is sampled, a new cluster $X_j=A_\ell(x_j,R)$ is created. Its padded vertex set
$M_j$ is determined to be all the previously padded vertices that are far from the boundary:
$A_{\ell}(x_{j},R-1)\cap M$. All $X_j$ vertices cease to be active, while all still active vertices
in $A_{\ell}(x_{j},R+1)$ cease to be padded.
The parameter $R\in[0,k)$ is sampled using a \EMPH{truncated geometric distribution}
with parameter $p_\ell$. That is, the probability of choosing $R$ is proportional to
$(1-p_\ell)^{R}\cdot p_\ell$, or formally $\Pr[R]=\frac{(1-p_{\ell})^{R}\cdot
p_{\ell}}{1-(1-p_{\ell})^{k}}$.
\footnote{Many previous algorithms for metric embeddings, and stochastic decompositions, used
truncated exponential distributions.
Geometric/exponential distributions are useful due to their memoryless property. Their truncated
counterparts almost mimic this property, while additionally providing an upper bound on the
outcome.}

The $\ell$'th phase continues as long as there is some center $x_j$ fulfilling the density
requirement.
Once there is no such center, we move to the next $(\ell-1)$'th phase.
At the end, when phase $\ell=1$ is finished, all the remaining active/padded vertices are added to
the last cluster $(X_0,M_0)$.
It is guaranteed that this last special cluster (which is the only one which is not a carved ball)
has diameter at most $\frac\Delta2$ (see \Cref{clm:X0diam}).
The algorithm finishes by returning all the created clusters.

\begin{figure}[h]
\centering
\begin{tcolorbox}[
	colback=white,
	colframe=black!75!white,
	title=Parameter Definitions,
	fonttitle=\bfseries,
	arc=2mm %
	]
	\begin{itemize}[leftmargin=*, nosep] %
		\item $\brick{\Delta}$: diameter parameter.
		\item $\brick{\eps}$: input parameter for the exclusion probability. We guarantee $\forall v\in V,
\Pr[v\notin \hat{M}]\le\eps$.
		\item $\brick{L} := \lceil\log\log (|V|+1)\rceil$, the number of phases in our algorithm.
		\item $\brick{\delta} :=(\log(|V|+1))^{-2}$, error parameter (due to truncation).
		\item $\brick{k} :=\left\lceil \frac{4}{\eps}\cdot(1+2\delta)^{\log\Phi}\cdot\left(\ln|V|+\ln(\frac{2}{\delta})\cdot\log\Phi\right)\right\rceil $%
		: truncation parameter.%
		\item $\brick{r_0} := \frac{\Delta}{2^{L+4}}$ and $\brick{r_\ell} := r_{\ell-1} +
\frac{\Delta}{2^{L-\ell+4}} + \frac{\Delta}{8 L}$ (for $1 \leq \ell \leq L$), radii in the different
phases of the algorithm.
		\item $\brick{q_\ell} :=\frac{r_\ell-r_{\ell-1}}{k}$, discrete step size during the algorithm.
		\item $\brick{\mu_\ell} := 2^{2^{L-\ell}}$ (for $0 \leq \ell \leq L$), density parameter in the
different phases of the algorithm.
		\item $\brick{p_\ell} :=\frac{2}{k}\cdot\ln(\frac{2\mu_{\ell}}{\delta})$, parameter of the
geometric distribution for radius choice in the different phases of the algorithm.
	\end{itemize}
\end{tcolorbox}
\caption{Summary of the different parameters used in \Cref{alg:SingleScalePartition}:
\texttt{Single-Scale-Partition}.
	Here $n=|X|$ is the cardinality of the input active vertex set.
	$\Delta$ is an input parameter.
	Note that $\delta,L$ and $k$ are global parameters, depending on $|V|$, the number of vertices in
$G$, and $\Phi=\diam_G\rhop{h}(V)$ the aspect ratio.
$\mu_\ell,p_\ell$ are functions of $L,k,\delta$ (and thus also global).
	In contrast, $r_\ell$ and $q_\ell$ are all local parameters that also depend on $\Delta$.
}
\label{fig:parameters}
\end{figure}
\begin{algorithm}[p]
\caption{$(U,\hat{M})=\texttt{Hop-Stochastic-Embedding}(G,X,M,\red{h},\Delta)$}
\label{alg:HCEmbeddingMain}
\DontPrintSemicolon
\SetKwInOut{Input}{input}\SetKwInOut{Output}{output}
\Input{Graph $G$, active vertices $X$, hop parameter $\red{h}\in\N$, padded vertices $M$, scale $\Delta$.}
\Output{Ultrametric $U$ with $X$ as leaves, saved set $\hat{M}$.}
\If{$|X|=1$}{
	let $U$ be the one-leaf HST on $X$\;
	\Return $\left(U,M\right)$}
let $\left(\left(X_{i},M_i\right) _{i=0}^{s}\right)=\texttt{Single-Scale-Partition}(G,X,M,\red{h},\Delta)$\;
\ForEach{$i\in\{0,1,\dots,s\}$}{
	$\left(U_{i},\hat{M}_i\right)=\texttt{Hop-Stochastic-Embedding}(G,X_i,M_i,\red{h},\frac\Delta2)$\;
}
let $U$ be the HST formed by taking a root $r_U$ with label $\Delta$, and setting the HSTs $U_{0},U_{1},\dots,U_{s}$ as its children\;
$\hat{M}=\bigcup_{i=0}^{s}\hat{M}_i$\;
\Return $(U,\hat{M})$\;
\end{algorithm}

\begin{algorithm}[p]
\caption{$S=\texttt{Single-Scale-Partition}(G,X,M,\red{h},\Delta)$}\label{alg:SingleScalePartition}
\DontPrintSemicolon
\SetKwInOut{Input}{input}\SetKwInOut{Output}{output}
\Input{Graph $G$, active vertices $X$, hop parameter $\red{h}\in\N$, padded vertices $M$, scale $\Delta$.}%
\Output{Collection of clusters $\cC$ with their respective padded subsets.}
\tcp{The algorithm uses parameters $k,L,\delta,r_\ell,\mu_\ell,p_\ell,q_\ell$. These parameters are determined by $|V|$, $n=|X|$, and $\Delta$. Their values are defined in \Cref{fig:parameters}.}
$\cC\leftarrow\emptyset$, $n\leftarrow|X|$, $j\leftarrow1$\;
For $v\in X$ and $\ell\in[1,L]$, denote $A_{\ell}(v,R)=X\cap B_{G}\rhop{(k\cdot\ell+R)\cdot h}\left(v,r_{\ell-1}+R\cdot q_{\ell}\right)$\\
\tcp{Note that $A_{\ell}(v,R)$ is defined w.r.t.\ the changing active vertex set $X$.\\
Note also that $A_{\ell}(v,0)=X\cap B_{G}\rhop{k\cdot\ell\cdot h}\left(v,r_{\ell-1}\right)$ and $A_{\ell}(v,k)=X\cap B_{G}\rhop{k\cdot(\ell+1)\cdot h}\left(v,r_{\ell}\right)$. }
\For{$\ell=L,\dots,1$\label{line:ForL}}{
\While{there is a vertex $x_j\in X$ such that
	$\frac{n}{\mu_{\ell-1}}\le|A_{\ell}(x_{j},0)|\le|A_{\ell}(x_{j},k)|\leq\frac{n}{\mu_{\ell}}$\label{line:WhileCurve}}{
	Sample an integer $R\in[0,k)$ using a truncated geometric distribution with parameter
	$\brick{p_\ell}=\frac{2}{k}\cdot\ln(\tfrac{2\mu_{\ell}}{\delta})$
	\tcp*{That is, $\Pr[R]=\frac{(1-p_{\ell})^{R}\cdot p_{\ell}}{1-(1-p_{\ell})^{k}}$.}
	Set $X_j\leftarrow A_{\ell}(x_{j},R)$ and $M_j\leftarrow A_{\ell}(x_{j},R-1)\cap M$.\quad Add $\left(X_j,M_j\right)$ to $\cC$\;
	Remove $A_{\ell}(x_{j},R+1)$ from $M$ \tcp*{$A_{\ell}(x_{j},R+1)\setminus A_{\ell}(x_{j},R-1)$ are no longer padded}
	Remove $A_{\ell}(x_{j},R)$ from $X$ \tcp*{$A_{\ell}(x_{j},R)$ vertices are no longer active}
	$j\leftarrow j+1$\;
}
}
\If{$X\ne\emptyset$}
{Denote $X_0\leftarrow X$ and $M_0\leftarrow M$.\quad Add $(X_0,M_0)$ to $\cC$}
\Return{$\cC$}
\end{algorithm}

\paragraph*{Road map (and analysis summary).} We begin the analysis in \Cref{subsec:BasicProperties}
by proving some basic properties of the algorithm.
In particular, in \Cref{cor:dominating} we prove that our embedding has hop-stretch
$\red{2k\cdot(L+1)}=\red{\eps^{-1}\cdot\tilde{O}(\log n)}$, and in
\Cref{clm:WorstCaseDistortion} we show that it has distortion $8\cdot k\cdot
L=\eps^{-1}\cdot\tilde{O}(\log n)$.
Next, in \Cref{subsec:analysis} we show (\Cref{lem:SaveProbability}) that each vertex does not
belong to the saved set with probability at most
$\frac{4}{k}\cdot(1+2\delta)^{\log\Delta}\cdot\left(\ln
n+\ln(\frac{2}{\delta})\cdot\log\Delta\right)\le \eps$.
Finally, in \Cref{lem:ExpectedDistortion} we bound the expected distortion by $2^{8}\cdot L\cdot\log
n\cdot(1+2\delta)^{\log\Delta}=\tilde{O}(\log n)$.

\subsection{Basic properties}\label{subsec:BasicProperties}
In this subsection we prove the basic properties of the algorithm. In particular, we will show that
the sampled HST has hop-stretch $\red{\eps^{-1}\cdot\tilde{O}(\log n)}$, and (worst-case) distortion
(for pairs containing a vertex from $\hat{M}$) $\eps^{-1}\cdot\tilde{O}(\log n)$.
We begin by bounding the maximum radius of a ball created in \Cref{alg:SingleScalePartition}.

\begin{observation}\label{obs:rellSize}
$r_L=\frac\Delta4-\frac{\Delta}{2^{L+4}}<\frac\Delta4$.
\end{observation}
\begin{proof}
\[
r_{L}=r_{0}+\sum_{\ell=1}^{L}\left(\frac{\Delta}{2^{L-\ell+4}}+\frac{\Delta}{8L}\right)=r_{0}+\frac{\Delta}{8}+\frac{\Delta}{8}\cdot\sum_{\ell=1}^{L}\frac{1}{2^{\ell}}=r_{0}+\frac{\Delta}{8}+\frac{\Delta}{8}\cdot\left(1-\frac{1}{2^{L}}\right)=\frac{\Delta}{4}+r_{0}-\frac{\Delta}{2^{L+3}}=\frac{\Delta}{4}-\frac{\Delta}{2^{L+4}}~.
\]
\end{proof}

We continue by describing the basic properties of \Cref{alg:SingleScalePartition}. The proofs are
inspired by \cite{BFHL25,Fil26}.

\begin{observation}\label{obs:NumberOfBalls}
During the $\ell$'th phase of the for loop (Line~\ref{line:ForL} of \Cref{alg:SingleScalePartition}), at
most $\mu_{\ell-1}$ balls are carved. Further, every cluster created during the $\ell$'th phase
contains at most $\frac{n}{\mu_\ell}$ vertices.
\end{observation}
\begin{proof}
Consider the $\ell$'th phase of the For loop (Line~\ref{line:ForL}).
At iteration $j$ of the While loop (Line~\ref{line:WhileCurve}), we carve the ball $A_{\ell}(x_j,R_j)$
by sampling a parameter $R\in[0,k)$.
By the choice of the center $x_j$, it holds that $|A_{\ell}(x_j,R_j)|\ge
|A_{\ell}(x_j,0)|\ge\frac{n}{\mu_{\ell-1}}$.
In particular, after this $j$'th iteration, at least $\frac{n}{\mu_{\ell-1}}$ previously active
vertices become inactive.
As at the beginning of the $\ell$'th phase there are at most $n$ active vertices, it follows that
during the $\ell$'th phase at most $\mu_{\ell-1}$ clusters are created, as required.
\qquad
On the other hand, by the choice of the center $x_j$, it holds that $|A_{\ell}(x_j,R_j)|\le
|A_{\ell}(x_j,k)|\le\frac{n}{\mu_{\ell}}$, as required.
In particular, as $x_j\in A_\ell(x_j,0)\subseteq A_\ell(x_j,k)$, a ball can be carved during the
$\ell$'th phase only if $\frac{n}{\mu_\ell}\ge1$. Hence, in phases with $\mu_\ell>n$ no ball is carved;
in the analysis below (\Cref{lem:SaveProbability,lem:ExpectedDistortion}) the corresponding events
$\cF_\ell,\tilde{\cF}_\ell$ have probability $0$, and the inductive hypothesis is only invoked for
cluster sizes $\frac{n}{\mu_\ell}\ge1$.
\end{proof}

\begin{claim}\label{clm:X0diam}
The last created cluster $X_0$, if nonempty, has $\diam_G\rhop{2k\cdot(L+1)\cdot
h}(X_0)\le2r_L\le\frac{\Delta}{2}$.
\end{claim}
\begin{proof}
We argue that for every $v\in X_0$ it holds that $|A_{L}(v,k)|=|X\cap B_{G}\rhop{k\cdot (L+1)\cdot
h}\left(v,r_{L}\right)|>\frac{n}{2}$. Here we mean the ball $A_{L}(v,k)$ at the beginning of the
algorithm (before any cluster was created).
Once proven, the claim will follow, as
for every $u,v\in X_0$, the balls $A_{L}(v,k),A_{L}(u,k)$ intersect, and thus by
\Cref{obs:rellSize}, $d_G\rhop{2k\cdot (L+1)\cdot h}(u,v)\le 2r_L\le\frac{\Delta}{2}$.

For every $\ell\in[1,L-1]$, given active set $X$, it holds that
$A_{\ell}(v,k)=X\cap B_{G}\rhop{(k\cdot\ell+k)\cdot h}\left(v,r_{\ell-1}+k\cdot q_{\ell}\right)=X\cap B_{G}\rhop{(k\cdot(\ell+1))\cdot h}\left(v,r_{\ell}\right)=A_{\ell+1}(v,0)$. 
For simplicity of notation, denote $A_{0}(v,k)=A_{1}(v,0)$.
Suppose for the sake of contradiction that there is a vertex $v\in X_0$ such that
$|A_{L}(v,k)|\leq\frac{n}{2}$.
Denote by $X_\ell$ the set of active vertices at the beginning of the $\ell$'th phase of the
algorithm. That is, $X_L$ is the input, and $X_0$ is the last cluster as previously defined.
We argue by induction on $\ell$ that $|A_{\ell}(v,k)|\leq\frac{n}{\mu_{\ell}}$.
The base case ($\ell =L$) holds by our assumption (as $\mu_L=2$),
$|A_{L}(v,k)|\leq\frac{n}{2}=\frac{n}{\mu_{L}}$.
Next, suppose the induction holds for $\ell+1$, i.e., $|A_{\ell+1}(v,k)|\leq\frac{n}{\mu_{\ell+1}}$.
As $v\in X_0\subseteq X_\ell$, $v$ does not belong to any of the balls carved during the
$(\ell+1)$'th phase.
It follows that $|A_{\ell}(v,k)|=|A_{\ell+1}(v,0)|\leq\frac{n}{\mu_{\ell}}$, as otherwise
$\frac{n}{\mu_{\ell}}\le
|A_{\ell+1}(v,0)|\le |A_{\ell+1}(v,k)|\le \frac{n}{\mu_{\ell+1}}$,
and thus $v$ would have been chosen as a ball center in the while loop.

Applying our inductive hypothesis at $\ell=0$, we conclude that
$|A_{0}(v,k)|\leq\frac{n}{\mu_{0}}<1$, where the last inequality holds as
$\mu_{0}=2^{2^{L}}\ge2^{2^{\log\log(|V|+1)}}=|V|+1>n$.
But this is impossible, as the ball contains $v$ itself.
\end{proof}

We conclude that our embeddings have hop-stretch $\eps^{-1}\cdot\tilde{O}(\log n)$.
\begin{corollary}\label{cor:dominating}
Every time the call $\texttt{Hop-Stochastic-Embedding}(G,X,M,\red{h},\Delta)$ is made, it holds that $\diam_G\rhop{2k\cdot(L+1)\cdot h}(X)\le \Delta$.\\
In particular, for every $u,v\in V$, $d_U(u,v)\ge d_G\rhop{2k\cdot(L+1)\cdot h}(u,v)$.
\end{corollary}
\begin{proof}
\sloppy
The first call with $X=V$ is made with $\Delta=\diam_G\rhop{h}(V)$, so the corollary clearly holds
there.
Next, when executing $\texttt{Hop-Stochastic-Embedding}(G,X,M,\red{h},\Delta)$ we make the call
$\texttt{Single-Scale-Partition}(G,X,M,\red{h},\Delta)$.
As a result we obtain $\left(X_{i},M_i\right)_{i=0}^{s}$, and for each of them we make the call
$\texttt{Hop-Stochastic-Embedding}(G,X_i,M_i,\red{h},\frac\Delta2)$. It will be enough to prove that
for every $i$, $\diam_G\rhop{2k\cdot(L+1)\cdot h}(X_i)\le \frac\Delta2$.

Fix $i>0$, and suppose that $X_i$ was created during the $\ell$'th phase of the algorithm. Then
$X_i=A_\ell(x_j,R)$ for some $R\in[0,k-1]$. In particular, for every $u,v\in X_i$ it holds that
\begin{align*}
d_{G}\rhop{2k\cdot(L+1)\cdot h}(u,v) & \le d_{G}\rhop{k\cdot(L+1)\cdot h}(u,x_{j})+d_{G}\rhop{k\cdot(L+1)\cdot h}(x_{j},v)\\
& \le d_{G}\rhop{(k\cdot\ell+R)\cdot h}(u,x_{j})+d_{G}\rhop{(k\cdot\ell+R)\cdot h}(x_{j},v)\\
& \le r_{\ell-1}+R\cdot q_{\ell}+r_{\ell-1}+R\cdot q_{\ell}<2\cdot(r_{\ell-1}+k\cdot\frac{r_{\ell}-r_{\ell-1}}{k})=2\cdot r_{\ell}\le2\cdot r_{L}\le\frac{\Delta}{2}
\end{align*}
where the last inequality follows from \Cref{obs:rellSize}.
The case $i=0$ follows directly by \Cref{clm:X0diam}.

The corollary now follows. Indeed, consider $u,v\in V$ such that $d_U(u,v)=\Delta$. This implies
that $u$ and $v$ belong to the same cluster $X$ on which the call
$\texttt{Hop-Stochastic-Embedding}(G,X,M,\red{h},\Delta)$ was made.
In particular, $d_{U}(u,v)=\Delta\ge\diam_{G}\rhop{2k\cdot(L+1)\cdot h}(X)\ge
d_{G}\rhop{2k\cdot(L+1)\cdot h}(u,v)$, as required.
\end{proof}

We finish the subsection by bounding the distortion.
\begin{claim}\label{clm:WorstCaseDistortion}
For every $u\in\hat{M}$, $v\in X$, it holds that $d_{U}(u,v)\le k\cdot8L\cdot d_G\rhop{h}(u,v)$.
\end{claim}
\begin{proof}
\sloppy
Fix $u\in\hat{M}$ and $v\in X$. The distance in the HST will equal $d_{U}(u,v)=\Delta$, where
$\Delta$ is the scale used by the algorithm at the stage where $u,v$ were separated into different
clusters.
That is, both $u,v$ belonged to the same cluster $X$. Then the algorithm made the call
$\texttt{Single-Scale-Partition}(G,X,M,\red{h},\Delta)$, and received as output $\left(\left(X_{i},M_i\right) _{i=0}^{s}\right)$.
As $X$ is the minimal cluster containing both $u,v$, necessarily $u\in X_i$, $v\in X_{i'}$ for $i\ne
i'$.
Suppose first that the cluster $X_{i}$ was created before $X_{i'}$. That is either $0<i<i'$, or $i'=0<i$.
Suppose further that the cluster $X_i$ was created during the $\ell$'th phase. That is, we create a
cluster $A_\ell(x_j,R)$ around $x_j$ containing $u$ but not $v$. Further, as $u\in\hat{M}$ it
necessarily holds that $u\in A_\ell(x_j,R-1)$.
It follows that $d_G\rhop{h}(u,v)\ge q_\ell$, as otherwise
\[
d_{G}\rhop{(k\cdot\ell+R)\cdot h}\left(x_{j},v\right)\le d_{G}\rhop{(k\cdot\ell+R-1)\cdot
h}\left(x_{j},u\right)+d_{G}\rhop{h}\left(u,v\right)< r_{\ell-1}+(R-1)\cdot
q_{\ell}+q_{\ell}=r_{\ell-1}+R\cdot q_{\ell}~,
\]
implying that $v\in A_\ell(x_j,R)$, a contradiction.

The case where  $X_{i'}$ is created before $X_i$ is similar. Here $v\in A_\ell(x_j,R)$ while $u\notin A_\ell(x_j,R+1)$ (as
$u\in\hat{M}$), implying that $d_G\rhop{h}(u,v)\ge q_\ell$ using a similar argument.
Note that
$\frac{\Delta}{q_{\ell}}=\frac{\Delta\cdot k}{r_{\ell}-r_{\ell-1}}=\frac{\Delta\cdot k}{\frac{\Delta}{2^{L-\ell+4}}+\frac{\Delta}{8L}}\le k\cdot8L$.
We conclude
\[
d_{U}(u,v)=\Delta=\frac{\Delta}{q_{\ell}}\cdot q_{\ell}\le k\cdot8L\cdot d_G\rhop{h}(u,v)~.
\]
\end{proof}

\subsection{Analysis}\label{subsec:analysis}
In this subsection we prove that every vertex belongs to the saved set with probability at least
$1-\eps$ (\Cref{lem:SaveProbability}), and that the expected distortion (between included vertices)
is at most $\tilde{O}(\log n)$ (\Cref{lem:ExpectedDistortion}).
Fix $\brick{f(n,\Delta)}=\frac{4}{k}\cdot(1+2\delta)^{\log\Delta}\cdot\left(\ln
n+\ln(\frac{2}{\delta})\cdot\log\Delta\right)$.
$f$ is a function of $n$ and $\Delta$, and is monotone in both. Note that $\delta$ and $k$ are fixed throughout the execution.

\begin{lemma}\label{lem:SaveProbability}
Let $(U,\hat{M})$ be the output of the call
$\texttt{Hop-Stochastic-Embedding}(G,X,M,\red{h},\Delta)$, where $|X|=n$. Then $\forall v\in M$,
$\Pr[v\notin\hat{M}]\le f(n,\Delta)$.
\end{lemma}
\begin{proof}

Recall that we assume that the minimum edge weight is $2$.
In particular, by \Cref{cor:dominating}, $\Delta\ge2$ whenever $n\ge2$, and thus every call (including
calls with $n=1$) has $\Delta\ge1$.
We prove the lemma by induction on $n$ and $\Delta$.
The base case where $n=1$ holds trivially, as in a cluster of size $1$, every padded vertex will be
included.

We now turn to the inductive step.
Consider the call $\texttt{Hop-Stochastic-Embedding}(G,X,M,\red{h},\Delta)$ and a vertex $v\in M$.
The algorithm makes the call $\texttt{Single-Scale-Partition}(G,X,M,\red{h},\Delta)$, and as a
result gets the collection $\cC=\left(\left( X_{q},M_q\right) _{q=0}^{s}\right)$.
If $v\notin\cup_{i=0}^sM_i$, then clearly $v$ will not be included.
Otherwise, $v\in M_i$ for some $i$. $v$ will be included iff $v\in \hat{M}_i$. We can upper bound
$\Pr[v\notin\hat{M}_i\mid v\in M_i]$ using the inductive hypothesis on $(X_i,M_i)$.

The radii $R_j$ are sampled using truncated geometric distributions.
This distribution is not memoryless, which introduces significant challenges to the analysis.
We therefore analyze an auxiliary process, called the \EMPH{tape process}, which differs from the
algorithm only in the way the radii of the current execution of \texttt{Single-Scale-Partition}
are generated.
Before this execution starts, for every phase $\ell\in[1,L]$ we sample $\mu_{\ell-1}$ random
variables $\tau_{\ell,1},\dots,\tau_{\ell,\mu_{\ell-1}}$ from the (non-truncated) geometric
distribution with parameter $p_\ell$, that is, $\Pr[\tau_{\ell,i}=R]=(1-p_\ell)^R\cdot p_\ell$ for
every integer $R\ge0$. All these variables are mutually independent, and independent of all other
randomness.
The $i$'th ball carved during phase $\ell$ uses the radius parameter $R=\tau_{\ell,i}$; otherwise the
execution is identical to \Cref{alg:SingleScalePartition} (with the same rule for choosing the
centers $x_j$\footnote{\Cref{alg:SingleScalePartition} chooses $x_j$ arbitrarily among the
vertices satisfying the condition in Line~\ref{line:WhileCurve}. For the analysis we fix any rule
that determines $x_j$ as a function of the execution so far (in particular, not of future radii),
defined also for executions in which some radius is at least $k$; our bounds hold for every such
rule, and hence also for randomized rules using randomness independent of the radii.}),
and the recursive calls of \Cref{alg:HCEmbeddingMain} on the created clusters are executions of the
actual (truncated) algorithm, using fresh independent randomness.
The tape is long enough: the proof of the first part of \Cref{obs:NumberOfBalls} only uses $R\ge0$
(namely $|A_\ell(x_j,R)|\ge|A_\ell(x_j,0)|\ge\frac{n}{\mu_{\ell-1}}$), and thus also in the tape
process at most $\mu_{\ell-1}$ balls are carved during phase $\ell$.
If $X_j$ is the $i$'th ball carved during phase $\ell$, we keep writing $R_j=\tau_{\ell,i}$.
\begin{remark}\label{rem:SizeArgumentTruncation}
In the tape process a radius $R_j\ge k$ might be used, in which case $A_\ell(x_j,R_j)$ might contain
more than $\frac{n}{\mu_\ell}$ vertices (and have diameter larger than $\frac\Delta2$), so the
inductive hypothesis cannot be applied to it. We therefore never apply the inductive hypothesis on
the event $\Psi$ defined below: we only bound $\Pr[v\notin\hat{M}\wedge\overline{\Psi}]$ (and, in
\Cref{lem:ExpectedDistortion}, $\E[d_{U,\hat{M}}(u,v)\cdot\mathbf{1}_{\overline{\Psi}}]$).
On $\overline{\Psi}$ all used radii are smaller than $k$, so every cluster created during a phase
$\ell$ satisfies the second part of \Cref{obs:NumberOfBalls}, and every created cluster $X_i$
(including $X_0$) satisfies $\diam_G\rhop{2k\cdot(L+1)\cdot h}(X_i)\le\frac\Delta2$
by the proof of \Cref{cor:dominating} (which only uses $R_j<k$ and \Cref{clm:X0diam}). In contrast,
\Cref{clm:X0diam}, the first part of \Cref{obs:NumberOfBalls}, and the fact that no ball is carved
in a phase with $\mu_\ell>n$ do not depend on the radii, and hold on every sample path.
\end{remark}

Let $\Psi$ be the event that $\tau_{\ell,i}\ge k$ for some $\ell\in[1,L]$ and
$i\in[1,\mu_{\ell-1}]$ (including tape entries that are never used). Note that $\Psi$ is determined
by the tape alone, and that on $\overline{\Psi}$ all radii used in the current execution of
\texttt{Single-Scale-Partition} are strictly smaller than $k$.
As $\Pr[\tau_{\ell,i}\ge k]=(1-p_\ell)^k$, by a union bound over the $\mu_{\ell-1}$ tape entries of
every phase $\ell$, the probability of this event is at most
\begin{align}
\Pr\left[\Psi\right] & \le\sum_{\ell=L}^{1}\mu_{\ell-1}\cdot(1-p_{\ell})^{k}\le\sum_{\ell=L}^{1}\mu_{\ell-1}\cdot e^{-p_{\ell}\cdot k}\nonumber \\
& =\sum_{\ell=L}^{1}\mu_{\ell-1}\cdot e^{-\frac{2}{k}\cdot\ln(\frac{2\mu_{\ell}}{\delta})\cdot k}=\sum_{\ell=L}^{1}\mu_{\ell-1}\cdot\left(\frac{\delta}{2\mu_{\ell}}\right)^{2}=L\cdot\frac{\delta^{2}}{4}\le\delta~,\label{eq:TruncationProbability}
\end{align}
where the last equality holds as
$\mu_{\ell}^{2}=2^{2^{L-\ell}}\cdot2^{2^{L-\ell}}=2^{2^{L-\ell}+2^{L-\ell}}=2^{2^{L-\ell+1}}=\mu_{\ell-1}$, and the last inequality holds as $L\cdot\delta=\lceil\log\log (|V|+1)\rceil\cdot (\log(|V|+1))^{-2}\le 1$.

Conditioned on $\overline{\Psi}$, the tape entries remain mutually independent (as $\overline{\Psi}$
is an intersection of independent events, one per entry), and each $\tau_{\ell,i}$ has exactly the
truncated geometric distribution of \Cref{alg:SingleScalePartition}:
$\Pr[\tau_{\ell,i}=R\mid\overline{\Psi}]=\frac{(1-p_\ell)^R\cdot p_\ell}{1-(1-p_\ell)^k}$ for
$R\in[0,k)$. As \Cref{alg:SingleScalePartition} draws a fresh independent truncated geometric radius
for every carved ball, it can be equivalently implemented by reading the radius of the $i$'th ball
of phase $\ell$ from a tape of independent truncated geometric variables (unused entries do not
affect the output). Since the recursive calls use randomness independent of the tape, conditioned on
$\overline{\Psi}$ the output $(U,\hat{M})$ of the tape process is distributed exactly as the output
of the algorithm. Thus it suffices to bound $\Pr[v\notin\hat{M}\mid\overline{\Psi}]$, where here and
in the rest of this proof (and in the proof of \Cref{lem:ExpectedDistortion}), $\Pr$ and $\E$ refer
to the tape process.

Next, we analyze the tape process.
Let $\cF^{\ell}$ be the event that at the beginning of the $\ell$'th
phase $v\in M\subseteq X$. That is, $v$ is active and padded, and at the end of the
$\ell$'th phase $v$ is either non-active or active but not padded.
Let $\cC^{\ell}$ be the event that $\cF^\ell$ occurred, and in addition, by the end of the $\ell$'th
phase $v$ is not padded (either in the active vertex set or in any of the created clusters).
Specifically, $\cF^{\ell}$ will occur only if for some $j$, $v$ belonged to $M$ before the creation
of the cluster $X_j=A_\ell(x_j,R_j)$ around $x_j$, and then $v\in A_\ell(x_j,R_j+1)$ (as only in
this case $v$ will cease to be active/padded).
Further, $\cC^{\ell}$ will occur only if in addition, $v\notin A_\ell(x_j,R_j-1)$ (as otherwise
$v\in M_j\subseteq X_j$).
Condition on $\cF^{\ell}$ occurring, i.e., suppose that $v$ ceases to be active/padded during the
creation of $X_j$.
Let $\rho_j$ be the minimal integer such that $v\in A_\ell(x_j,\rho_j)$. Conditioning on
$\cF^{\ell}$ implies $R_j\ge \rho_j-1$.
Given $R_j\ge \rho_j-1$, the event $\cC^\ell$ will occur only if $R_j\le \rho_j$.
By the memoryless property of the geometric distribution it holds that
\[
\Pr\left[\cC_{\ell}\mid\cF_{\ell}\right]=\Pr\left[R_{j}\in\{\rho_j-1,\rho_j\}\mid
R_{j}\ge\rho_j-1\right]\le p_{\ell}+(1-p_{\ell})\cdot p_{\ell}\le2\cdot p_{\ell}~.
\]
Formally, for $i\in[1,\mu_{\ell-1}]$ let $\cH_{\ell,i}$ be the event that an $i$'th ball is carved
during phase $\ell$ and $v\in M$ right before it is carved. The event $\cH_{\ell,i}$, the center of
this ball, and the corresponding index $\rho$ are determined by the tape entries of phases
$L,\dots,\ell+1$ and by $\tau_{\ell,1},\dots,\tau_{\ell,i-1}$, and are thus independent of
$\tau_{\ell,i}$. As $v$ never returns to $M$, $\cF_\ell$ (resp.\ $\cC_\ell$) is the disjoint union
over $i$ of the events $\cH_{\ell,i}\wedge\{\tau_{\ell,i}\ge\rho-1\}$ (resp.\
$\cH_{\ell,i}\wedge\{\tau_{\ell,i}\in\{\rho-1,\rho\}\}$). For every fixed integer $\rho$ it holds
that $\Pr[\tau_{\ell,i}\in\{\rho-1,\rho\}]\le2p_\ell\cdot\Pr[\tau_{\ell,i}\ge\rho-1]$ (for
$\rho\ge1$ by the calculation above, and for $\rho\le0$ as the left hand side is at most
$\Pr[\tau_{\ell,i}=0]=p_\ell$ while the right hand side equals $2p_\ell$). Conditioning on the tape
entries that determine $\cH_{\ell,i}$ and summing over $i$, we get
$\Pr[\cC_\ell]\le2p_\ell\cdot\Pr[\cF_\ell]$, which is what we use below.

\sloppy Denote by $\cF_0$ the event $\overline{\cup_{\ell=L}^1\cF_\ell}$, that is, $v$ belongs to
$M$ at the end of the procedure \texttt{Single-Scale-Partition}, and thus joins the last created
cluster $X_0$.
The recursive calls to \texttt{Hop-Stochastic-Embedding} on the created clusters are made with scale
parameter $\frac\Delta2$, and, given the tape, they are independent executions of the actual
algorithm. Fix $\ell\in[1,L]$ with $\Pr[\cF_\ell]>0$ (terms with $\Pr[\cF_\ell]=0$ vanish below, by
the convention $0\cdot(\cdot)=0$); then some ball is carved during phase $\ell$, and thus
$\frac{n}{\mu_\ell}\ge1$ (\Cref{obs:NumberOfBalls}). On $\cF_\ell\wedge\overline{\cC_\ell}$,
$v\in M_j$ for the cluster $X_j$ carved when $v$ left $M$, and $v\notin\hat{M}$ iff
$v\notin\hat{M}_j$. If in addition $\overline{\Psi}$ occurs, then $|X_j|\le\frac{n}{\mu_\ell}$ and
$\diam_G\rhop{2k\cdot(L+1)\cdot h}(X_j)\le\frac\Delta2$ (\Cref{rem:SizeArgumentTruncation}), so the
recursive call on $(X_j,M_j)$ satisfies the assumptions of the lemma.
Hence, conditioning on the tape and applying the induction hypothesis to $(X_j,M_j)$ together with
the monotonicity of $f$, we get
$\Pr[v\notin\hat{M}\wedge\overline{\Psi}\wedge\cF_\ell\wedge\overline{\cC_\ell}]\le
\Pr[\cF_\ell\wedge\overline{\cC_\ell}]\cdot f(\frac{n}{\mu_\ell},\frac{\Delta}{2})$.
Similarly, on $\cF_0$ we have $v\in M_0$, $|X_0|\le n$, and
$\diam_G\rhop{2k\cdot(L+1)\cdot h}(X_0)\le\frac\Delta2$ (\Cref{clm:X0diam}), and thus
$\Pr[v\notin\hat{M}\wedge\overline{\Psi}\wedge\cF_0]\le\Pr[\cF_0]\cdot f(n,\frac{\Delta}{2})$.
Finally, trivially $\Pr[v\notin\hat{M}\wedge\overline{\Psi}\wedge\cC_\ell]\le\Pr[\cC_\ell]$.
As $\cF_L,\dots,\cF_1,\cF_0$ partition the probability space, we conclude

\begin{align*}
\Pr\left[v\notin\hat{M}\wedge\overline{\Psi}\right] & \le\Pr\left[\cF_{0}\right]\cdot f(n,\frac{\Delta}{2})+\sum_{\ell=L}^{1}\Pr\left[\cF_{\ell}\right]\cdot\left(\Pr\left[\cC_{\ell}\mid\cF_{\ell}\right]+\Pr\left[\overline{\cC_{\ell}}\mid\cF_{\ell}\right]\cdot f(\frac{n}{\mu_{\ell}},\frac{\Delta}{2})\right)\\
& \le\Pr\left[\cF_{0}\right]\cdot f(n,\frac{\Delta}{2})+\sum_{\ell=L}^{1}\Pr\left[\cF_{\ell}\right]\cdot\left(2p_{\ell}+f(\frac{n}{\mu_{\ell}},\frac{\Delta}{2})\right)\\
& \le\Pr\left[\cF_{0}\right]\cdot f(n,\frac{\Delta}{2})+\sum_{\ell=L}^{1}\Pr\left[\cF_{\ell}\right]\cdot\left(\frac{4}{k}\cdot\ln(\frac{2\mu_{\ell}}{\delta})+\frac{4}{k}\cdot(1+2\delta)^{\log\frac{\Delta}{2}}\cdot\left(\ln\frac{n}{\mu_{\ell}}+\ln(\frac{2}{\delta})\cdot\log\frac{\Delta}{2}\right)\right)\\
& \le\Pr\left[\cF_{0}\right]\cdot f(n,\frac{\Delta}{2})+\sum_{\ell=L}^{1}\Pr\left[\cF_{\ell}\right]\cdot\frac{4}{k}\cdot(1+2\delta)^{\log\frac{\Delta}{2}}\cdot\left(\ln\mu_{\ell}+\ln\frac{n}{\mu_{\ell}}+\ln(\frac{2}{\delta})+\ln(\frac{2}{\delta})\cdot\log\frac{\Delta}{2}\right)\\
& =\Pr\left[\cF_{0}\right]\cdot f(n,\frac{\Delta}{2})+\sum_{\ell=L}^{1}\Pr\left[\cF_{\ell}\right]\cdot\frac{4}{k}\cdot(1+2\delta)^{\log\frac{\Delta}{2}}\cdot\left(\ln n+\ln(\frac{2}{\delta})\cdot\log\Delta\right)\\
& \le\sum_{\ell=L}^{0}\Pr\left[\cF_{\ell}\right]\cdot\frac{4}{k}\cdot(1+2\delta)^{\log\frac{\Delta}{2}}\cdot\left(\ln n+\ln(\frac{2}{\delta})\cdot\log\Delta\right)\\
& =\frac{4}{k}\cdot(1+2\delta)^{\log\frac{\Delta}{2}}\cdot\left(\ln n+\ln(\frac{2}{\delta})\cdot\log\Delta\right)=\frac{f(n,\Delta)}{1+2\delta}~.
\end{align*}
Finally, we incorporate back truncation. As conditioned on $\overline{\Psi}$ the tape process is
distributed exactly as the algorithm, using \cref{eq:TruncationProbability} (and
$\frac{1}{1-\delta}\le1+2\delta$, as $\delta\le\frac12$; recall $|V|\ge n\ge2$), the probability that
$v\notin\hat{M}$ in the algorithm is
\[
\Pr\left[v\notin\hat{M}\mid\overline{\Psi}\right]=\frac{\Pr\left[v\notin\hat{M}\wedge\overline{\Psi}\right]}{\Pr\left[\overline{\Psi}\right]}\le\frac{\Pr\left[v\notin\hat{M}\wedge\overline{\Psi}\right]}{1-\delta}\le(1+2\delta)\cdot\Pr\left[v\notin\hat{M}\wedge\overline{\Psi}\right]\le f(n,\Delta)~.
\]

\end{proof}

Next, we turn to analyzing the expected distortion. This analysis is somewhat similar to the
analysis in \Cref{lem:SaveProbability}.
Fix $\brick{g(n,\Delta)}=2^{8}\cdot L\cdot\log n\cdot(1+2\delta)^{\log\Delta}$.
$g$ is a function of $n$ and $\Delta$, and is monotone in both. Note that $\delta$ is fixed throughout the execution.

\begin{lemma}\label{lem:ExpectedDistortion}
Let $(U,\hat{M})$ be the output of the call
$\texttt{Hop-Stochastic-Embedding}(G,X,M,\red{h},\Delta)$, where $|X|=n$. Then for every $u,v\in X$,
$\E\left[d_{U,\hat{M}}(u,v)\right]\le g(n,\Delta)\cdot d_G\rhop{h}(u,v)$.
\end{lemma}
\begin{proof}
The proof is by induction on $n$ and $\Delta$.
The base case is for $\Delta\le 2^8$: as the minimum distance is at least $1$, for every $u,v\in\hat{M}$,
$d_{U,\hat{M}}(u,v)\le\Delta\le 2^8\cdot d_G\rhop{h}(u,v)\le g(n,\Delta)\cdot d_G\rhop{h}(u,v)$ (if either $u\notin \hat{M}$ or $v\notin \hat{M}$, $d_{U,\hat{M}}(u,v)=0$).
If $u=v$, the claim is trivial as $d_{U,\hat{M}}(u,u)=0$. Thus, in the inductive step, we assume
$\Delta>2^8$ and $u\ne v$ (and thus $n\ge 2$).

Consider the call $\texttt{Hop-Stochastic-Embedding}(G,X,M,\red{h},\Delta)$ and a pair of vertices
$u,v\in M$.
The algorithm makes the call $\texttt{Single-Scale-Partition}(G,X,M,\red{h},\Delta)$, and as a
result gets the collection $\cC=\left(\left( X_{q},M_q\right) _{q=0}^{s}\right)$.
If either $u$ or $v$ does not belong to $\cup_{i=0}^sM_i$, then clearly $d_{U,\hat{M}}(u,v)=0$ and we
are done.
Otherwise, $u\in M_i$, $v\in M_{i'}$. If $i\ne i'$ then $u,v$ are separated into two different
clusters, and thus by the description of the algorithm, $d_{U,\hat{M}}(u,v)\le\Delta$.
Finally, if $i=i'$, then we will bound the expected distance using the inductive hypothesis on
$(X_i,M_i)$.

Following the analysis in \Cref{lem:SaveProbability}, we analyze the tape process defined there
(with the same tape $\{\tau_{\ell,i}\}$ and the same event $\Psi$, see
\cref{eq:TruncationProbability}), and incorporate truncation at the end of the analysis by
conditioning on $\overline{\Psi}$: as conditioned on $\overline{\Psi}$ the tape process is
distributed exactly as the algorithm, the expected value of $d_{U,\hat{M}}(u,v)$ in the algorithm
equals $\E[d_{U,\hat{M}}(u,v)\mid\overline{\Psi}]$. Following
\Cref{rem:SizeArgumentTruncation}, we will bound $\E[Z]$, where
$\brick{Z}:=d_{U,\hat{M}}(u,v)\cdot\mathbf{1}_{\overline{\Psi}}$, applying the inductive hypothesis
only on $\overline{\Psi}$.

Next, we analyze the tape process.
Let $\cFt^{\ell}$ be the event that at the beginning of the $\ell$'th
phase $u,v\in M\subseteq X$, and at the end of the
$\ell$'th phase either $u,v$ (or both) are not in $M$.
This could happen if either one of them joined a cluster (or was too close to joining a cluster).
$\cFt^0=\overline{\cup_{\ell=L}^{1}\cFt^\ell}$ is the event that both $u,v$ remained in $M$ throughout the process and eventually joined the last cluster $X_0$.
Let $\cCt^{\ell}$ be the event that during the $\ell$'th phase a cluster $X_j$ was created that
contained only one of $u,v$, while both of them remain padded (one in $M$, and one in $M_j$).
Suppose that $\cFt_\ell$ occurred.
This means that at the beginning of the $\ell$'th phase both $u,v$ are in $M$, while after the
creation of the cluster around some $x_j$ either $u$ or $v$ are not in $M$.
Let \EMPH{$\rho_u$} and \EMPH{$\rho_v$} be the minimum indices such that $u\in A_\ell(x_j,\rho_u)$
and $v\in A_\ell(x_j,\rho_v)$. Assume w.l.o.g.\ that $\rho_u\le\rho_v$.
As we assume that either $u$ or $v$ is not in $M$ after the creation of this cluster it follows that
$R\ge\rho_u-1$.
Now, for $\cCt_\ell$ to occur the following must hold:
\begin{itemize}
\item $u$ joins the cluster centered at $x_j$, but $v$ does not. That is, $\rho_u\le R<\rho_v$.
\item Both $u,v$ remain padded. That is, $\rho_u+1\le R<\rho_v-1$.
\end{itemize}
That is, $\Pr\left[\cCt_\ell\mid\cFt_\ell\right]=\Pr\left[\rho_u+1\le R<\rho_v-1~\mid~ R\ge
\rho_u-1\right]$.
Denote $\chi_\ell=\frac{d_G\rhop{h}(u,v)}{q_\ell}$. Note that as $u\in A_{\ell}(x_{j},\rho_{u})$, it
holds that
\[
d_{G}\rhop{(k\cdot\ell+\rho_{u}+1)\cdot h}\left(x_{j},v\right)\le
d_{G}\rhop{(k\cdot\ell+\rho_{u})\cdot h}\left(x_{j},u\right)+d_{G}\rhop{h}\left(u,v\right)\le r_{\ell-1}+\rho_{u}\cdot q_{\ell}+d_{G}\rhop{h}(u,v)=r_{\ell-1}+(\rho_{u}+\chi_{\ell})\cdot q_{\ell}~,
\]
implying that $v\in A_{\ell}(x_{j},\rho_{u}+\left\lceil \chi_{\ell}\right\rceil )$.
In particular, $\rho_{v}\le\rho_{u}+\left\lceil \chi_{\ell}\right\rceil$.
Fix the history just before a ball is carved while both $u,v$ are active and padded, and order their
entry indices so that $\rho_u\le\rho_v$ (the roles of $u,v$ may be swapped per ball). The center of
this ball and $\rho_u,\rho_v$ are determined by tape entries that are independent of the radius $R$
of this ball. Set $s=\max\{0,\rho_u-1\}$. Conditional on a hit $R\ge s$, each possible radius has
probability at most $p_\ell$, by memorylessness. A padded split requires $\rho_u+1\le R\le\rho_v-2$,
so its conditional probability is at most
\[
p_\ell\cdot\max\{0,\rho_v-\rho_u-2\}\le p_\ell\cdot\max\{0,\left\lceil\chi_\ell\right\rceil-2\}\le p_\ell\cdot\chi_\ell~.
\]
Summing over the disjoint first hits in phase $\ell$ gives
$\Pr[\cCt_\ell]\le p_\ell\chi_\ell\cdot\Pr[\cFt_\ell]$. As
$p_\ell\chi_\ell\le2p_\ell\chi_\ell=2\cdot\frac{2}{k}\cdot\ln(\frac{2\mu_{\ell}}{\delta})\cdot\frac{d_{G}\rhop{h}(u,v)}{q_{\ell}}=4\cdot\ln(\frac{2\mu_{\ell}}{\delta})\cdot\frac{d_{G}\rhop{h}(u,v)}{r_{\ell}-r_{\ell-1}}$,
we conclude
$\Pr\left[\cCt_{\ell}\mid\cFt_{\ell}\right]\le4\cdot\ln(\frac{2\mu_{\ell}}{\delta})\cdot\frac{d_{G}\rhop{h}(u,v)}{r_{\ell}-r_{\ell-1}}$.

Now we are ready to use the inductive hypothesis. Fix $\ell\in[1,L]$ with $\Pr[\cFt_\ell]>0$ (terms
with $\Pr[\cFt_\ell]=0$ vanish below, by the convention $0\cdot(\cdot)=0$); then
$\frac{n}{\mu_\ell}\ge1$ (\Cref{obs:NumberOfBalls}). On $\cCt_\ell$, $Z\le\Delta$. On
$\cFt_\ell\wedge\overline{\cCt_\ell}$, either one of $u,v$ is not padded (and $Z=0$), or $u,v\in M_j$
for the cluster $X_j$ carved when the first of them left $M$, and then
$d_{U,\hat{M}}(u,v)=d_{U_j,\hat{M}_j}(u,v)$. If in addition $\overline{\Psi}$ occurs, then
$|X_j|\le\frac{n}{\mu_\ell}$ and $\diam_G\rhop{2k\cdot(L+1)\cdot h}(X_j)\le\frac\Delta2$
(\Cref{rem:SizeArgumentTruncation}). Hence, as $Z=0$ on $\Psi$, conditioning on the tape and applying
the inductive hypothesis to the recursive call on $(X_j,M_j)$ (which uses fresh randomness) gives
$\E[Z\mid\cFt_\ell\wedge\overline{\cCt_\ell}]\le g(\frac{n}{\mu_\ell},\frac\Delta2)\cdot d_G\rhop{h}(u,v)$.
Similarly, as on $\cFt_0$ we have $u,v\in M_0$, $|X_0|\le n$ and
$\diam_G\rhop{2k\cdot(L+1)\cdot h}(X_0)\le\frac\Delta2$,
$\E[Z\mid\cFt_0]\le g(n,\frac\Delta2)\cdot d_G\rhop{h}(u,v)$. We conclude:
\begin{align*}
	& \E\left[Z\right]~~~=~~~\sum_{\ell=L}^{0}\Pr\left[\cFt_{\ell}\right]\cdot\E\left[Z\mid\cFt_{\ell}\right]\\
	& ~~\le\Pr\left[\cFt_{0}\right]\cdot\E\left[Z\mid\cFt_{0}\right]+\sum_{\ell=L}^{1}\Pr\left[\cFt_{\ell}\right]\cdot\left(\Pr\left[\cCt_{\ell}\mid\cFt_{\ell}\right]\cdot\Delta+\Pr\left[\overline{\cCt_{\ell}}\mid\cFt_{\ell}\right]\cdot\E\left[Z\mid\cFt_{\ell}\wedge\overline{\cCt_{\ell}}\right]\right)\\
	& ~~\le\Pr\left[\cFt_{0}\right]\cdot\E\left[Z\mid\cFt_{0}\right]+\sum_{\ell=L}^{1}\Pr\left[\cFt_{\ell}\right]\cdot\left(4\cdot\ln(\frac{2\mu_{\ell}}{\delta})\cdot\frac{d_{G}\rhop{h}(u,v)}{r_{\ell}-r_{\ell-1}}\cdot\Delta+g(\frac{n}{\mu_{\ell}},\frac{\Delta}{2})\cdot d_{G}\rhop{h}(u,v)\right)\\
	& ~~\overset{(\#)}{\le}\Pr\left[\cFt_{0}\right]\cdot g(n,\frac{\Delta}{2})\cdot d_{G}\rhop{h}(u,v)+\sum_{\ell=L}^{1}\Pr\left[\cFt_{\ell}\right]\cdot\left(2^{8}\cdot L\cdot\log\mu_{\ell}\cdot d_{G}\rhop{h}(u,v)+g(\frac{n}{\mu_{\ell}},\frac{\Delta}{2})\cdot d_{G}\rhop{h}(u,v)\right)\\
	& ~~\overset{(\#\#)}{\le}\sum_{\ell=L}^{0}\Pr\left[\cFt_{\ell}\right]\cdot\frac{g(n,\Delta)}{1+2\delta}\cdot d_{G}\rhop{h}(u,v)~~=~~\frac{g(n,\Delta)}{1+2\delta}\cdot d_{G}\rhop{h}(u,v)~.
\end{align*}
Here:
\begin{itemize}
	\item Inequality $^{(\#)}$ holds as
	\begin{align*}
		\frac{\Delta}{r_{\ell}-r_{\ell-1}}\cdot\ln\left(\frac{2\mu_{\ell}}{\delta}\right) & =\frac{1}{\frac{1}{2^{L-\ell+4}}+\frac{1}{8L}}\cdot\left(\ln(2\mu_{\ell})+\ln\frac{1}{\delta}\right)\\
		& \overset{(*)}{\le}\frac{1}{\max\left\{ \frac{1}{2^{L-\ell+4}},\frac{1}{8L}\right\} }\cdot\left(2^{L-\ell+1}+2L\right)\\
		& \le2^{4}\cdot\min\left\{ 2^{L-\ell},L\right\} \cdot2\cdot\left(2^{L-\ell}+L\right)\\
		& \overset{(**)}{\le}2^{6}\cdot L\cdot2^{L-\ell}=2^{6}\cdot L\cdot\log\mu_{\ell}~,
	\end{align*}
	inequality $^{(*)}$ follows as $\ln\frac{1}{\delta}=\ln\left((\log(|V|+1))^{2}\right)=2\cdot\ln(\log(|V|+1))\le2\cdot L$.
	Inequality $^{(**)}$ follows since $(a+b)\cdot\min\{a,b\}\le2\cdot\max\{a,b\}\cdot\min\{a,b\}=2ab$.
	\item Inequality $^{(\#\#)}$ holds as $g(n,\frac{\Delta}{2})=\frac{g(n,\Delta)}{1+2\delta}$, and 
	\begin{align*}
		2^{8}\cdot L\cdot\log\mu_{\ell}+g(\frac{n}{\mu_{\ell}},\frac{\Delta}{2}) & =2^{8}\cdot L\cdot\log\mu_{\ell}+2^{8}\cdot L\cdot\log\frac{n}{\mu_{\ell}}\cdot(1+2\delta)^{\log\frac{\Delta}{2}}\\
		& \le 2^{8}\cdot L\cdot\log n\cdot(1+2\delta)^{\log\frac{\Delta}{2}}=\frac{g(n,\Delta)}{1+2\delta}~.
	\end{align*}
\end{itemize}

Finally, we incorporate back truncation. As conditioned on $\overline{\Psi}$ the tape process is
distributed exactly as the algorithm, by \cref{eq:TruncationProbability} the expected value of
$d_{U,\hat{M}}(u,v)$ in the algorithm is
\[
\E\left[d_{U,\hat{M}}(u,v)\mid\overline{\Psi}\right]=\frac{\E\left[Z\right]}{\Pr\left[\overline{\Psi}\right]}\le\frac{1}{1-\delta}\cdot\frac{g(n,\Delta)}{1+2\delta}\cdot d_{G}\rhop{h}(u,v)\le g(n,\Delta)\cdot d_{G}\rhop{h}(u,v)~.
\]

\end{proof}

\paragraph{Conclusion}
\sloppy
Let $(U,\hat{M})$ be the output of the call $\texttt{Hop-Stochastic-Embedding}(G,V,V,\red{h},\Phi)$,
and denote $|V|=n$.
Recall that we are assuming that $\Phi=\diam_G\rhop{h}(V)$ is finite, and that all the edge weights
are polynomial. It follows that $\Phi=\poly(n)$. In particular,
$k=\left\lceil \frac{4}{\eps}\cdot(1+2\delta)^{\log\Phi}\cdot\left(\ln |V|+\ln(\frac{2}{\delta})\cdot\log\Phi\right)\right\rceil =\eps^{-1}\cdot\tilde{O}(\log n)$. We conclude that we fulfill all the requirements from \Cref{thm:main_ultra}:
\begin{itemize}
	\item By \Cref{cor:dominating}, $U$ has hop-stretch $2k\cdot(L+1)=\eps^{-1}\cdot\tilde{O}(\log n)$.

	\item By \Cref{clm:WorstCaseDistortion}, $U$ has distortion $k\cdot8L=\eps^{-1}\cdot\tilde{O}(\log
n)$.

	\item By \Cref{lem:SaveProbability}, for every $v\in V$, the probability that $v$ is not included
is at most
	$\Pr[v\notin\hat{M}]\le f(n,\Phi)=\frac{4}{k}\cdot(1+2\delta)^{\log\Phi}\cdot\left(\ln n+\ln(\frac{2}{\delta})\cdot\log\Phi\right)\le\eps$.

	\item By \Cref{lem:ExpectedDistortion}, the expected distortion is bounded by
	$g(n,\Phi)=2^{8}\cdot L\cdot\log n\cdot(1+2\delta)^{\log\Phi}=\tilde{O}(\log n)$.
\end{itemize}

\subsection{Removing the assumption  $\diam_G\rhop{ h}(V)<\infty$}\label{subsec:inftyDistance}
Recall that during the algorithm we set $\Phi=\diam_G\rhop{h}(V)$, and assumed that $\Phi$ is
finite.
In this subsection we will remove this assumption.
We follow here the lines of a reduction presented in \cite{Fil21} (see Subsection 4.1.1 in the full
arXiv version).
Note that even in the simple unweighted path graph $P_n$, it holds that $\diam_G\rhop{h}(V)=\infty$.
Let $\brick{\Phi'}=\max\{d_G\rhop{h}(u,v)\mid u,v\in V \mbox{ and }d_G\rhop{h}(u,v)<\infty\}$ be the
maximal finite $\red{h}$-hop distance in $G$.
Let $\brick{\rho}=\eps^{-1}\cdot\tilde{O}(\log n)$, and $\brick{\eta}=\eps^{-1}\cdot\tilde{O}(\log
n)$ be the (worst-case) distortion and hop-stretch guaranteed by \Cref{thm:main_ultra}
(respectively).
To avoid circularity (as $\rho,\eta$ depend on the $\red{h}$-hop diameter through $k$), we fix $\rho$ and $\eta$ to be
the bounds of the finite case for graphs with $\red{h}$-hop diameter at most $n^{c}$, where $c$ is a constant
such that $\omega=2\rho\cdot\Phi'\le n^c$ (e.g., if all edge weights are in $[2,n^{c_0}]$, then
$\Phi'\le n^{c_0+1}$ and, as we may assume $\eps\ge n^{-2}$ (see below), $\rho\le n^3/2$ for large enough $n$, so
$c=c_0+4$ suffices). As $k$ is monotone in the diameter, running the finite case on $G'$ yields
distortion at most $\rho$ and hop-stretch at most $\eta$.
We create an auxiliary graph $G'$ by taking $G$ and adding an edge of weight
$\brick{\omega}=2\rho\cdot \Phi'$ between every pair of non-adjacent vertices.
Note that all the edge weights in $G'$ are polynomial.%
\footnote{This follows as we can assume $\eps>\frac{1}{n^2}$. Otherwise, the allowed hop-stretch is
$\ge n$, which means that there are no hop constraints, and we can derive \Cref{thm:main_ultra} from
classic results \cite{FRT04,Bartal04}. To get $\eps^{-1}$ worst-case distortion guarantee we can use
forcing (\'{a} la \cite{Bar96}).}
Further, the maximum $\red{h}$-hop distance in $G'$ is $\omega$.
Next, using the finite case, we sample an HST $U'$ for $G'$, and receive a set $\hat{M}$ of included
vertices with the guarantees from \Cref{thm:main_ultra}.
Finally, we create a new HST $U$ from $U'$ by replacing each label $l$ such that $l>
\rho\cdot\Phi'=\frac\omega2$ by $\infty$.
$\hat{M}$ remains the saved set also for $U$.
We argue that the distribution over the resulting HST satisfies \Cref{thm:main_ultra} w.r.t.\ the
original $G$:
\begin{itemize}
\item Save probability: clearly, the probability that each vertex $v$ belongs to $\hat{M}$ is
$\ge1-\eps$.

\item Hop-stretch: Fix $u,v\in V$.
If $d_U(u,v)=\infty$ then clearly $d_U(u,v)\ge d_G\rhop{\eta\cdot h}(u,v)$.

Otherwise, $d_U(u,v)<\infty$, and thus
$d_{G'}\rhop{\eta\cdot h}(u,v)\le d_{U'}(u,v)\le\frac\omega2$. It follows that the shortest $\red{\eta\cdot h}$-hop path in $G'$ between $u$ and $v$ did not use any of the newly added edges. In particular, $d_{G}\rhop{\eta\cdot h}(u,v)=d_{G'}\rhop{\eta\cdot h}(u,v)\le d_{U'}(u,v)=d_{U}(u,v)$, as required.

\item Distortion: Fix $u\in \hat{M},~v\in V$.
If $d_{G}\rhop{h}(u,v)=\infty$, then clearly $d_U(u,v)\le \infty=\rho\cdot d_{G}\rhop{h}(u,v)$.

Otherwise, $d_{G}\rhop{h}(u,v)<\infty$. In particular, $d_{G}\rhop{h}(u,v)\le\Phi'$. As all the
newly added edges to $G'$ have weight $\omega>\Phi'$, it follows that
$d_{G'}\rhop{h}(u,v)=d_{G}\rhop{h}(u,v)$.
Thus, we get $d_{U'}(u,v)\le\rho\cdot d_{G'}\rhop{h}(u,v)=\rho\cdot
d_{G}\rhop{h}(u,v)\le\rho\cdot\Phi'=\frac{\omega}{2}$.
We conclude
$d_U(u,v)= d_{U'}(u,v)\le\rho\cdot d_{G'}\rhop{h}(u,v)=\rho\cdot d_{G}\rhop{h}(u,v)$.

\item Expected distortion:
Fix $u,v\in V$.
If $d_{G}\rhop{h}(u,v)=\infty$, then clearly $\E\left[d_{U,\hat{M}}(u,v)\right]\le \infty=\rho\cdot
d_{G}\rhop{h}(u,v)$.

Otherwise, $d_{G}\rhop{h}(u,v)<\infty$, and by the arguments above
$d_{G'}\rhop{h}(u,v)=d_{G}\rhop{h}(u,v)\le\Phi'$.
In every sampled ultrametric $U$ where $u,v\in \hat{M}$, it holds that $d_{U'}(u,v)\le\rho\cdot
d_{G'}\rhop{h}(u,v)\le\rho\cdot\Phi'=\frac\omega2$, and thus $d_{U}(u,v)=d_{U'}(u,v)$.
We conclude
\[\E\left[d_{U,\hat{M}}(u,v)\right]= \E\left[d_{U',\hat{M}}(u,v)\right]\le\tilde{O}(\log n)\cdot d_{G'}\rhop{h}(u,v)=\tilde{O}(\log n)\cdot d_{G}\rhop{h}(u,v)~.\]
\end{itemize}

\section{Lower Bounds}
In this section we show that \Cref{thm:main_ultra} is tight (up to second-order terms) in all three
aspects.
Furthermore, the lower bounds hold even for embeddings into general trees (and not only HSTs).
\Cref{thm:hop-stretchLB,thm:distortionLB} are stated for a single embedding that excludes at most an
$\eps$ fraction of the vertices. They imply the same lower bounds for stochastic embeddings with exclusion
probability $\eps$: the expected number of excluded vertices is then at most an $\eps$ fraction, so some
embedding in the support excludes at most that many vertices, while hop-stretch and (worst-case) distortion
must hold for every embedding in the support.
Moreover, in both theorems $\eps$ need not be a constant: the proofs construct, from a base graph on $n_0$
vertices, an instance with $N=\Theta(n_0/\eps)$ vertices, and only require $\eps N$ to be at least a sufficiently
large constant; in particular, they cover the regime $\eps=N^{-\Theta(1)}$.

\subsection{Hop-stretch lower bound}
In the first lower bound we show that in an embedding which excludes an $\eps$
fraction of the vertices, hop-stretch $\eps^{-1}\cdot\Omega(\log (\eps n))$ is necessary. This holds for
any finite distortion, and for every metric space (not only a tree).
The proof is based on a constant-degree expander where every edge is subdivided into a
$1/\eps$-path.
We show that if one deletes an $\eps$-fraction of the vertices, then a path between two vertices at
distance $\eps^{-1}\cdot\Omega(\log (\eps n))$ survives. The lower bound then follows from an argument
similar to \cref{eq:hopStretchLBintro}.

\begin{theorem}[Hop-stretch lower bound]\label{thm:hop-stretchLB}
	For every small enough $\eps$, there is an $n$-vertex graph $G=(V,E,w)$ (for arbitrarily large $n$)
such that every finite-distortion embedding $f$ into an arbitrary metric $(X,d_X)$ that excludes at
most an $\eps$ fraction of the vertices has hop-stretch $\beta=\eps^{-1}\cdot\Omega(\log (\eps n))$.
\end{theorem}
\begin{proof}[Proof sketch.]
	Fix $\red{h}=1$.
	Let $G=(V,E)$ be a constant-degree $\delta$-vertex expander (see, e.g., \cite{HLW06}).
	Fix $k=\frac{1}{c\cdot \eps}$ for some large enough constant $c$.
	Construct a new graph $G'$ by replacing every edge by a path of length $k+1$. In other words, in
$G'$ we subdivide each edge $k$ times.
	Denote by $V'$ the vertex set of $G'$.
	Note that $G'$ has $N=n+k\cdot\frac{\delta n}{2}=(1+\frac{\delta}{2c\cdot\eps})\cdot
n\le\frac{\delta}{c\cdot\eps}\cdot n$ vertices (the last inequality holds as $c,\delta$ are
absolute constants, and $\eps$ is small enough).
	Let $f$ be an embedding from $G'$ to some metric space $(X,d_X)$ with finite distortion $t$,
hop-stretch $\beta$, and excluded subset $R=V'\setminus M$ of size $\le\eps\cdot N$.
	Let $R_V\subseteq V$ be a subset of the original vertices $V$ where we add to $R_V$ every vertex
$v\in V$ such that either (1) $v\in R$, or (2) there is some neighbor $u\in V$ of $v$ in $G$ such
that $R$ includes some vertex on the subdivided $u$-$v$ path.
	It holds that $|R_{V}|\le2\cdot|R|\le2\eps\cdot N\le2\eps\cdot\frac{\delta}{c\cdot\eps}\cdot
n=\frac{2\delta}{c}\cdot n$.

	Consider the graph $G\setminus R_V$.
	For large enough $c$, it is ensured that $G\setminus R_V$ will contain a connected component $C$
with at least $n/2$ vertices. In particular, there are $u,v\in C$ such that $d_{G}(u,v)=\Omega(\log
n)$. Accordingly, $d_{G'}(u,v)=\eps^{-1}\cdot\Omega(\log n)$.
	By our construction and the choice of $R_V$, $u,v$ belong to the same connected component also in
$G'\setminus R$.
	Let $P=(v_0=u,x_1,\dots,x_q=v)$ be some $u$-$v$ path in $G'\setminus R$. Using the distortion
guarantee $t$, and the triangle inequality in $X$:
	\[
	d_{G'}\rhop{\beta\cdot h}(u,v)\le d_{X}(f(u),f(v))\le\sum_{i=1}^{q}d_{X}(f(x_{i-1}),f(x_{i}))\le\sum_{i=1}^{q}t\cdot d_{G'}\rhop{h}(x_{i-1},x_{i})=q\cdot t~.
	\]
	Thus, $d_{G'}\rhop{\beta\cdot h}(u,v)$ is finite. As $\red{h}=1$ and
$d_{G'}(u,v)=\eps^{-1}\cdot\Omega(\log n)$, we conclude $\beta=\eps^{-1}\cdot\Omega(\log
n)=\eps^{-1}\cdot\Omega(\log (\eps N))$, as required.
\end{proof}

\subsection{Expected distortion with exclusion probability lower bound}
In the second lower bound we show that one has to pay expected distortion
$\Omega(\log n)$ even if we allow exclusion probability $\eps$.
This theorem completely disregards hop constraints.
The proof follows the lines of the original proof from \cite{Bar96}, and strengthens it to
incorporate exclusion probability.
Specifically, Bartal \cite{Bar96} showed that (1) the Lipschitz parameter of low-diameter
decompositions (LDDs) of expander graphs is $\Omega(\log n)$, and (2) if a metric space embeds into
trees with expected distortion $\alpha$, then it admits an LDD with Lipschitz parameter $O(\alpha)$.
The $\Omega(\log n)$ lower bound on stochastic tree embeddings follows.
Our proof is similar, where we introduce LDDs with exclusion probability, and show that the
Lipschitz parameter of expander graphs remains $\Omega(\log n)$.

\begin{theorem}[Expected distortion with exclusion probability lower
bound]\label{thm:ExpectedDIstortionLB}
	For every small enough $\eps$, there is an $n$-vertex graph $G=(V,E,w)$ (for arbitrarily large $n$)
such that every stochastic embedding of $G$ into trees with exclusion probability $\eps$ has
expected distortion $\Omega(\log n)$.
\end{theorem}
\begin{proof}[Proof sketch.]
	Let $G=(V,E)$ be a $d$-regular edge expander on $n$ vertices, with absolute constants $d\ge3$ and
edge expansion $\phi>0$; that is, for every $S\subseteq V$ with $|S|\le\frac n2$, at least $\phi|S|$ edges leave $S$
(see, e.g., \cite{HLW06}). Let $\Delta=\lfloor\log_d n\rfloor-2=\Omega(\log n)$. Every ball of radius $\Delta$ in $G$
contains at most $d^{\Delta+1}\le\frac nd<\frac n2$ vertices, so every cluster of diameter at most $\Delta$
contains fewer than $n/2$ vertices.
	A partial partition $\cC$ of $V$ is $\Delta$-bounded if every cluster $C\in\cC$ has diameter at
most $\Delta$. The set of points $\cup\cC$ that belong to some cluster are called included in $\cC$.
	The cluster containing $v$ (if any) is denoted by $C(v)$.
	A $(\Delta,\eps,\beta)$-\EMPH{LDDwEP} (low-diameter decomposition with exclusion probability) is a distribution $\cD_{\cC}$ over $\Delta$-bounded partial partitions such that every point $v\in V$ is excluded with probability $\Pr_{\cC\sim\cD_{\cC}}[v\notin\cup\cC]\le\eps$, and for every edge $e=(u,v)$, the probability that both $u,v$ are included and belong to different clusters is at most $\beta$: $\Pr_{\cC\sim\cD_{\cC}}[u,v\in \cup\cC~\&~C(u)\ne C(v)]\le\beta$.

	Clearly, for small enough $\eps$, in any $(\Delta,\eps,\beta)$-LDDwEP of $G$ it holds that
$\beta=\Omega(1)$. Indeed, fix a $\Delta$-bounded partial partition $\cC$ with excluded set
$R=V\setminus\cup\cC$, and let $Z(\cC)$ be the number of edges whose endpoints are both included and
belong to different clusters. Every cluster $C\in\cC$ contains at most $n/2$ vertices, so at least
$\phi|C|$ edges leave $C$, each going either to another cluster or to an excluded vertex. Summing over
all clusters, every edge counted in $Z(\cC)$ is counted twice, while at most $d|R|$ edges are incident
to excluded vertices. Hence $2Z(\cC)+d|R|\ge\phi\cdot(n-|R|)$. As every vertex is excluded with
probability at most $\eps$, $\E[|R|]\le\eps n$, and by linearity of expectation
	\[\sum_{\{u,v\}\in E}\Pr\left[u,v\in\cup\cC~\&~C(u)\ne C(v)\right]=\E[Z(\cC)]\ge\frac{\phi-(\phi+d)\eps}{2}\cdot n\ge\frac{\phi}{4}\cdot n~,\]
	for $\eps\le\frac{\phi}{2(\phi+d)}$. As $|E|=\frac{dn}{2}$, some edge $e^*=\{u^*,v^*\}$ satisfies
$\Pr[u^*,v^*\in\cup\cC~\&~C(u^*)\ne C(v^*)]\ge\frac{\phi}{2d}$. In particular, $\beta\ge\frac{\phi}{2d}=\Omega(1)$.

	Consider a stochastic embedding of $G$ into trees with exclusion probability $\eps$, and expected
distortion $\alpha$.
	We will construct a $(\Delta,\eps,O(\frac{\alpha}{\log n}))$-LDDwEP, and thus conclude
$\alpha=\Omega(\log n)$ as required.
	It is well known (see, e.g., \cite{KPR93,CF25}) that trees have an LDD (low-diameter decomposition)
with parameter $\rho=O(1)$. That is, we can partition the vertices of a tree $T$ into clusters of
diameter $\Delta$ such that for every pair of vertices $u,v$, they belong to different clusters with
probability at most $\rho\cdot\frac{d_T(u,v)}{\Delta}$.

	The construction of the $(\Delta,\eps,O(\frac{\alpha}{\log n}))$-LDDwEP is as follows. First
sample a tree $T$ with saved set $M$. Then sample an LDD into clusters of diameter $\Delta$ over the
included vertices w.r.t.\ the tree distances.
	As the embedding is dominating, every cluster will have diameter at most $\Delta$ also w.r.t.\ the
graph $G$ distances.
	Clearly the exclusion probability is at most $\eps$.
	Fix an edge $\{u,v\}$ in $G$.
	We use the law of total probability to analyze the probability that $u$ and $v$ are both included
and belong to different clusters:
	\begin{align*}
		\Pr\left[u,v\text{ included \& }C(u)\ne C(v)\right] & =\sum_{T,M}\Pr\left[T,M\right]\cdot\mathbf{1}_{u,v\in M}\cdot\Pr\left[C(u)\ne C(v)\mid T,M\right]\\
		& \le\sum_{T,M}\Pr\left[T,M\right]\cdot\rho\cdot\frac{d_{T,M}(u,v)}{\Delta}\\
		& =\frac{\rho}{\Delta}\cdot\E\left[d_{T,M}(u,v)\right]\le\frac{\rho}{\Delta}\cdot\alpha~,
	\end{align*}
    Here $\Pr[T,M]$ stands for the probability of sampling the tree $T$ with saved set $M$.
	where we used $d_G(u,v)=1$ for an edge $\{u,v\}$. Applying this bound to the edge $e^*$ from above, we get
$\frac{\phi}{2d}\le\frac{\rho}{\Delta}\cdot\alpha$, and thus $\alpha\ge\frac{\phi}{2d}\cdot\frac{\Delta}{\rho}=\Omega(\log n)$, as required.
\end{proof}

\subsection{Distortion with small  exclusion probability lower bound}\label{subsec:distortionLB}
Classically, the metric Ramsey problem asks how large a subset of an arbitrary $n$-point metric
can be embedded with distortion $t$ into a prescribed family of metric spaces.
Mendel and Naor \cite{MN07} showed that every $n$-point metric admits a Ramsey-type embedding
into an HST with distortion $O(k)$ and inclusion probability at least $n^{-\frac1k}$.
Choosing $k=\Theta(\eps^{-1}\cdot\log n)$ gives exclusion probability at most $\eps$ and
distortion $\eps^{-1}\cdot O(\log n)$.
Several earlier results provide partial answers concerning the optimality of this trade-off.
Despite these earlier efforts, an essentially matching lower bound for arbitrary tree targets remained missing. We establish such a bound in \Cref{thm:distortionLB} below.
Specifically, we show that there is an $n$-vertex graph such that every Ramsey-type embedding into arbitrary tree with excluded set of size $<\eps\cdot n$ has distortion
$\eps^{-1}\cdot\Omega(\log(\eps n))$.
We begin the subsection by reviewing the previous work. Later, we provide two different proofs of \Cref{thm:distortionLB}. One which is based on the Euler characteristic \cite{RR98}, and another elementary proof.

\paragraph{The regime $t=o(\log n)$.}
Bartal, Linial, Mendel, and Naor \cite{BLMN05Ramsey} proved that there
are $n$-point metric spaces such that every subset embedding into
$\ell_1$ with distortion $t$ has size at most
$C\cdot n^{1-\frac{c}{t}}$, for absolute constants $c,C>0$.
Since every tree metric embeds isometrically into $\ell_1$,  
this establishes the asymptotic tightness of \cite{MN07} for $t=o(\log n)$. 
However, this lower bound becomes trivial when $t$ is a sufficiently
large multiple of $\log n$ (indeed, every $n$-point metric space embeds
into $\ell_1$ with distortion $O(\log n)$ \cite{Bou85}).

\paragraph{Lower bound for HSTs.}
For Ramsey-type embeddings into HSTs, Bartal, Bollob\'{a}s, and Mendel
\cite{BBM06} gave a simple lower bound based on the unweighted path $P_n$.
Their argument implies that, for $0<\eps\le\frac12$, every embedding
of $P_n$ into an HST with an excluded set of size at most $\eps n$
requires distortion $\Omega(\eps^{-1}\log(\eps n))$.%
\footnote{As the result is simple, we provide here the full details
	(refining the argument of \cite[Proposition~26]{BBM06} and focusing on our case).
	Consider a Ramsey-type embedding of $P_n$ into an HST $\rho$
	with distortion $t$. Let $M=\{x_1<\cdots<x_m\}$ be the saved subset,
	and let $r=n-m$ be the size of the excluded set.
	We argue by induction on $m$ that
	$r\ge \frac{m}{2t}\log_2\frac{m}{2(t+1)}$.
	Fix $K=2(t+1)$. The base case ($m\le K$) holds trivially.
	Consider $m>K$.
	The ultrametric inequality gives $m-1\le x_m-x_1
	\le \rho(x_1,x_m)
	\le \max_{i<m}\rho(x_i,x_{i+1})
	\le t\max_{i<m}(x_{i+1}-x_i)$.
	Hence some gap between consecutive saved vertices contains at least
	$\frac{m-1}{t}-1\ge\frac{m}{2t}$ excluded vertices.
	Split at this gap, obtaining two sets of $a$ and $b$ saved vertices,
	where $a+b=m$.
	Applying the induction hypothesis to the two remaining intervals,
	and counting the excluded vertices in the gap separately, gives
	$
	r\ge
	\frac{a}{2t}\log_2\frac{a}{K}
	+\frac{b}{2t}\log_2\frac{b}{K}
	+\frac{m}{2t}
	\ge \frac{m}{2t}\log_2\frac{m}{K}$,
	where the last inequality follows from the convexity of $x\log_2 x$.
	Now suppose that $r\le\eps n$, so $m\ge n/2$.
	As $K\le4t$, using 	$r\ge \frac{m}{2t}\log_2\frac{m}{2(t+1)}$, we obtain
	$\log_2\frac{n}{8t}
	\le\log_2\frac{m}{K}
	\le\frac{2tr}{m}
	\le4\eps t$.
	It follows that
	$\log_{2}(\eps n)=\log_{2}\frac{n}{8t}+\log_{2}(8\eps t)\le4\eps t+8\eps t=12\eps t$, implying distortion $t\ge\frac{\log_{2}(\eps n)}{12\eps}$ and
	proving the claimed lower bound.}
This proves our \Cref{thm:distortionLB} for the special case of HSTs.

\paragraph{Previous lower bound for general trees.}
The metric composition framework of Bartal, Linial, Mendel, and Naor
\cite{BLMN05Ramsey}, applied to cycles (see also \cite{BFN22}),
implies a weaker analogue of \Cref{thm:distortionLB}.
Specifically, \cite{BLMN05Ramsey} implies that for every sufficiently small $\eps>0$ and arbitrarily large $n$,
there are $n$-vertex graphs such that every Ramsey-type embedding
into a tree with at most $\eps n$ excluded vertices has distortion
$\Omega\bigl(\frac{\log n}
{\eps\cdot\log(\eps^{-1}\log n)}\bigr)$.%
\footnote{The construction recursively replaces each vertex by a cycle
	of length $m$, for $\ell$ levels, giving $n=m^\ell$ points.
	Their argument shows that, unless the distortion is $\Omega(m)$,
	one must exclude at least one vertex from each cycle, together with
	all its descendants.
	Thus, at most $(m-1)^\ell$ points can be saved.
	Choosing $\ell=2\eps m$ gives
	$(m-1)^\ell=(1-\frac1m)^\ell n
	\le e^{-2\eps}n<(1-\eps)n$.
	Consequently, saving at least $(1-\eps)n$ points requires
	distortion $\Omega(m)$.
	As $\log n=2\eps m\log m$, we have $m\le\eps^{-1}\log n$, and thus distortion
	$\Omega(m)=\Omega\left(\frac{\log n}{\eps\log m}\right)\ge\Omega\left(\frac{\log n}{\eps\cdot\log(\eps^{-1}\log n)}\right)$.
	}
Consequently, this lower bound loses a factor of
$\log(\eps^{-1}\log n)$ compared with 
\Cref{thm:distortionLB}.

\paragraph*{Comparison with clan embeddings.} Roughly speaking, a clan embedding from $G$ to $T$ is a one-to-many embedding $f:V(G)\rightarrow2^{V(T)}$ where every vertex is mapped to a (disjoint) subset. 
Each vertex $v'\in f(v)$ is called a copy of $v$.
A clan embedding is dominating if the distance between any two copies is at least as large as the distance between their pre-images ($\forall u,v$, $d_G(u,v)\le\min_{u'\in f(u),~v'\in f(v)}d_T(u',v')$), and has distortion $t$ if the distance between some copies is distorted by at most $t$ ($\forall u,v$, $\min_{u'\in f(u),~v'\in f(v)}d_T(u',v')\le t\cdot d_G(u,v)$).
Filtser and Le \cite{FL21} proved that it is always possible to construct clan embedding with distortion  $\eps^{-1}\cdot O(\log  n)$, while the total number of copies is at most $(1+\eps)\cdot n$. 
By disregarding all the vertices with more than a single copy this also implies a Ramsey type guarantee: there is always a subset of size  $(1-\eps)\cdot n$ that can be embedded into a tree with distortion $\eps^{-1}\cdot O(\log  n)$.
Filtser and Le \cite{FL21} also showed that their result is tight. That is, there is a graph such that every clan embedding with at most $(1+\eps)\cdot n$ copies has distortion  $\eps^{-1}\cdot \Omega(\log  n)$. However, this lower bound does not imply anything on Ramsey-type guarantees.
On the other hand, our \Cref{thm:distortionLB} implies the lower bound from  \cite{FL21} (otherwise, if there were a better clan embedding, disregarding vertices with more than a single copy would imply a Ramsey-type guarantee better than our lower bound).

\paragraph*{Our lower bound.}
The graph $G'$ that we will use for the lower bounds is a constant degree expander with logarithmic girth, where we replace every edge by a path of length $\Theta(\eps^{-1})$ (similar to \cite{FL21}).
Our first proof is based on the Euler characteristic and a theorem of Rabinovich and Raz \cite{RR98}. Specifically, it shows that  using a Ramsey-type embedding into a tree one can construct an embedding of the entire graph $G$ into a graph $H$ with the same distortion, while the Euler characteristic $\chi(H)$ of $H$ is smaller than $\chi(G)$. \cite{RR98} then implies that the  Ramsey-type embedding had large distortion.

Next, we present a second, elementary proof. This proof is based on the fact that there is necessarily a cycle $C$ in $G'$ consisting only of saved vertices.
However, this cycle is not necessarily geodesic. That is, the shortest path between $C$ vertices might use non-cycle edges, which prevents standard girth-based lower bounds from applying.
The argument triangulates an auxiliary polygon on the cycle vertices, using diagonals whose
tree distances are no larger than the maximum distortion of a cycle edge.
If this stretch were less than a third of the girth, replacing the diagonals by shortest paths in $G'$ provides a closed walk of length less than the girth for each triangle.
Their edge multiplicities are even, but summing them modulo $2$ leaves exactly the original
cycle, leading to a contradiction.

\begin{theorem}[Distortion lower bound]\label{thm:distortionLB}
	For every small enough $\eps$, there is an $n$-vertex graph $G=(V,E,w)$ (for arbitrarily large $n$)
	such that every Ramsey-type embedding $f$ into a tree with excluded set of size at most $\eps\cdot n$ has
	distortion $\eps^{-1}\cdot\Omega(\log (\eps n))$.%
\end{theorem}
\begin{proof}
	The Euler characteristic of a graph $G$ is defined as $\chi(G):=|E(G)|-|V(G)|+1$.
	Our lower bound is based on the following theorem by Rabinovich and Raz \cite{RR98}.
	\begin{theorem}[\cite{RR98}]
		Consider an unweighted graph $G$ with girth $g$, and consider a (classic) embedding
		$f:G\rightarrow H$ of $G$ into a weighted graph $H$, such that $\chi(H)<\chi(G)$.
		Then $f$ has multiplicative distortion at least $\frac g4-\frac32$.
	\end{theorem}
	
	Let $G=(V,E)$ be a connected unweighted $d$-regular graph on $n$ vertices with girth
	$g=\Omega(\log n)$, where $d\ge3$ is an absolute constant \cite{LPS88}.
	Fix $0<\eps\le\frac{1}{8d}$, and set $k=\lfloor\frac{1}{4d\cdot\eps}\rfloor$.
	Construct $G'=(V',E')$ by replacing every edge of $G$ by a path of length $k+1$.
	$G'$ is still unweighted, has maximum degree $d$, and has girth $g'=(k+1)\cdot g$.
	Note that $G'$ has $N=n+k\cdot\frac{dn}{2}\le\frac{n}{4\eps}$ vertices.
	Furthermore, edge subdivision does not change the Euler characteristic. Thus
	\[
	\chi(G')=\chi(G)=|E(G)|-|V(G)|+1
	=\frac{d\cdot n}{2}-n+1=\frac{d-2}{2}\cdot n+1~.
	\]
	
	Consider a saved set $M\subseteq V'$, and let $f:M\rightarrow V(T)$ be a dominating embedding
	into an arbitrary weighted tree $T$ with distortion $t$ (w.r.t. $G'$ distances).
	Denote by $R=V'\setminus M$ the excluded set, where $|R|\le\eps\cdot N$.
	We construct a graph $H$ by adding to $T$ a new vertex $\hat u$ for every $u\in R$,
	and extending $f$ by setting $f(u)=\hat u$.
	In addition, for every edge $\{u,v\}\in E'$ incident to at least one vertex from $R$,
	we add to $H$ the edge $\{f(u),f(v)\}$ with unit weight.
	Note that the number of added edges is at most $|R|\cdot d$, while the number of added vertices
	is exactly $|R|$. Thus, as $\chi(T)=0$, the Euler characteristic of $H$ satisfies
	\[
	\chi(H)~~\le~~\chi(T)+|R|\cdot d-|R|=(d-1)\cdot|R|\le(d-1)\cdot\eps N\le\frac{d-1}{4}\cdot n\overset{(*)}{\le}\frac{d-2}{2}\cdot n~~\boldsymbol{<}~~\chi(G')~,
	\]
	where the inequality $^{(*)}$ holds since $d\ge3$.
	
	We argue that $f$ is a dominating embedding.
	First, fix distinct $u,v\in V'$ and consider an $f(u)$-$f(v)$ path $P$ in $H$ whose internal
	vertices do not belong to $f(V')$.
	As both endpoints of every added edge belong to $f(V')$, either $P$ is contained in $T$,
	or $P$ consists of a single added edge.
	In the first case, $u,v\in M$, and the domination guarantee in $T$ implies that
	$w(P)\ge d_T(f(u),f(v))\ge d_{G'}(u,v)$.
	In the second case, $\{u,v\}\in E'$ and $w(P)=1=d_{G'}(u,v)$.
	
	Next, every $f(u)$-$f(v)$ path in $H$ is a concatenation of paths whose only vertices in
	$f(V')$ are their endpoints.
	By induction on the number of these subpaths and the triangle inequality in $G'$, the weight
	of the whole path is at least $d_{G'}(u,v)$.
	In particular, by considering a shortest path, it follows that $d_H(f(u),f(v))\ge d_{G'}(u,v)$.
	
	Finally, we argue that $f$ has distortion
	at most $t$. 
	For every edge $\{u,v\}\in E(G')$, if $u,v\in M$, then
	$d_H(f(u),f(v))\le d_T(f(u),f(v))\le t$.
	Otherwise, we added an edge of weight $1$ between $f(u),f(v)$, and the same
	inequality holds since $t\ge1$.
	By following a shortest path in $G'$ and applying the triangle inequality in $H$, it follows
	that $d_H(f(u),f(v))\le t\cdot d_{G'}(u,v)$ for every $u,v\in V'$.
	
	Applying the theorem of Rabinovich and Raz \cite{RR98}, we conclude that
	\[
	t\ge\frac{g'}4-\frac32
	\ge\Omega(\frac{g}{d\cdot\eps})
	=\eps^{-1}\cdot\Omega(\log n)
	=\eps^{-1}\cdot\Omega(\log(\eps N))~.
	\]
\end{proof}

\begin{proof}[Alternative Elementary Proof]
    Let $G=(V,E)$ be a connected unweighted $d$-regular graph on $n$ vertices with girth
$g=\Omega(\log n)$, where $d\ge3$ is an absolute constant. Such graphs exist for arbitrarily
large $n$ (see, e.g., \cite{LPS88}).
    Fix $k=\lfloor\frac{1}{c\cdot\eps}\rfloor$ for some large enough constant $c$.
    Construct a new graph $G'=(V',E')$ by replacing every edge by a path of length $k+1$
(i.e., subdivide each edge $k$ times). All the edges have unit weight.
    Note that $G'$ has $N=n+k\cdot\frac{dn}{2}\le\frac{d}{c\cdot\eps}\cdot n$ vertices,
where the inequality holds for small enough $\eps$.
Its maximum degree is $d$, and its girth is
$g'=(k+1)\cdot g=\eps^{-1}\cdot\Omega(\log n)=\eps^{-1}\cdot\Omega(\log \eps N)$.

    Let $f$ be a dominating Ramsey-type embedding from $G'$ into an arbitrary weighted tree $T$
with distortion $t$, saved set $M$, and excluded set $R=V'\setminus M$ of size at most
$\eps\cdot N$.
We first argue that $G'\setminus R$ contains a cycle.
Indeed, $G'$ has $(k+1)\cdot\frac{dn}{2}=N+(\frac d2-1)\cdot n\ge N+\frac n2$ edges.
On the other hand, removing $R$ deletes at most
$d\cdot|R|\le d\cdot\eps N\le\frac{d^2}{c}\cdot n<\frac n2$ edges, for large enough $c$.
Thus $G'\setminus R$ still has more than $N$ edges and at most $N$ vertices,
and hence contains a simple cycle $C=(x_0,x_1,\dots,x_{q-1},x_0)$.

    We argue that the embedding has worst-case distortion at least
$\frac{g'}{3}$.
Suppose for the sake of contradiction that the embedding has distortion $t<g'/3$.
    As all the vertices of $C$ belong to the saved set $M$, every edge
$\{x_i,x_{i+1}\}\in C$ satisfies
$d_T(f(x_i),f(x_{i+1}))\le t\cdot d_{G'}(x_i,x_{i+1})=t$,
where indices are taken modulo $q$.

\begin{figure}[t]
	\centering
	\includegraphics[width=0.75\textwidth]{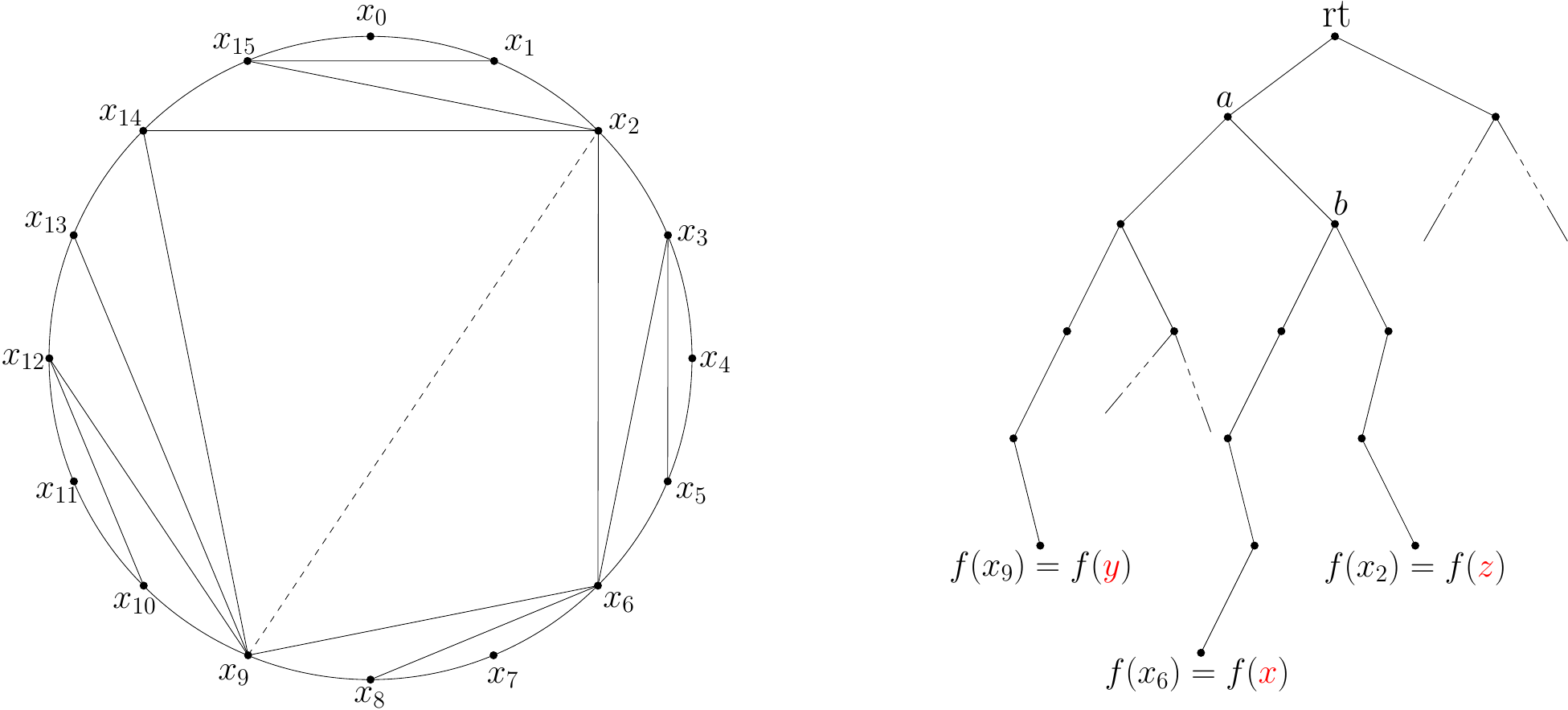}
	\caption{Illustration of the triangulation process.
		On the left-hand side, we repeatedly connect the two active neighbors
		of a vertex and declare that vertex inactive, gradually triangulating
		the cycle. The endpoints of every added diagonal have tree distance
		at most $t$.
		Just before adding the last diagonal (dashed), the active vertices
		are $x_2,x_6,x_9,x_{14}$.
		On the right-hand side, we illustrate the corresponding step in $T$,
		with $x=x_6$, $y=x_9$, and $z=x_2$.
		Here $a={\rm lca}(f(x),f(y))$ and $b={\rm lca}(f(x),f(z))$.
		Since $a$ is an ancestor of $b$ and $f(x)$ is farthest from the root
		$\rt$ among the images of active vertices,
		$d_T(a,f(z))\le d_T(a,f(x))$.
		Consequently, $d_T(f(y),f(z))\le d_T(f(y),f(x))\le t$,
		allowing us to add the dashed diagonal $\{x_2,x_9\}$ and declare $x_6$ inactive.}
	\label{fig:DistortionLB}
\end{figure}

    Consider an auxiliary convex polygon whose vertices are $x_0,x_1,\dots,x_{q-1}$,
in this cyclic order, see \Cref{fig:DistortionLB} (left) for illustration.
We will triangulate this polygon such that the endpoints of every diagonal have tree distance
at most $t$.
    This polygon and its triangulation are only for the sake of the argument, no planarity is assumed.
    Initially, all vertices of the polygon are active.
We maintain that the active vertices, in their original cyclic order, bound a single face,
and all other bounded faces are triangles.
Furthermore, consecutive active vertices have tree distance at most $t$.

    Root $T$ at an arbitrary vertex $\rt$.
While more than three active vertices remain, choose an active vertex $x$ maximizing the distance to the root
$d_T(\rt,f(x))$, and let $y,z$ be its two neighbors in the cyclic order of the active vertices.
    We claim that $d_T(f(y),f(z))\le t$.
    To see this, let $a={\rm lca}(f(x),f(y))$ and $b={\rm lca}(f(x),f(z))$.
Both $a,b$ lie on the $\rt$-$f(x)$ path. W.l.o.g., $a$ is an ancestor of $b$.
Then $a$ is also an ancestor of $f(z)$, and the choice of $x$ implies
$d_T(a,f(z))\le d_T(a,f(x))$. It follows that
\[
    d_T(f(y),f(z))
    \le d_T(f(y),a)+d_T(a,f(z))
    \le d_T(f(y),a)+d_T(a,f(x))
    =d_T(f(y),f(x))\le t~.
\]
Here, the last inequality is by our inductive hypothesis. 
    Add the diagonal $\{y,z\}$ and declare $x$ inactive.
This diagonal splits the face bounded by the active vertices into the triangle $y,x,z$
and a face bounded by the remaining active vertices, in their original cyclic order.
The inequality above ensures that consecutive active vertices still have tree distance
at most $t$. Thus both properties are maintained.
Eventually, when only three active vertices remain, their face is also a triangle.
Consequently, all bounded faces are triangles, and we obtain the required triangulation.
See \Cref{fig:DistortionLB} for an illustration.

    For every side or diagonal $\{u,v\}$ of the triangulation, fix a shortest $u$-$v$ path
$P_{u,v}$ in the original graph $G'$.
As $f$ is dominating, this path has length $|P_{u,v}|=d_{G'}(u,v)\le d_T(f(u),f(v))\le t$.
    In particular, for every original cycle edge $\{x_i,x_{i+1}\}$,
$P_{x_i,x_{i+1}}=(x_i,x_{i+1})$.
These paths may intersect and may contain excluded vertices, as distances are measured in $G'$.
    Replacing the three sides of each triangle by their associated paths gives a closed walk
in $G'$ of length at most $3t<g'$.
    Every edge of $G'$ must occur an even number of times in such a walk.
Indeed, otherwise the nonempty subgraph consisting of the edges traversed an odd number of times
has even degree at every vertex, and hence contains a simple cycle of length less than $g'$,
contradicting the girth of $G'$.

    Finally, sum (modulo $2$) the edge multiplicities of all the closed walks corresponding to the triangles in the triangulation.
Every diagonal belongs to exactly two triangles, where we use the same fixed path for both,
and hence its path cancels. Every boundary edge belongs to exactly one triangle.
Thus the sum is precisely the edge set of $C$, which is nonempty.
On the other hand, every individual closed walk has even multiplicity on every edge,
and hence their sum is zero, a contradiction.
    We conclude that
$t\ge\frac{g'}{3}
=\eps^{-1}\cdot\Omega(\log(\eps N))$, as required.
\end{proof}

\section{Application: Hop-Constrained Oblivious Routing}

In this section we show that \Cref{thm:main_ultra} implies improved h.c. oblivious routing, by
plugging it into the framework of Ghaffari, Haeupler, and Zuzic~\cite{GHZ21}.
The improvements are summarized in the following table.

\begin{table}[h]
\centering
\renewcommand{\arraystretch}{1.2}
\begin{tabular}{|c|c|l|}
    \hline
    \textbf{Hop-stretch} & \textbf{Congestion approx.} & \textbf{Reference} \\ \hline
    $O(\log^7 n)$ & $O(\log^2 n\cdot\log^2(h\log n))$ & \cite{GHZ21} \\ \hline
    \rowcolor[HTML]{EFEFEF} $\tilde{O}(\log^5 n)$ & $\tilde{O}(\log^2 n)$ & \Cref{cor:ImprovedRouting} \\ \hline
\end{tabular}
\caption{$h$-hop oblivious routing for general graphs with polynomial capacities.}
\label{tab:routing-comparison}
\end{table}

\subsection{Problem Specification}
We begin by recalling the relevant definitions from~\cite{GHZ21}.
A \emph{capacitated graph} is a graph $G=(V,E,c)$ with capacities $c:E\to[1/L,L]$, where
$L=\poly(n)$ is the aspect ratio.

\begin{definition}[Routing scheme {\cite[Def.~1.1]{GHZ21}}]\label{def:RoutingScheme}
  A \emph{routing scheme} $R=\{R_{s,t}\}_{s,t\in V}$ for a graph $G=(V,E)$ is a collection where
each $R_{s,t}\in\R_{\ge0}^{E}$ is a (fractional) unit $s$--$t$ flow in $G$.
  We say $R$ is \emph{$\red{h}$-hop} if each flow $R_{s,t}$ can be written as a positive sum of
paths with each having at most $\red{h}$ hops.
\end{definition}

A \emph{demand} is a matrix $\mathcal{D}:V\times V\to\R_{\ge0}$.
The \emph{congestion} of a flow $f\in\R_{\ge0}^{E}$ on a capacitated graph is
$\operatorname{cong}_G(f)=\max_{e\in E}f_e/c_e$, and we write
$\operatorname{cong}_G(\mathcal{D},R)=\operatorname{cong}_G\big(\sum_{s,t}\mathcal{D}_{s,t}R_{s,t}\big)$.
Given a demand $\mathcal{D}$, let $\opt\rhop{h}(\mathcal{D})$ denote the minimum of
$\operatorname{cong}_G(\mathcal{D},R)$ over all routing schemes $R$ in which every $R_{s,t}$ with
$\mathcal{D}_{s,t}>0$ is a positive sum of paths with at most $\red{h}$ hops. If some pair with
$\mathcal{D}_{s,t}>0$ is not connected by an $\red{h}$-hop path, then
$\opt\rhop{h}(\mathcal{D})=\infty$ (following \cite[Section~4.3]{GHZ21}).

\begin{definition}[$h$-hop oblivious routing
{\cite[Def.~2.8]{GHZ21}}]\label{def:HopObliviousRouting}
  An \emph{$\red{h}$-hop oblivious routing} for a capacitated graph $G=(V,E,c)$ is a routing scheme
$R$ with:
  \begin{itemize}
  \item \emph{Hop-stretch} $\red{\beta}\ge1$: for all $s,t\in V$ connected by an $\red{h}$-hop
path in $G$, every path $p\in\supp(R_{s,t})$ has $\hop(p)\le\red{\beta}\cdot h$.
  \item \emph{Congestion approximation} $\alpha\ge1$: for every demand $\mathcal{D}$,
$\operatorname{cong}_G(\mathcal{D},R)\le\alpha\cdot\opt\rhop{h}(\mathcal{D})$.
  \end{itemize}
\end{definition}

\subsection{Partial Tree Embeddings}

\begin{figure}[h]
  \centering
  \includegraphics[width=0.7\textwidth]{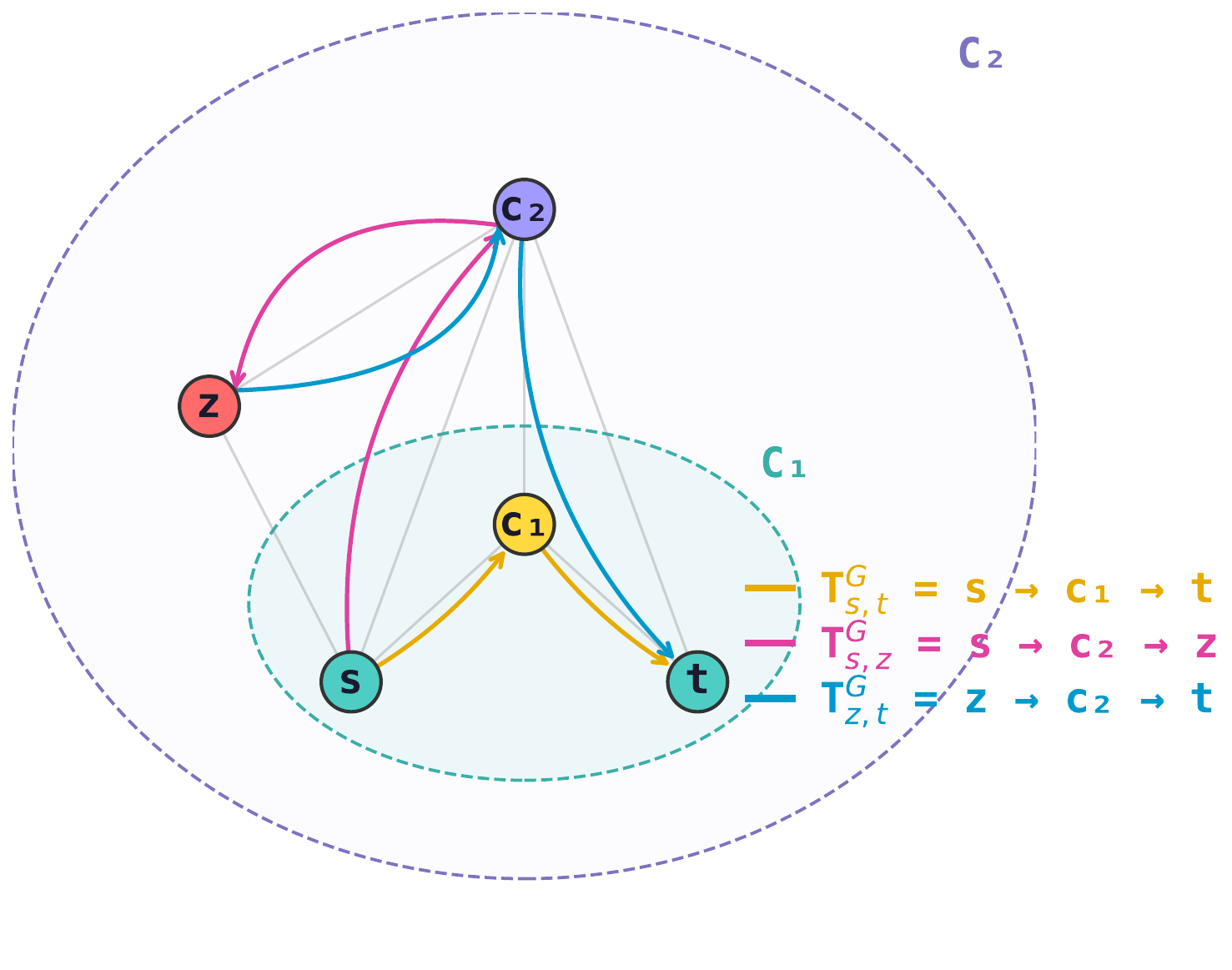}
  \caption{Why center-based HST routing is \emph{not} subadditive. In \emph{center-based routing} of
\Cref{thm:main_ultra}, each pair $u,v$ is routed via shortest paths to and from the center of their
LCA cluster in the HST. The figure shows a two-level HST: cluster $C_1$ (center $c_1$) is nested
inside $C_2$ (center $c_2$). Nodes $s,t \in C_1$ and $z \notin C_1$. The direct route $T^G_{s,t}$
traverses edge $s\text{--}c_1$ (gold), while the segmented routes $T^G_{s,z}$ and $T^G_{z,t}$ both
bypass $c_1$ and route through $c_2$ (pink and cyan). On edge $s\text{--}c_1$:
$\operatorname{flow}(T^G_{s,t}) = 1 > 0 = \operatorname{flow}(T^G_{s,z}) +
\operatorname{flow}(T^G_{z,t})$.}
  \label{fig:subadditivity-counterexample}
\end{figure}

The \cite{GHZ21} framework cannot use stochastic Ramsey trees directly: it requires the routing
induced by each tree to satisfy \emph{subadditivity}, i.e.,
$\operatorname{flow}(T^{G}_{a,c})\le\operatorname{flow}(T^{G}_{a,b})+\operatorname{flow}(T^{G}_{b,c})$ for all $a,b,c\in V(T)$, where $\operatorname{flow}(p)\in\R_{\ge0}^{E}$ counts edge traversals and the inequality and summation are coordinate-wise (applied on each edge independently).
Routing through HST cluster centers does \emph{not} satisfy this property in general (see
\Cref{fig:subadditivity-counterexample}).

Partial tree embeddings resolve this: since $T^{G}_{a,c}$ is defined as the concatenation of
edge-paths along the tree, subadditivity holds structurally.

\begin{definition}[Partial tree embedding {\cite[Def.~8]{HHZ21}}]\label{def:PartialTreeEmbedding}
  A \emph{partial tree embedding} $(T,T^{G})$ on a weighted graph $G=(V,E,w)$ consists of:
  \begin{enumerate}
  \item A rooted weighted tree $T=(V(T),E(T),w_{T})$ with $V(T)\subseteq V$.
  \item A mapping $T^{G}$ that sends each tree edge $e=\{u,v\}\in E(T)$ to a path $T_{e}^{G}$ in $G$
between $u$ and $v$.
  \end{enumerate}
  For any two vertices $u,v\in V(T)$, we write $T_{u,v}^{G}$ for the concatenation of the edge-paths
along the unique $u$--$v$ tree path.
  The embedding is \emph{dominating} if $w_{G}(T_{u,v}^{G})\le d_{T}(u,v)$ for all $u,v\in V(T)$.
\end{definition}

\begin{definition}[$h$-hop partial embedding distribution
{\cite[Def.~2.3]{GHZ21}}]\label{def:HopPartialEmbedding}
  An \emph{$h$-hop partial embedding distribution} is a distribution $\cT$ over dominating partial
tree embeddings $(T,T^{G})$ on a weighted graph $G$.
  We annotate $\cT$ with the following properties:
  \begin{itemize}
  \item $\cT$ has \emph{hop-stretch} $\red{\beta}\ge1$ if each $(T,T^{G})\in\supp(\cT)$ satisfies
$\hop(T^{G}_{u,v})\le\red{\beta}\cdot h$ for all $u,v\in V(T)$.
  \item $\cT$ has \emph{exclusion probability} $\eps>0$ if $\Pr_{(T,\cdot)\sim\cT}[v\in
V(T)]\ge1-\eps$ for every $v\in V$.
  \item $\cT$ has \emph{expected distortion} $\alpha\ge1$ if for all $u,v\in V$,
    $$\E_{(T,\cdot)\sim\cT}\left[d_{T}(u,v)\cdot\mathbf{1}_{u,v\in V(T)}\right]\le\alpha\cdot d_{G}\rhop{h}(u,v)~.$$
    (The product is taken to be zero whenever $u\notin V(T)$ or $v\notin V(T)$.)
  \end{itemize}
\end{definition}

\begin{lemma}[From stochastic Ramsey HST to partial tree embedding]\label{lem:PartialEmbFromHST}
  Consider an $n$-vertex \emph{complete} graph $G=(V,\binom{V}{2},w)$ with polynomial weights and
parameters $\red{h}\in[n]$, $\eps\in(0,1)$.
  Suppose there is a stochastic hop-constrained Ramsey-type embedding into HSTs
(\Cref{def:Stochastic}) with hop parameter $\red{h}$, exclusion probability $\eps$, expected
distortion $\alpha$, and hop-stretch $\red{\beta}$.
  Then there exists an $\red{h}$-hop partial embedding distribution $\cT$
(\Cref{def:HopPartialEmbedding}) with:
  \begin{enumerate}
  \item hop-stretch $\red{O(\beta\cdot\log n)}$,
  \item exclusion probability $\eps$,
  \item expected distortion $O(\alpha)$.
  \end{enumerate}
\end{lemma}

\begin{proof}
  Sample $(f,M)\sim\cD$ from the stochastic Ramsey embedding. The image of $f$ is an ultrametric
(HST) $U$ with leaves $V$.

  \emph{Step~1: Capping and rounding labels.}
  By scaling, assume $\min_e w(e)=1$, and let $W=\max_e w(e)=\poly(n)$.
  Since $G$ is complete, $d_G\rhop{\beta h}(u,v)\le w(\{u,v\})\le W$ for all $u\neq v$.
  Hence, replacing every label $\ell(z)$ by $\min\{\ell(z),W\}$ yields an HST that still
dominates $d_G\rhop{\beta h}$; since this only decreases distances, it preserves the
expected-distortion guarantee.
  Next, round every non-zero label up to the nearest power of~$2$, which preserves domination and
increases distances by at most a factor of~$2$. Finally, suppress unary internal nodes and contract
every parent--child edge with equal labels; this does not change distances between leaves.
  Now every internal node is the LCA of two distinct leaves $u,v$, so by domination its label is
$d_U(u,v)\ge d_G\rhop{\beta h}(u,v)\ge1$. Thus all internal labels are powers of $2$ in $[1,2W]$
and strictly decrease along every root-to-leaf path, so $U$ has $L=O(\log W)=O(\log n)$ levels.

  \emph{Step~2: Partial tree embedding with Steiner points.}
  Let $T'$ be the minimal Steiner subtree of $U$ spanning the saved set $M$; its leaves are
exactly~$M$ and its internal nodes are HST nodes (which are Steiner points, not vertices of~$G$).
  We turn $T'$ into a weighted tree by assigning weight $\ell(a)-\ell(b)$ to each parent--child edge
$(a,b)$, where $\ell(\cdot)$ denotes the HST radius label. For leaves $u,v\in M$ with LCA $a$, the
path distance telescopes to $d_{T'}(u,v)=2\,\ell(a)=2\,d_U(u,v)$.
  Since $U$ has $L=O(\log n)$ levels, any root-to-leaf path in $T'$ has at most $L$ edges, so any
path in $T'$ crosses at most $2L$ edges.

  \emph{Step~3: Steiner point removal.}
  The tree $T'$ has $V(T')\not\subseteq V$ due to internal HST nodes.
  By Gupta~\cite{Gupta01} (see also~\cite{FKT19}), given a weighted tree $T'$ and terminals
$K\subseteq V(T')$, there exists a minor $M'$ of $T'$ with $V(M')=K$ satisfying $d_{T'}(u,v) \le
d_{M'}(u,v) \le 8\,d_{T'}(u,v)$ for all $u,v\in K$.
  We apply this with $K=M$ to obtain a tree $T$ with $V(T)=M\subseteq V$.
  For each edge $\{u,v\}\in E(T)$, we define $T^G_{u,v}$ as any path in $G$ of weight at most
$d_U(u,v)\le w_T(u,v)$ and at most $\red{\beta h}$ hops (which exists by the domination property of
the Ramsey embedding).
  The $O(1)$ factors from rounding and SPR are absorbed into $O(\alpha)$ expected distortion.
  Since $T$ is a minor of $T'$, its depth is at most $L$, and hence the hop-stretch is
$O(\beta\cdot\log n)$.
\end{proof}

Applying \Cref{lem:PartialEmbFromHST} with the parameters of \Cref{thm:main_ultra}, we obtain the
following.

\begin{corollary}[Improved partial tree embedding]\label{cor:ImprovedPartialEmb}
  For every $n$-vertex complete graph $G=(V,\binom{V}{2},w)$ with polynomial weights, every
$\red{h}\in[n]$, and every $\eps\in(0,1)$, there exists an $\red{h}$-hop partial embedding
distribution with:
  \begin{enumerate}
  \item hop-stretch $\tilde{O}(\log^2 n)/\eps$,
  \item exclusion probability $\eps$,
  \item expected distortion $\tilde{O}(\log n)$.
  \end{enumerate}
  This improves on~\cite{HHZ21}, which achieves hop-stretch $O(\log^3 n/\eps)$ and expected
distortion $O(\log n\cdot\log\frac{\log n}{\eps})$.
\end{corollary}
\begin{proof}
  By \Cref{thm:main_ultra}, there is a stochastic hop-constrained Ramsey-type embedding into HSTs
with exclusion probability $\eps$, expected distortion $\tilde{O}(\log n)$, and hop-stretch
$\eps^{-1}\cdot\tilde{O}(\log n)$.
  Applying \Cref{lem:PartialEmbFromHST} gives an $\red{h}$-hop partial embedding distribution with
expected distortion $\tilde{O}(\log n)$, exclusion probability $\eps$, and hop-stretch
$O(\eps^{-1}\cdot\tilde{O}(\log n)\cdot\log n)=\tilde{O}(\log^2 n)/\eps$.
\end{proof}

\subsection{Improved Hop-Constrained Oblivious Routing}

We now state how partial tree embeddings are used to construct h.c.\ oblivious routings~\cite{GHZ21}
in parameterized form, making the parameter dependence explicit.

\begin{lemma}[{GHZ21, parameterized; cf.~\cite[Theorem~3.1]{GHZ21}}]\label{lem:GHZ21param}
  Suppose that for every complete weighted graph $G'$ with polynomially-bounded weights and every
$0<\eps<1/3$, there exists a $1$-hop partial embedding distribution with expected distortion
$\alpha(\eps)$, hop-stretch $\beta(\eps)$, and exclusion probability $\eps$.
  Then for every general capacitated graph $G$ with polynomially-bounded capacities and every
$\red{h}\ge1$, there exists an $\red{h}$-hop oblivious routing (\Cref{def:HopObliviousRouting})
with:
  \begin{itemize}
  \item congestion approximation $O\!\big(\alpha(\eps_1)\cdot\alpha(\eps_2)\big)$,
  \item hop-stretch $O\!\big(\beta(\eps_2)/\red{h}\big)$,
  \end{itemize}
  where $\eps_1=\frac{1}{4\red{h}}$ and $\eps_2=\frac{1}{O(\log n\cdot\beta(\eps_1))}$.
\end{lemma}

\begin{proof}[Proof]
  The GHZ21 framework uses the partial embedding theorem \emph{twice}:
  \begin{enumerate}
  \item \textbf{First invocation} ($\eps=\eps_1$). Via LP duality (Lemma~3.7 of~\cite{GHZ21}), a
$1$-hop partial embedding distribution with expected distortion $\alpha(\eps_1)$ and hop-stretch
$\beta(\eps_1)$ yields a $\cD^{(1)}$-router (see \Cref{subsec:D1Routers}) with congestion
$O(\alpha(\eps_1))$ and dilation $\beta(\eps_1)$.
  By Lemma~4.3 of~\cite{GHZ21}, the choice $\eps_1=1/(4\red{h})$ ensures the induced routing is a
$\frac{1}{2}$-subflow routing with congestion approximation $O(\alpha(\eps_1))$ and hop-stretch
$\beta(\eps_1)/\red{h}$.
  \item \textbf{Second invocation} ($\eps=\eps_2$). To boost the failure probability from $1/2$ to
$n^{-O(1)}$ (Lemma~4.4 of~\cite{GHZ21}), one samples $r=O(\log n)$ cover paths and requires a second
$\cD^{(1)}$-router whose exclusion probability is $\eps_2=1/O(r\cdot\beta(\eps_1))$. This second
router has congestion $O(\alpha(\eps_2))$ and dilation $\beta(\eps_2)$.
  \end{enumerate}
  The congestions multiply: $O(\alpha(\eps_1)\cdot\alpha(\eps_2))$. The final hop-stretch is
$\beta(\eps_2)/\red{h}$, determined by the dilation of the second router.
  Failure elimination and extension to general graphs (Section~4.3 of~\cite{GHZ21}) add only
constant factors.
\end{proof}

Applying \Cref{lem:GHZ21param} with the partial embedding from \Cref{cor:ImprovedPartialEmb} (which
has $\alpha(\eps)=\tilde{O}(\log n)$ and $\beta(\eps)=\tilde{O}(\log^2 n)/\eps$), we obtain the
following improvement.

\begin{corollary}[Improved h.c. oblivious routing]\label{cor:ImprovedRouting}
  For every general capacitated graph $G$ with polynomially-bounded capacities and every
$\red{h}\ge1$, there exists an $\red{h}$-hop oblivious routing with:
  \begin{itemize}
  \item congestion approximation $\tilde{O}(\log^2 n)$,
  \item hop-stretch $\tilde{O}(\log^5 n)$.
  \end{itemize}
\end{corollary}
\begin{proof}
  We apply \Cref{lem:GHZ21param} with the partial embedding from \Cref{cor:ImprovedPartialEmb},
which gives $\alpha(\eps)=\tilde{O}(\log n)$ and $\beta(\eps)=\tilde{O}(\log^2 n)/\eps$. Then:
  \begin{itemize}
  \item $\eps_1=1/(4\red{h})$: $\alpha(\eps_1)=\tilde{O}(\log n)$ and
$\beta(\eps_1)=\tilde{O}(\red{h}\log^2 n)$.
  \item $\eps_2=1/O(\log n\cdot\tilde{O}(\red{h}\log^2 n))=1/\tilde{O}(\red{h}\log^3 n)$:
$\alpha(\eps_2)=\tilde{O}(\log n)$ and $\beta(\eps_2)=\tilde{O}(\red{h}\log^5 n)$.
  \end{itemize}
  Congestion: $O(\alpha(\eps_1)\cdot\alpha(\eps_2))=\tilde{O}(\log^2 n)$.
  Hop-stretch: $O(\beta(\eps_2)/\red{h})=\tilde{O}(\log^5 n)$.
\end{proof}

\section{Application: Network Design}\label{sec:NetworkDesign}

In this section, we show how our improved stochastic Ramsey embedding (\Cref{thm:main_ultra}) yields
tighter approximation guarantees for several hop-constrained network design problems, by improving
the \EMPH{key intermediary routing primitive}: the $\cD^{(1)}$-router of Ghaffari, Haeupler, and
Zuzic~\cite{GHZ21}.

\subsection{Improved $\boldsymbol{\cD^{(1)}}$-Routers}\label{subsec:D1Routers}
Conceptually, a $\cD^{(1)}$-router is the hop-constrained analogue of R\"{a}cke's celebrated cut-tree
decomposition~\cite{Racke08}.
In classical oblivious routing, a distribution over \emph{complete} tree embeddings that routes the
canonical one-hop demand $\cD^{(1)}$ (with $c_e$ units of demand across each edge $e$, i.e.,
$\cD^{(1)}_{s,t}=\mathbf{1}_{\{s,t\}\in E}\cdot c_{\{s,t\}}$) with low congestion,
automatically gives an oblivious routing competitive on \emph{all} demands. A $\cD^{(1)}$-router is
precisely such a distribution in the h.c.\ setting optimized to route the canonical one-hop demand
$\cD^{(1)}$.

\begin{definition}[$\cD^{(1)}$-router {\cite[Def.~3.6]{GHZ21}}]\label{def:D1Router}
  A \emph{$\cD^{(1)}$-router} for a capacitated graph $G=(V,E,c)$ is a distribution~$\cT$ over
dominating partial tree embeddings $(T,T^G)$ (\Cref{def:PartialTreeEmbedding}) annotated with the
following properties:
  \begin{enumerate}
    \item $\cT$ has \emph{dilation} $\red{\beta}\ge1$ if every $(T,T^G)\in\supp(\cT)$ satisfies
$\hop(T^G_{u,v})\le\red{\beta}$ for all $u,v\in V(T)$.
    \item $\cT$ has \emph{exclusion probability} $\eps>0$ if for every $v\in V$,
$\Pr_{(T,\cdot)\sim\cT}[v\in V(T)]\ge 1-\eps$.
    \item $\cT$ has \emph{congestion} $\alpha\ge1$ if
    $$\sum_{\{u,v\}\in E}\, c_{\{u,v\}}\cdot \E_{(T,T^G)\sim\cT}\!\left[\mathbf{1}_{u,v\in V(T)}\cdot\operatorname{flow}(T^G_{u,v})\right] ~\le~ \alpha\cdot\vec{c}_G~,$$
    where the inequality is entry-wise and $\operatorname{flow}(T^G_{u,v})\in\R_{\ge0}^{E}$ counts
edge traversals along the mapped path.
  \end{enumerate}
\end{definition}

Via LP duality, Ghaffari, Haeupler, and Zuzic~\cite[Lemma~3.7]{GHZ21} showed that these are essentially equivalent
to h.c.\ partial tree embeddings. Plugging in our improved partial tree embedding
(\Cref{cor:ImprovedPartialEmb}), we immediately obtain:

\begin{corollary}[Improved $\cD^{(1)}$-router]\label{cor:ImprovedD1Router}
  For every complete capacitated graph $G$ with polynomially-bounded capacities and every
$0<\eps<1/3$, there exists a $\cD^{(1)}$-router with:
  \begin{itemize}
    \item congestion $\tilde{O}(\log n)$ \quad (improved from $O(\log n\cdot\log\frac{\log
n}{\eps})$~\cite{GHZ21}),
    \item dilation $\tilde{O}(\log^2 n)/\eps$ \quad (improved from $O(\log^3 n/\eps)$~\cite{GHZ21}).
  \end{itemize}
\end{corollary}
\begin{proof}
  By \Cref{cor:ImprovedPartialEmb}, the improved partial embedding has expected distance stretch
$\tilde{O}(\log n)$ and dilation $\tilde{O}(\log^2 n)/\eps$. The result follows by LP
duality~\cite[Lemma~3.7]{GHZ21}.
\end{proof}

\subsection{Downstream Applications}
Chekuri and Jain~\cite{CJ24} demonstrated that $\cD^{(1)}$-routers serve as a powerful LP-rounding
primitive, yielding polylogarithmic (bicriteria) approximations for a variety of hop-constrained
network design problems.
Because our improved $\cD^{(1)}$-router (\Cref{cor:ImprovedD1Router}) sharpens both congestion and
dilation, plugging it into the framework of~\cite{CJ24} uniformly improves all of their downstream
guarantees.
\Cref{tab:CJ24} summarizes the original and improved bounds.

\begin{table}[ht]
\centering
\renewcommand{\arraystretch}{1.2}
\begin{tabular}{|l|c|c|l|}
    \hline
    \textbf{Problem} & \textbf{Cost $\alpha$} & \textbf{Hop $\red{\beta}$} & \textbf{Ref.} \\ \hline
    $\cD^{(1)}$-router
      & $O(\log n\cdot\log\frac{\log n}{\eps})$
      & $O(\frac{\log^3 n}{\eps})$
      & \cite[Lem.~3.7]{GHZ21} \\ \hline
    \rowcolor[HTML]{EFEFEF} $\cD^{(1)}$-router
      & $\tilde{O}(\log n)$
      & $\tilde{O}(\frac{\log^2 n}{\eps})$
      & \Cref{cor:ImprovedD1Router} \\ \hline\hline
    BaB Set Connectivity
      & $O(\log D \cdot \log^7(nr))$
      & ---
      & \cite[Thm~1.1]{CJ24} \\ \hline
    \rowcolor[HTML]{EFEFEF} BaB Set Connectivity
      & $\tilde{O}(\log D \cdot \log^6(nr))$
      & ---
      & \Cref{cor:BaBSC} \\ \hline
    Fault-HCND, single-source
      & $O(k^3 \log^6 n)$
      & $O(k^k \log^3 n)$
      & \cite[Thm~1.3]{CJ24} \\ \hline
    \rowcolor[HTML]{EFEFEF} Fault-HCND, single-source
      & $\tilde{O}(k^3 \log^5 n)$
      & $\tilde{O}(k^k \log^2 n)$
      & \Cref{cor:FaultHCND} \\ \hline
    Fault-HCND, $k{=}2$
      & $O(\log^6 n \cdot \log^2 r)$
      & $O(\log^3 n \cdot \log r)$
      & \cite[Thm~1.4]{CJ24} \\ \hline
    \rowcolor[HTML]{EFEFEF} Fault-HCND, $k{=}2$
      & $\tilde{O}(\log^5 n \cdot \log^2 r)$
      & $\tilde{O}(\log^2 n \cdot \log r)$
      & \Cref{cor:FaultHCND} \\ \hline
\end{tabular}
\caption{Applications of $\cD^{(1)}$-routers from~\cite{CJ24}: original bounds vs.\ improved bounds
via \Cref{cor:ImprovedD1Router}. Hop bounds improve by an $\tilde{\Omega}(\log n)$ factor. Cost
bounds improve by the $\tilde{\Omega}(\log\frac{\log n}{\eps})$ factor removed from the router
congestion, where~\cite{CJ24} use $\eps=\Theta(1/\red{h})$; this is $\tilde{\Omega}(\log n)$ for BaB
Set Connectivity, and for Fault-HCND when $\red{h}\ge n^{\Omega(1)}$. $\tilde{O}(\cdot)$ hides
$\mathrm{poly}(\log\log n)$ factors.}
\label{tab:CJ24}
\end{table}

All proofs below follow the corresponding proofs in~\cite{CJ24} verbatim, with two substitutions
from \Cref{cor:ImprovedD1Router}:
\begin{enumerate}
\item The $\cD^{(1)}$-router \emph{congestion} improves from $O(\log n\cdot\log\frac{\log n}{\eps})$
to $\tilde{O}(\log n)$, which propagates through Lemma~4.1 of~\cite{CJ24} (cost analysis of
Algorithm~2).
\item The $\cD^{(1)}$-router \emph{dilation} improves from $O(\frac{\log^3 n}{\eps})$ to
$\tilde{O}(\frac{\log^2 n}{\eps})$, which lowers all hop-stretch factors.
\end{enumerate}

\subsection{Buy-at-Bulk Set Connectivity}\label{subsec:BaBSC}

Buy-at-bulk network design aims to route demands using subadditive edge costs, modeling economies of
scale where aggregating traffic yields cheaper routing. While the classical problem does not
intrinsically enforce hop constraints, well-known reductions to its hop-constrained counterpart
allow us to leverage our improved $\cD^{(1)}$-routers as the core approximation engine.

\begin{definition}[Buy-at-Bulk Set Connectivity]
  Given a graph $G=(V,E)$, a monotone subadditive cost function $f_e:\R_{\ge0}\to\R_{\ge0}$ for each
edge $e\in E$, and demand set-pairs $(S_i,T_i)$ with $S_i,T_i\subseteq V$ and demands $\delta(i)$
for $i\in[r]$, route $\delta(i)$ units of flow from $S_i$ to $T_i$ for each~$i$.
  The cost of a routing is $\sum_{e\in E}f_e(x_e)$, where $x_e$ is the total flow on~$e$.
  The goal is to find a routing of minimum cost.
\end{definition}

\begin{corollary}[Improved BaB Set Connectivity]\label{cor:BaBSC}
  There exists an $\tilde{O}(\log D \cdot \log^6(nr))$-approximation for Buy-at-Bulk Set
Connectivity with respect to the LP relaxation of~\cite{CJ24}, where $D=\max_i\delta(i)$.
\end{corollary}
\begin{proof}
  By Lemma~3.1 of~\cite{CJ24}, an $(\alpha,\beta)$-bicriteria approximation for Hop-Constrained Set
Connectivity (HCSC) with respect to the LP yields an $O(\log D\cdot(\alpha\log n+\beta))$-approximation
for BaB Set Connectivity with respect to the LP.
  The HCSC algorithm (Algorithm~2 of~\cite{CJ24}, Section~4.3) uses oblivious tree rounding
(Lemma~2.6 of~\cite{CJ24}) with $\gamma=O(\log^3 n)$, $\tau=O(\log r)$ iterations, and the
$\cD^{(1)}$-router congestion $\sigma$ from Lemma~2.4 of~\cite{CJ24}.
  With our improved $\cD^{(1)}$-router (\Cref{cor:ImprovedD1Router}), $\sigma$ improves from
$O(\log^2 n)$ to $\tilde{O}(\log n)$, giving $\alpha_{\mathrm{HCSC}}=\tilde{O}(\log^4 n\cdot\log r)$
and $\beta_{\mathrm{HCSC}}=\tilde{O}(\log^2 n)$.
  Substituting into the reduction: $\tilde{O}(\log D\cdot(\log^4 n\cdot\log r\cdot\log n + \log^2
n))=\tilde{O}(\log D\cdot\log^5 n\cdot\log r)=\tilde{O}(\log D\cdot\log^6(nr))$.
\end{proof}

\subsection{Fault-Tolerant Hop-Constrained Network Design}\label{subsec:FaultHCND}

Likewise, while classical Fault-Tolerant Network Design seeks survivability without bounds on path
length, framing the requirements through an $(h,k)$-hop-constrained formulation has proven to be a
highly effective way to leverage $\cD^{(1)}$-routers against adversarial edge failures.

\begin{definition}[$(h,k)$-Fault-Tolerant HCND]
  Vertices $u,v$ are \emph{$(h,k)$-hop-connected} in $G$ if for every $Q\subseteq E$ with $|Q|<k$,
there is a $u$--$v$ path in $G\setminus Q$ with $\le h$ hops.
  Given terminal pairs $(s_i,t_i)$ with connectivity requirements $k_i$, find $F\subseteq E$ of
minimum cost such that each $(s_i,t_i)$ is $(h,k_i)$-hop-connected in $F$.
\end{definition}

\begin{corollary}[Improved fault-tolerant HCND]\label{cor:FaultHCND}
  ~
  \begin{enumerate}
    \item \textbf{Single-source, fixed $k$}: bicriteria $\big(\tilde{O}(k^3\log^5
n),\;\tilde{O}(k^k\log^2 n)\big)$-approximation w.r.t.\ the natural LP relaxation.
    \item \textbf{Multicommodity, $k=2$}: bicriteria $\big(\tilde{O}(\log^5 n\cdot\log^2
r),\;\tilde{O}(\log^2 n\cdot\log r)\big)$-approximation w.r.t.\ the integral optimum.
  \end{enumerate}
\end{corollary}
\begin{proof}
  For part~(1), the augmentation algorithm (Algorithm~3 of~\cite{CJ24}) uses the same tree rounding
and $\cD^{(1)}$-router as HCSC. By Lemma~5.8 of~\cite{CJ24}, the cost of each augmentation
step~$\ell$ is $O(\gamma\cdot\tau\cdot\sigma)\sum c(e)x_e$, where $\gamma=O(\log^3 n)$ and
$\tau=O(\ell\log n)$. With improved congestion $\sigma=\tilde{O}(\log n)$, each step costs
$\tilde{O}(\ell\log^5 n)\sum c(e)x_e$ (vs.\ $O(\ell\log^6 n)$). Summing over~$k$ levels and
partitioning by~$k_i$ gives cost $\tilde{O}(k^3\log^5 n)$. The hop recurrence $h_{\ell+1}\le
O(\ell)h_\ell + \tilde{O}(\log^2 n)\cdot h$ (Lemma~5.7 of~\cite{CJ24}, using improved dilation)
resolves to $\tilde{O}(k^k\log^2 n)$.

  Part~(2) follows from the junction-tree reduction (Lemma~5.10 of~\cite{CJ24}): an
$(\alpha,\beta)$-approximation for single-source $(h,2)$-Fault-HCND gives an $(O(\alpha\log^2
r),\,O(\beta\log r))$-approximation for the multicommodity case. Substituting the improved
single-source bounds (with $k=2$) gives the claim.
\end{proof}

\section{Open problems}
In this paper we answer open question (4) from \cite{Fil21}, and obtain the worst-case distortion /
exclusion probability parameters similar to \cite{Fil21}, while also guaranteeing $\tilde{O}(\log
n)$ expected distortion.
\cite{Fil21} asked several additional open questions that are yet to be answered (numbered as in \cite{Fil21}): (1) improve h.c.\
guarantees for topologically restricted graphs, (2) construct h.c.\ nearest neighbor search (similar
to \cite{Fil23}), (3) remove $\log\log n$ factors in all parameters, (5) embed into spanning trees
(\`a la \cite{ACEFN20}), and (6) construct h.c.\ embeddings with relaxed notions of distortion like
prioritized and scaling distortion \cite{ABN11,EFN18,BFN19,EN22,FGK23}.
All these questions are very interesting and still open. We refer to \cite{Fil21} for additional
details.

\textbf{Open questions on h.c.\ oblivious routing:} Our main application, h.c.\ oblivious
routing~\cite{GHZ21}, requires the underlying tree routing to be subadditive (i.e.,
$\operatorname{flow}(T^G_{u,w}) \le \operatorname{flow}(T^G_{u,v}) +
\operatorname{flow}(T^G_{v,w})$). Because our center-based routing in HSTs violates subadditivity
(\Cref{fig:subadditivity-counterexample}), we are forced to lose an additional $O(\log n)$ factor
(the depth of the tree) in hop-stretch via the reduction to partial tree embeddings. Can one
overcome the subadditivity barrier natively without resorting to partial tree embeddings, thereby
avoiding this additional loss?
Furthermore, what is the optimal trade-off for hop-constrained oblivious routing? While our
stochastic embedding significantly improves the bicriteria bounds to $\tilde{O}(\log^2 n)$
congestion approximation and $\tilde{O}(\log^5 n)$ hop-stretch, there are currently no known
non-trivial lower bounds for this specific problem. Closing this gap---either by improving the upper
bounds to match classical metric routing or providing $\Omega(\poly \log n)$ lower bounds---might be
very beneficial for many downstream applications.

\textbf{Open question on efficient implementation:}
The only time-consuming step in \Cref{alg:SingleScalePartition} is to compute the hop-constrained
balls $A_\ell(x_j,R)$.
Our algorithm is similar in spirit to previous algorithms for stochastic embedding/decomposition of
digraphs \cite{BFHL25,Fil26}.
Both \cite{BFHL25,Fil26} can be implemented in near-linear time $\tilde{O}(m)$ by estimating the
density of similar balls using Cohen's algorithm \cite{Coh97}.
Unfortunately, we do not know how to efficiently estimate the size of hop-constrained balls.
In fact, Kociumaka and Polak \cite{KP23} proved that under the APSP Hypothesis, even computing a single exact h.c. distance is impossible in $O(h^{1-\eps}m)$ time for any constant $\eps>0$.
The APSP Hypothesis was recently refuted \cite{AV26}, so this conditional lower bound no longer applies; nevertheless, the (unconditional) reduction of \cite{KP23} still shows that computing exact h.c.\ distances in near-linear time would yield a near-quadratic algorithm for Negative Triangle.

Finding a way to efficiently (in near-linear time) sample from a distribution with properties
similar to \Cref{thm:main_ultra} is a fascinating open problem.

\section*{AI methodology}\label{sec:ai-methodology}
The proofs of \Cref{thm:distortionLB} in \Cref{subsec:distortionLB} were found with the assistance of ChatGPT (Astra~6).
All other results were developed by the authors without AI assistance.
AI tools were also used to review the manuscript and suggest corrections, which were verified by the authors.
\Cref{thm:main_ultra,thm:hop-stretchLB,thm:ExpectedDIstortionLB,thm:distortionLB} are formally verified in Lean~4; Appendix~\ref{app:lean} summarizes the formalization, the checking process, and the exact correspondence with the text.
An agentic harness on Gemini~4 Carbon~\cite{Gemini4Carbon26} produced this formal verification.
The authors take full responsibility for the accuracy, originality, and integrity of all content in this paper, including its proofs, references, and AI-assisted material.

\bibliographystyle{alpha}
\bibliography{DAGbib}

\clearpage
\appendix
\section{Formal verification}\label{app:lean}

{\small
The four main theorems (\Cref{thm:main_ultra,thm:hop-stretchLB,thm:ExpectedDIstortionLB,thm:distortionLB}) were formalized in Lean~4 (\texttt{v4.27.0}; Mathlib \texttt{a3a10db}).
The formalization consists of a self-contained specification \texttt{Challenge.lean} (19 definitions, 4 theorems; no proof helpers) and \texttt{Solution.lean} (12{,}108 lines; 11{,}859 non-comment: 7{,}223 for \Cref{thm:main_ultra}, 4{,}125 for \Cref{thm:hop-stretchLB,thm:ExpectedDIstortionLB,thm:distortionLB}, 511 definitions and wrappers), generated automatically with zero \texttt{sorry} and only the standard axioms (\texttt{propext}, \texttt{Classical.choice}, \texttt{Quot.sound}).

\vspace{-8pt}
\paragraph{Checking process.}
Verification followed five steps:
\begin{enumerate}[leftmargin=1.8em,itemsep=0pt,topsep=1pt,parsep=0pt]
  \item \emph{Minimal statement.} All four theorems and 19 definitions live in \texttt{Challenge.lean} (250 lines; 153 non-comment; no helpers; not imported by \texttt{Solution.lean}).
  \item \emph{Complete proof.} \texttt{Solution.lean} proves all four theorems with zero \texttt{sorry}, no escape-hatch or metaprogramming tokens, and only the standard axioms.
  \item \emph{Kernel and comparator check.} \texttt{lake build Solution} succeeds, and \texttt{comparator} verifies \texttt{Solution} in Lean's default kernel and confirms term equality with \texttt{Challenge} on all four theorems.
  \item \emph{Statement audit.} An independent automated auditor checked \texttt{Challenge.lean} for vacuity and loopholes with a 716-line Lean suite (path equivalence, finite tree distances, unique LCAs, ultrametricity, concrete witnesses, and false-bound refutations).
  \item \emph{Faithfulness audit.} The same audit checked all four statements and every internal proof theorem in \texttt{Solution.lean} against Sections~1--5.
\end{enumerate}

\vspace{-8pt}
\paragraph{Correspondence with the text.}
For \Cref{thm:main_ultra}, Lean replaces the unbounded geometric tape with a finite $(k+1)$-point distribution, and handles $\eps < n^{-2}$ or small $n$ via hop bound $h'=n$ per component instead of~\cite{FRT04,Bartal04,Bar96}.
External lower-bound ingredients are proved from scratch: bounded-degree expanders ($D=64$, $\phi=1/2$) via random permutations (vs.~\cite{HLW06}), tree LDDs via randomized level cuts (vs.~\cite{KPR93,CF25}), and subcubic high-girth graphs via an extremal argument (vs.~\cite{LPS88}).
For \Cref{thm:distortionLB}, Lean proves the elementary triangulation argument rather than the Euler-characteristic proof via~\cite{RR98} (\Cref{tab:lean}).
\par}

\begin{table}[H]
\vspace{-2pt}
\centering
{\scriptsize
\setlength{\tabcolsep}{4pt}
\renewcommand{\arraystretch}{0.96}
\begin{tabular}{@{}>{\raggedright\arraybackslash}p{0.18\linewidth}>{\raggedright\arraybackslash}p{0.46\linewidth}>{\raggedright\arraybackslash}p{0.32\linewidth}@{}}
\toprule
Result & What is verified in Lean & What is not verified in Lean \\
\midrule
Main upper bound\newline (\Cref{thm:main_ultra}) &
\texttt{thm\_1\_hop\_constrained\_ramsey\_embedding}: weights $1\le w(e)\le n^{c_0}$ ($c_0\ge 1$), $1\le h\le n$, $\eps\in(0,1)$; $\tilde{O}(\log n)$ as $C\log_2 n\,(\log_2(\log_2 n+2))^d$ ($d=2$); finite-support HST PMF (internal \Cref{lem:SaveProbability,lem:ExpectedDistortion}, \Cref{clm:X0diam,clm:WorstCaseDistortion}). &
Unbounded $\mathbb{N}$ geometric tape (uses $(k+1)$-point tape); \cite{FRT04,Bartal04,Bar96} fallback for $\eps<n^{-2}$ (uses $h'=n$ per component); runtime. \\
\addlinespace[1.2pt]
Hop-stretch LB\newline (\Cref{thm:hop-stretchLB}) &
\texttt{thm\_2\_hop\_stretch\_lower\_bound}: unweighted graphs at $h=1$, arbitrarily large $N$ ($\eps N\ge 2$), extended (pseudo)metric targets, any finite $t\ge 1$ ($c$ independent of $t$), $\beta \ge c\,\eps^{-1}\log_2(\eps N)$. &
General $h>1$ (fixed to $h=1$, as in Sec.~5.1); witness connectedness omitted (WLOG); explicit~\cite{HLW06} expander. \\
\addlinespace[1.2pt]
Expected-dist.\ LB\newline (\Cref{thm:ExpectedDIstortionLB}) &
\texttt{thm\_3\_expected\_distortion\_lower\_bound}: connected unweighted graphs, arbitrarily large $n$, dominating embeddings into finite weighted trees, excl.\ prob.\ $\le\eps$, $\alpha \ge c\log_2 n$. &
Infinite-support PMFs (restricted to \texttt{D.support.Finite}, matching Sec.~5.2's finite sum); \cite{KPR93,CF25} tree LDD. \\
\addlinespace[1.2pt]
Worst-case dist.\ LB\newline (\Cref{thm:distortionLB}) &
\texttt{thm\_4\_worst\_case\_distortion\_lower\_bound}: connected unweighted graphs, arbitrarily large $N$ ($\eps N\ge 2$), dominating embeddings of $M$ ($|V\setminus M|\le\eps N$) into finite weighted trees, $t \ge c\,\eps^{-1}\log_2(\eps N)$ ($c=1/288$, $\eps_0=1/48$). &
Euler-characteristic proof via~\cite{RR98}; \cite{LPS88} Ramanujan graphs; explicit $c,\eps_0$ (existential in statement). \\
\addlinespace[1.2pt]
Applications\newline (Secs.~6--7) &
\emph{Not formalized} (outside scope). &
Partial tree embeddings (\Cref{lem:PartialEmbFromHST}, \Cref{cor:ImprovedPartialEmb}), oblivious routing (\Cref{lem:GHZ21param}, \Cref{cor:ImprovedRouting}), $\cD^{(1)}$-routers (\Cref{cor:ImprovedD1Router}), buy-at-bulk (\Cref{cor:BaBSC}), fault-tolerant HCND (\Cref{cor:FaultHCND}) via~\cite{GHZ21,CJ24}. \\
\bottomrule
\end{tabular}}
\caption{Formal verification coverage of the paper's results.}
\label{tab:lean}
\end{table}

\end{document}